\documentclass[11pt]{article}
\usepackage[margin=1in]{geometry}
\usepackage[T1]{fontenc}
\usepackage{mathpazo}
\usepackage{amsfonts}
\usepackage{amsthm}
\usepackage{multirow}   
\usepackage{setspace}
\usepackage{amssymb}
\usepackage{amsmath}
\usepackage{graphicx,color,epstopdf}
\usepackage{hyperref}
\hypersetup{hypertexnames=false}
\usepackage{xcolor}
\newcommand{\ISSTrev}[1]{{\color{red}#1}}
\usepackage[normalem]{ulem}
\newcommand{\ISSTrevRii}[1]{{\color{red}#1}}

\definecolor{ISSTweightPurple}{HTML}{7826AC}

\definecolor{ISSTnotationGreen}{HTML}{008143}

\providecommand{\name}[1]{#1}
\providecommand{\affil}[1]{\\#1}
\usepackage{booktabs}
\usepackage{subfigure}
\usepackage{array}
\usepackage{mathrsfs}
\usepackage{CJKutf8}
\usepackage{MnSymbol}
\usepackage{url}
\usepackage{dsfont}  
\usepackage{algorithm,algorithmic} 
\usepackage{enumerate}     
\usepackage{multirow}
\usepackage[sort&compress, authoryear]{natbib}
\usepackage{setspace}
\usepackage{diagbox}
\usepackage{float}
\usepackage{graphicx}

\newtheorem{theorem}{Theorem}[section]
\newtheorem{prop}[theorem]{Proposition}
\newtheorem{coro}[theorem]{Corollary}
\newtheorem{lemma}[theorem]{Lemma}
\newtheorem{remark}{Remark}[section]
\newtheorem{definition}{Definition}[section]
\newtheorem{assumption}{Assumption}


\begin{document}

\title{Specification Testing for High-Dimensional Multi-Environment Regressions}

\author{
\name{Xinru Jia\textsuperscript{a}, Xiaojun Song\textsuperscript{b}
and Xuehu Zhu\textsuperscript{a}}\thanks{Xuehu Zhu is the corresponding author. Email: \texttt{zhuxuehu@xjtu.edu.cn}.}\\
\affil{
\textsuperscript{a}School of Mathematics and Statistics, Xi’an Jiaotong University,
Xi’an, China\\
\textsuperscript{b}Guanghua School of Management, Peking University, Beijing, China.
}
}

\date{\today}
\maketitle

\begin{abstract}

In this paper, we consider a specification test for high-dimensional regression across multiple environments that relies on identifying the relevant covariates and testing the parametric specification of the conditional mean. To this end, we develop a support-profiled test that combines cardinality-penalized focused adversarial support estimation with an adaptive residual statistic for testing the parametric restriction on the same conditional mean. Under identification and regularity conditions, the global minimizer of the ideal hard-support criterion recovers the invariant support with probability tending to one. On this exact-recovery event, the corresponding statistic is asymptotically equivalent to its known-support counterpart, yielding a \(\chi_1^2\) null limit and consistency against detectable fixed alternatives. We also show that the ideal-profile test retains the local power of the test with known support in the \(n^{-1/2}\) local regime, and rejects with probability tending to one in stronger local regimes. When local alternatives introduce additional weak invariant covariates, this transfer additionally requires consistent recovery of those covariates. For computation, we replace binary selection indicators with differentiable Gumbel gates and optimize the resulting objective by stochastic gradient descent–ascent. 
Extensive simulation studies and a real-data application illustrate the practical utility of the proposed method.

\end{abstract}

\noindent%
\vfill

\newpage 

\section{Introduction}

In econometric specification testing, the hypothesis of interest
depends not only on the functional form of a regression but also
on the covariates that define its conditional mean.
This distinction becomes important when economic data are drawn
from different markets, institutions, or populations and contain
a large set of candidate covariates.
A covariate may improve prediction within an
environment through confounding or a response-dependent mechanism
without belonging to a regression relation shared across environments.
Such mechanisms can induce correlation between the covariate and
the error term of the regression of interest, giving rise to
endogeneity \citep{fan2014}.
Including such covariates, or omitting invariant explanatory
variables, can change the conditional mean under test.
Rejection of a model for the chosen conditioning set
does not necessarily imply misspecification of the
functional form of the invariant relation of interest,
it may instead reflect an inappropriate choice of
conditioning variables.
Identifying the relevant conditioning information is
therefore part of the inferential problem, not merely
a preliminary screening task.

Consider a stylized consumption regression using household data from different institutional settings.
Suppose that a subset of household characteristics and resource measures defines a conditional mean of expenditure that is common across these settings.
The data may also contain auxiliary borrowing measures that respond to unobserved expenditure shocks.
For example, borrowing used to finance unexpectedly high spending can help predict expenditure, even though it also contains information about the regression error.
If the borrowing response differs across settings while the target consumption relation remains unchanged, conditioning on borrowing can introduce an additional, environment-dependent component into the conditional mean.
A rejection of a parametric model fitted to this enlarged conditioning set may therefore reflect the change in conditioning rather than misspecification of the original consumption relation.

This problem connects two complementary strands of research.
The first concerns regression specification testing for a
specified conditioning set.
This problem has been studied extensively over the past
several decades.
For example, 
integrated conditional-moment tests translate a conditional-mean
restriction into a collection of unconditional moments
\citep{Bierens1990}; kernel-based tests assess residual
conditional-mean departures through nonparametric smoothing
\citep{FanLi1996,Z1996}; and residual empirical-process methods provide
another route to detecting systematic lack of fit
\citep{Stute1997}.
The relative power of integrated conditional-moment and kernel
tests can reverse across local-alternative classes
\citep{FanLi2000}.
Projection-based tests address the effect of dimensionality
through one-dimensional projections \citep{LavergnePatilea2012},
and dimension-reduction model-adaptive tests exploit
low-dimensional regression structure \citep{GWZ2015,ZhuGuoZhu2017}.
Extensions of integrated conditional-moment testing accommodate
a diverging number of covariates under suitable structural
and growth conditions \citep{TanZhu2022}.
Weighted residual empirical-process methods have also been
developed for growing-dimensional regression models
\citep{TanGuoZhu2025}.
Residual-prediction approaches also provide flexible
goodness-of-fit tests for high-dimensional linear and generalized
linear models \citep{ShahBuhlmann2018,JankovaEtAl2020}.
To address the effect of nuisance-parameter estimation,
\citet{Escanciano2024} develops a Gaussian-process approach to
conditional-moment testing based on Neyman-orthogonal kernels.
An adaptive-to-model hybrid developed by \citet{lizhu}
combines moment-based and conditional-moment components.
\par

The second strand uses environmental heterogeneity to identify
or to learn stable regression relations.
Invariant causal prediction and its nonlinear extensions exploit
cross-environment stability for causal inference under appropriate
assumptions \citep{peter2016,HeinzeDemlEtAl2018}.
Related formulations use invariance for transfer
learning \citep{RojasCarulla2018} or develop prediction procedures
robust to specified distributional perturbations
\citep{Rothenhausler2021}.
Stabilized regression uses cross-environment stability to
distinguish stable from unstable predictors and to guide
variable selection \citep{PfisterEtAl2021}.
\citet{fan2024} use conditional-mean invariance to identify linear
regression parameters and establish high-dimensional
variable-selection guarantees for a cardinality-penalized criterion.
Related work extends invariant regression to generalized
linear models, with an emphasis on computation and robustness
to corrupted environments \citep{KnightEtAl2026}.
\citet{gu2025} extend the learning perspective to nonlinear invariant
conditional means through focused adversarial regularization with
neural networks.
This adversarial formulation is related to minimax estimation
of conditional moment models, where test functions identify
violations of conditional moment restrictions
\citep{DikkalaEtAl2020}.
Stability, however, does not determine whether the resulting
conditional mean belongs to a prescribed parametric family.
These two strands provide tools for regression checking and
invariant learning, but simply combining a support estimator
with a residual test does not establish valid inference for
the intended conditional mean.
Because the conditioning set is learned from the same observations
used for testing, this problem is also related to post-selection
inference \citep{BerkEtAl2013,LeeEtAl2016}.
The central question is therefore under what conditions
learning the invariant support preserves the asymptotic
validity and power properties of the corresponding
known-support test.
The two closest references are \citet{lizhu} and \citet{gu2025}. The former develops the adaptive hybrid for a known conditioning set; the present paper profiles the support and establishes the transfer theory that justifies using the selected support in the same test. The latter develops the focused adversarial invariant regularization (FAIR) framework for invariant learning without a parametric specification test; the present paper contributes the cardinality-penalized hard-support theory and the residual test on the learned support.
\par

We study this question for an invariant conditional mean with
an unknown sparse support. Let \(\mathcal E=\{1,\ldots,E\}\) be a fixed collection of
environments, and suppose that a support
\(S^\star\subseteq\{1,\ldots,p_n\}\) of fixed cardinality and a
common function \(g^\star\) satisfy
\[
 E_e\{Y^{(e)}\mid X_{S^\star}^{(e)}\}
 =g^\star(X_{S^\star}^{(e)}),
 \qquad e\in\mathcal E.
\]
Here \(p_n\) denotes the dimension of the full
covariate vector \(X^{(e)}\in\mathbb R^{p_n}\) in each environment,
while covariate distributions and the conditional behavior of
coordinates outside \(S^\star\) may differ across environments.
Endogeneity is allowed among candidate covariates outside the
target support, whereas the maintained relation has mean-zero
errors conditional on the variables in that support in every
environment.
For a prescribed family
\(\{m_{S^\star}(\cdot,\theta):\theta\in\Theta_{S^\star}\}\),
the null and
alternative hypotheses are
\begin{equation}\label{eq:null_main}
\begin{aligned}
 H_0:\quad&
 \exists\,\theta_0\in\Theta_{S^\star},\
 \forall\,e\in\mathcal E:\quad
 P\!\left\{
 m_{S^\star}(X_{S^\star}^{(e)},\theta_0)
 =g^\star(X_{S^\star}^{(e)})
 \right\}=1,\\[2mm]
 H_1:\quad&
 \forall\,\theta\in\Theta_{S^\star},\
 \exists\,e\in\mathcal E:\quad
 P\!\left\{
 m_{S^\star}(X_{S^\star}^{(e)},\theta)
 =g^\star(X_{S^\star}^{(e)})
 \right\}<1.
\end{aligned}
\end{equation}
We propose the \emph{invariant-support specification test}
(ISST), which links invariant-support estimation to
specification testing of the corresponding conditional mean.
We first estimate the invariant support using a
cardinality-penalized focused adversarial criterion.
Motivated by \citet{gu2025}, the criterion uses a common predictor
and environment-specific adversaries defined on the same
candidate coordinates.
The criterion combines a pooled squared prediction loss
that retains explanatory information, an adversarial invariance
term that penalizes nonzero residual conditional means within
each environment, and a cardinality penalty that favors smaller
supports among equivalent regression representations.
Environmental heterogeneity is informative when associations
involving variables outside the target support change across
environments while the target relation remains stable.
Invariance alone is insufficient for support identification:
exact recovery also requires distinguishing the target
support from sets that omit relevant variables or include
redundant exogenous covariates,
and the support is learned without imposing the parametric null.
To test the parametric specification of the conditional mean,
we fit the prescribed parametric model on the estimated support
and use its residuals in the adaptive construction of
\citet{lizhu}.
An estimated residual indicative rank selects between a
studentized weighted-moment statistic and a kernel
conditional-moment statistic.
The procedure therefore uses invariance to guide support learning
and residual evidence to assess the parametric form of the
corresponding conditional mean.

The ideal hard-support version, denoted by ISST-H, searches over all subsets of the candidate covariates and selects a set that minimizes the cardinality-penalized empirical profile.
We establish support-selection consistency and asymptotic
validity in high-dimensional settings. Under suitable conditions on identification, regularity, and signal, the global minimizer of the cardinality-penalized criterion consistently recovers the invariant support. The resulting test statistic is asymptotically equivalent to its known-support counterpart, yielding a \(\chi_1^2\) null limit and consistency against detectable fixed alternatives, while allowing the same observations to be used for support learning and testing. ISST-H also preserves the local asymptotic power of the known-support test when exact support recovery holds along the local alternative sequence, under the additional signal and ridge conditions of Theorem~\ref{thm:local-power}. For alternatives introducing additional weak invariant covariates, our sufficient conditions for this power transfer impose stronger signal requirements.
Our contributions can be summarized as follows.
\begin{itemize}
\item First, we address specification testing for an invariant
conditional mean when its sparse support is unknown and
candidate covariates outside that support may be endogenous.
The procedure links support learning and residual testing to
the same conditional-mean target, without imposing the
parametric null during support learning.

\item Second, we derive high-dimensional support-recovery
guarantees for the global minimizer of the cardinality-penalized
ReLU neural
network sieve criterion, rather than assuming successful recovery
as a prerequisite for testing.
These guarantees justify the transfer of known-support
testing properties without sample splitting under the
stated conditions.

\item Third, we distinguish the signal requirements for
support recovery from those for residual-based detection.
This distinction clarifies when known-support local power
can be preserved, both for departures within the baseline
support and for alternatives introducing additional weak
invariant covariates.

\end{itemize}

The remainder of the paper is organized as follows.
Section~\ref{sec:isst} introduces the support-profiled specification
test, and Section~\ref{sec:theory} presents the theoretical results.
Section~\ref{sec:computation} describes the ideal hard-support
algorithm and the sparsity-regularized Gumbel--SGDA implementation.
Section~\ref{sec:monte-carlo} reports the numerical experiments,
Section~\ref{sec:application} presents the light-chamber application, and
Section~\ref{sec:discussion} concludes.
Details of the simulation data-generating mechanisms, regularity
conditions, and technical proofs are provided in Appendices A-F.

\section{Invariant-support specification testing}\label{sec:isst}

ISST addresses two linked questions: which covariates define
the invariant conditional mean, and whether that mean belongs
to a prescribed parametric family.
We learn the support using cross-environment invariance,
a parametric fit on the selected covariates then supplies
the residuals for an adaptive test that selects between
weighted-moment and kernel conditional-moment statistics.

\subsection{Multi-environment model and testing problem}
\label{sec:multi-environment-model}

Let \(\mathcal E=\{1,\ldots,E\}\) be a fixed collection of environments, and let \(P_e\) denote the joint law of \((X^{(e)},Y^{(e)})\) in environment \(e\in\mathcal E\). These laws may differ across environments. For each \(e\), we observe \(n_e\) independent pairs \(\{(X_i^{(e)},Y_i^{(e)})\}_{i=1}^{n_e}\) from \(P_e\), with independence also across environments. Write \(n=\sum_{e\in\mathcal E}n_e\) for the total sample size.
Let \(\pi_e>0\), \(e\in\mathcal E\), be fixed population mixing
weights with \(\sum_e\pi_e=1\), and let \(\pi_{e,n}=n_e/n\)
be the deterministic sample proportions. The pooled population law is \(\bar P=\sum_{e\in\mathcal E}\pi_e P_e\).
We write \(E_e\) for expectation under \(P_e\), while unindexed expectations of a single observation refer to \(\bar P\).  Let \([p_n]=\{1,\ldots,p_n\}\) index the candidate covariates. For a candidate support \(S\subseteq[p_n]\), let \(X_S^{(e)}\) denote the corresponding covariate subvector in environment \(e\), with marginal law \(\mu_{X_S}^{(e)}\). The corresponding pooled marginal law is \(\bar\mu_{X_S}=\sum_{e\in\mathcal E}\pi_e\mu_{X_S}^{(e)}\). \(\|\cdot\|\) denotes the Euclidean norm for vectors and the Frobenius norm for matrices.

We assume that there exist an unknown nonempty support \(S^\star\mathrel{\subseteq}[p_n]\) of fixed cardinality \(s^\star=|S^\star|<\infty\) and a common conditional mean
\(g^\star\) such that 
\begin{equation}\label{eq:stable_model}
 Y^{(e)}
 =g^\star(X_{S^\star}^{(e)})+\varepsilon^{(e)},
 \qquad
 E_e\{\varepsilon^{(e)}\mid X_{S^\star}^{(e)}\}=0,
 \qquad e\in\mathcal E.
\end{equation}
This conditional-mean invariance is maintained under both
the null and the alternative, while the covariate laws and
the conditional behavior of coordinates outside \(S^\star\)
may vary across environments.
We further assume that the covariates outside \(S^\star\)
consist of a fixed set of endogenous variables
\(S_{\rm e}\subseteq[p_n]\setminus S^\star\), with
\(s_{\rm e}=|S_{\rm e}|<\infty\), and a possibly growing
number of redundant variables.

To see why the conditioning set matters,
\eqref{eq:stable_model} implies
\[
\begin{aligned}
&E_e\!\left[
Y^{(e)}
\mid X_{S^\star}^{(e)},X_{S_{\rm e}}^{(e)}
\right]=
g^\star(X_{S^\star}^{(e)})
+
E_e\!\left[
\varepsilon^{(e)}
\mid X_{S^\star}^{(e)},X_{S_{\rm e}}^{(e)}
\right].
\end{aligned}
\]
The additional conditional-error term need not vanish.
Consequently, conditioning on endogenous covariates can
change the regression function being tested.

For each nonempty candidate support \(S\mathrel{\subseteq}[p_n]\),
the parametric family
\(\{m_S(\cdot,\theta):\theta\in\Theta_S\}\)
is specified before support estimation.
Under \eqref{eq:stable_model}, the null hypothesis in
\eqref{eq:null_main} is equivalent to the existence of
a common parameter \(\theta_0\in\Theta_{S^\star}\) such that
\begin{equation}\label{eq:null-conditional-moment}
E_e\!\left[
Y^{(e)}
-m_{S^\star}(X_{S^\star}^{(e)},\theta_0)
\mid X_{S^\star}^{(e)}
\right]
=0
\quad\text{a.s.},\qquad e\in\mathcal E.
\end{equation}
Under the alternative, no such common parameter exists.
The test therefore concerns the parametric form of the
invariant conditional mean, rather than invariance itself.
ISST first estimates \(S^\star\) without imposing the
parametric restriction and then assesses this restriction
using residuals from a parametric fit on the estimated support.

\subsection{Invariant-support estimation}
\label{sec:invariant-support-estimation}
 To estimate \(S^\star\), we extend  a cardinality-penalized focused
adversarial criterion based on the FAIR framework of \citet{gu2025}.
For each candidate support \(S\), a common predictor and
environment-specific adversaries are optimized over functions
of the same covariates \(X_S\).
The criterion combines pooled squared prediction loss with
adversarial invariance regularization and a cardinality penalty
\(\lambda_n|S|\) that favors smaller supports.
Let \(L_2(\mu)\) denote the space of square-integrable functions under a generic probability measure \(\mu\); in the infimum and supremum below, \(\mu\) is \(\bar\mu_{X_S}\) for the predictor and \(\mu_{X_S}^{(e)}\) for the adversary in environment \(e\).
With \(\gamma>0\) and $\lambda_n>0$ controlling invariance
regularization and sparsity, respectively, the population
support-selection problem is
\begin{equation*}
\begin{aligned}
 &\operatorname*{arg\,min}_{S\mathrel{\subseteq}[p_n]}
 \inf_{g\in L_2(\bar\mu_{X_S})}
 \sup_{\boldsymbol f\in
       \prod_{e\in\mathcal E}L_2(\mu_{X_S}^{(e)})}
 \Biggl\{
 \underbrace{
   \frac12\sum_{e\in\mathcal E}\pi_e
   E_e\bigl[\{Y^{(e)}-g(X_S^{(e)})\}^2\bigr]
 }_{\text{prediction loss}}
 \\[3mm]
 &\qquad+
 \underbrace{
   \gamma\sum_{e\in\mathcal E}\pi_e
   E_e\left[
     \{Y^{(e)}-g(X_S^{(e)})\}f^{(e)}(X_S^{(e)})
     -\frac12\{f^{(e)}(X_S^{(e)})\}^2
   \right]
 }_{\text{invariance regularization}}
+
 \underbrace{\lambda_n|S|}_{\text{sparsity regularization}}
 \Biggr\},
\end{aligned}
\end{equation*}
Here \(g\) denotes the common predictor, which is not
restricted to the parametric family specified under
the null hypothesis, 
\(\boldsymbol f=(f^{(e)})_{e\in\mathcal E}\) collects the
environment-specific adversaries.
For a given support \(S\) and predictor \(g\), maximizing over
\(\boldsymbol f\) yields a penalty on nonzero residual
conditional means given \(X_S^{(e)}\) within each environment.
This interpretation follows from the quadratic variational
identity underlying FAIR:
\begin{equation}\label{eq:adversarial-duality}
\begin{aligned}
 &\sup_{f\in L_2(\mu_{X_S}^{(e)})}
 E_e\!\left[
   \{Y^{(e)}-g(X_S^{(e)})\}f(X_S^{(e)})
   -\frac12 f(X_S^{(e)})^2
 \right]
 \\
 &\qquad=
 \frac12 E_e\!\left[
   \left\{
     g(X_S^{(e)})
     -E_e(Y^{(e)}\mid X_S^{(e)})
   \right\}^2
 \right].
\end{aligned}
\end{equation}
Consequently, the population profile excluding the cardinality penalty is
\[
\begin{aligned}
 \mathcal R_\gamma(S)
 ={}&
 \inf_{g\in L_2(\bar\mu_{X_S})}
 \Biggl\{
 \frac12\sum_{e\in\mathcal E}\pi_e
 E_e\!\left[
   \{Y^{(e)}-g(X_S^{(e)})\}^2
 \right]
 \\
 &\quad+
 \frac{\gamma}{2}\sum_{e\in\mathcal E}\pi_e
 E_e\!\left[
   \left\{
     g(X_S^{(e)})
     -E_e(Y^{(e)}\mid X_S^{(e)})
   \right\}^2
 \right]
 \Biggr\},
 \qquad \gamma>0.
\end{aligned}
\]
The population support-selection problem therefore reduces
to minimizing \(\mathcal R_\gamma(S)+\lambda_n|S|\)
over \(S\subseteq[p_n]\).
At \(S=S^\star\) and \(g=g^\star\), the conditional-mean
penalty \eqref{eq:adversarial-duality} vanishes by \eqref{eq:stable_model}.

To construct the empirical criterion, we replace the
environment-specific expectations by sample averages, weight these averages by \(\pi_{e,n}\), and
restrict the predictor and adversaries to ReLU neural
network sieve classes.
For each \(S\subseteq[p_n]\), let \(\mathcal G_{S,n}\)
denote the common-predictor class and
\(\mathcal F_{e,S,n}\) the adversarial class in environment
\(e\), both consisting of functions of \(X_S\).
Their complexities may increase with the sample size,
subject to the architecture, approximation, and growth
conditions specified in the appendices.
The empirical loss and adversarial terms are
\[
\begin{aligned}
 \widehat{\mathcal L}_n(S,g)
 &=
 \frac{1}{2n}\sum_{e\in\mathcal E}\sum_{i=1}^{n_e}
 \{Y_i^{(e)}-g(X_{i,S}^{(e)})\}^2,
 \\[1mm]
 \widehat{\mathcal J}_n(S,g,\boldsymbol f)
 &=
 \frac1n\sum_{e\in\mathcal E}\sum_{i=1}^{n_e}
 \left[
   \{Y_i^{(e)}-g(X_{i,S}^{(e)})\}f^{(e)}(X_{i,S}^{(e)})
   -\frac12\{f^{(e)}(X_{i,S}^{(e)})\}^2
 \right].
\end{aligned}
\]
The empirical ReLU-sieve profile (the superscript ``sv'' abbreviates ``sieve'') is
\[
\begin{aligned}
 \widehat{\mathcal R}^{\rm sv}_{\gamma,n}(S)
 ={}&
 \inf_{g\in\mathcal G_{S,n}}
 \sup_{\boldsymbol f\in
       \prod_{e\in\mathcal E}\mathcal F_{e,S,n}}
 \Bigl\{
   \widehat{\mathcal L}_n(S,g)
   +\gamma\widehat{\mathcal J}_n(S,g,\boldsymbol f)
 \Bigr\},
 \qquad \gamma>0.
\end{aligned}
\]
Profiling over the predictor and adversaries leaves an
empirical criterion indexed by \(S\).
For a penalty level \(\lambda_n>0\), which may depend on
the sample size, define the ideal hard-support estimator
as a measurable global minimizer:
\begin{equation}\label{eq:fair_emp}
 \widehat S^{\rm H}
 \in\operatorname*{arg\,min}_{
   S\subseteq[p_n]}
 \left\{
   \widehat{\mathcal R}^{\rm sv}_{\gamma,n}(S)
   +\lambda_n|S|
 \right\}.
\end{equation}
The cardinality penalty balances the profiled empirical
criterion against support size, without imposing a
prespecified upper bound on \(|S|\).
The estimator in \eqref{eq:fair_emp} supplies the conditioning
support for ISST-H. The soft-gated implementation ISST-S is a computational surrogate; its details are given in Section~\ref{sec:gumbel-soft-implementation}.

\subsection{Construction of test statistics}
\label{sec:complete-residual-test}

 To assess the hypothesis testing problem in \eqref{eq:null_main},
we construct the two residual-based test statistics from the adaptive hybrid
of \citet{lizhu} for a fixed nonempty support
\(S\subseteq[p_n]\), with \(d_S=|S|\).
Stack the observations as \(\{(X_j,Y_j):j=1,\ldots,n\}\), retaining
their independent, environment-specific sampling laws.
The population and sample least-squares fits are
\begin{equation}\label{eq:theta-hat-support}
\begin{aligned}
 \theta_S
 &\in\operatorname*{arg\,min}_{\theta\in\Theta_S}
 E\bigl[\{Y-m_S(X_S,\theta)\}^2\bigr],\\
 \widehat\theta_S
 &\in\operatorname*{arg\,min}_{\theta\in\Theta_S}
 \frac1n\sum_{j=1}^n
 \{Y_j-m_S(X_{j,S},\theta)\}^2.
\end{aligned}
\end{equation}
The corresponding residuals are
\(R_S=Y-m_S(X_S,\theta_S)\),
\(R_{j,S}=Y_j-m_S(X_{j,S},\theta_S)\), and
\(\widehat R_{j,S}=Y_j-m_S(X_{j,S},\widehat\theta_S)\).
By \eqref{eq:stable_model}, the population residual on the true
support satisfies
\(
 E(R_{S^\star}\mid X_{S^\star})
 =g^\star(X_{S^\star})
  -m_{S^\star}(X_{S^\star},\theta_{S^\star}).
\)
Thus, pooling preserves the common conditional-mean target at
\(S^\star\).

We take
\(w(x_S)=c\exp\{-\|\mathbf 1_{d_S}+x_S\|\}\),
where \(c>0\) is fixed and \(\mathbf 1_{d_S}\) is the vector
of ones. 
When \(X_S\) has a density under the pooled law \(\bar P\),
denote it by \(\bar p_S\) and write \(\bar p=\bar p_{S^\star}\).
The two population components of the test statistic are
\[
\begin{aligned}
 V_0(S)=E\{R_Sw(X_S)\}, \qquad
 V_1(S)=E\!\left[
   \{E(R_S\mid X_S)\}^2\bar p_S(X_S)
 \right].
\end{aligned}
\]
The first summarizes departures through a single weighted
residual moment, whereas the second measures the squared
residual conditional mean with density weighting.
Under \(H_0\), both components vanish at the true support:
\(V_0(S^\star)=V_1(S^\star)=0\). Their sample counterparts are
\begin{equation}\label{hatv0v1}
\begin{aligned}
 \widehat V_0(S)
 &=\frac1n\sum_{j=1}^n
   \widehat R_{j,S}w( X_{j,S}),\\
 \widehat V_1(S)
 &=\frac{1}{n(n-1)h_{n,d_S}^{d_S}}
   \sum_{j=1}^n\sum_{\substack{k=1\\k\ne j}}^n
   \widehat R_{j,S}\widehat R_{k,S}
   K_{d_S}\!\left(
   \frac{X_{j,S}-X_{k,S}}{h_{n,d_S}}
   \right),
\end{aligned}
\end{equation}
where \(K_{d_S}\) is a \(d_S\)-dimensional kernel and
\(h_{n,d_S}>0\) is the bandwidth.
The weighted-moment component \(\widehat V_0(S)\) yields a
Wald-type statistic after squaring and studentization, whereas
\(\widehat V_1(S)\) is the kernel conditional-moment statistic
of \citet{Z1996}.
The population hybrid uses the dimension of the residual
central mean subspace to select between the two components.
Let
\(q_S=\dim\{\mathcal S_{E(R_S\mid X_S)}\}\),
where \(\mathcal S_{E(R_S\mid X_S)}\) denotes the residual
central mean subspace \citep{CookLi2002}.
The population hybrid of the test statistic can be written as
\[
 V(S)=|V_0(S)^2\mathds 1(q_S=0)
      +V_1(S)\mathds 1(q_S>0)|.
\]
Under \(H_0\), the residual conditional mean vanishes at
\(S^\star\), so \(q_{S^\star}=0\) and \(V(S^\star)=V_0(S^\star)^2=0\).
Under \(H_1\) satisfying \(q_{S^\star}>0\), the population hybrid selects the
conditional-moment component, so that
\(V(S^\star)=|V_1(S^\star)|>0\).

For sample branch selection, we use
the combined least-squares and principal Hessian directions (PHD) target matrix
of \citet{lizhu}, based on \citet{DuanLi1991} and \citet{Li1992}.
For the population quantities below, the predictors are centered
under the pooled law used for \(E\), so that \(E(X)=0\).
With \(L_S=E(R_S X_S)\) and
\(H_S=E(R_S X_SX_S^\top)\), define
\begin{equation}\label{eq:M-population-support}
 M_S=L_SL_S^\top+H_SH_S^\top.
\end{equation}
Its population rank is \(q_{M,S}=\operatorname{rank}(M_S)\).
Under Assumption~\ref{c12}, Lemma~\ref{l2.1} in Appendix~\ref{app:proofs-geometry}
gives \(q_{M,S}\le q_S\). Equality requires exhaustiveness.
For the fixed-alternative conclusion of Theorem~\ref{thm:q-consistency}(ii),
the detectability condition in Assumption~\ref{TM} requires only
\(q_{M,S^\star}>0\).
For the sample matrix, let
\(\overline X_S=n^{-1}\sum_{j=1}^nX_{j,S}\) and
\(\widetilde X_{j,S}=X_{j,S}-\overline X_S\). The sample moments
\[
\begin{aligned}
 \widehat L_S
 =\frac1n\sum_{j=1}^n
   \widehat R_{j,S}\widetilde X_{j,S},\qquad
 \widehat H_S
 =\frac1n\sum_{j=1}^n
   \widehat R_{j,S}
   \widetilde X_{j,S}\widetilde X_{j,S}^{\top}
\end{aligned}
\]
give
\begin{equation}\label{eq:Mhat}
 \widehat M_S
 =\widehat L_S\widehat L_S^\top
  +\widehat H_S\widehat H_S^\top.
\end{equation}

Let \(\widehat\zeta_{1,S}\ge\cdots\ge
\widehat\zeta_{d_S,S}\ge0\) be the eigenvalues of
\(\widehat M_S\).
We use the modified thresholding double-ridge-ratio (TDRR) rule of
\citet{ZHU2020}.
Set
\(\widehat\zeta_{d_S+1,S}=\widehat\zeta_{d_S+2,S}=0\),
\(\widehat s_{d_S+1,S}=\widehat s_{d_S+2,S}=0\),
and define the normalized eigenvalues
\(
 \widehat s_{j,S}
 =\widehat\zeta_{j,S}/(1+\widehat\zeta_{j,S}),
 j=1,\ldots,d_S+2.
\)
For positive ridge sequences \(c_{1n}\) and \(c_{2n}\),
form the first and second stage ratios
\[
\begin{aligned}
 \widetilde s_{j,S}
 =\frac{\widehat s_{j,S}^{\,2}+c_{1n}}
        {\widehat s_{j+1,S}^{\,2}+c_{1n}}-1,
 j=1,\ldots,d_S+1,\qquad
 \widehat r_{j,S}
 =\frac{\widetilde s_{j+1,S}+c_{2n}}
        {\widetilde s_{j,S}+c_{2n}},
 j=1,\ldots,d_S.
\end{aligned}
\]
For a fixed threshold \(\tau_{\rm q}\in(0,1)\), define
\begin{equation}\label{eq:tdrr}
 \widehat q_S=
 \begin{cases}
  0,
  &\displaystyle
    \min_{1\le j\le d_S}\widehat r_{j,S}>\tau_{\rm q},\\[2mm]
  \displaystyle
  \max\bigl\{
  j\in\{1,\ldots,d_S\}:\widehat r_{j,S}\le\tau_{\rm q}
  \bigr\},
  &\text{otherwise}.
 \end{cases}
\end{equation}
Only the zero-versus-positive value of \(\widehat q_S\)
is used for branch selection.


Combining the two residual components according to \(\widehat q_S\), define
\begin{equation}\label{vns}
 \widehat V_n(S)=\left|
 \widehat V_0(S)^2\mathds 1(\widehat q_S=0)
 +\widehat V_1(S)\mathds 1(\widehat q_S>0)
 \right|.
\end{equation}
The studentizing factor for the weighted-moment component is
\(
 \widehat\sigma_0^2(S)
 =\frac1n\sum_{j=1}^n
   \widehat R_{j,S}^{\,2}\widehat\psi_{j,S}^{\,2},
\)
where
\(
 \widehat\psi_{j,S}
 =w(X_{j,S})
  -\dot m_{j,S}^{\top}
   \widehat\Gamma_S^{-1}\widehat b_S.
\)
Here
\(
 \widehat\Gamma_S
 =\frac1n\sum_{j=1}^n
   \dot m_{j,S}\dot m_{j,S}^{\top}
\)
and
\(
 \widehat b_S
 =\frac1n\sum_{j=1}^n
   \dot m_{j,S}w(X_{j,S}),
\)
with \(\dot m_{j,S}\) denoting the parameter gradient of
\(m_S(X_{j,S},\theta)\) evaluated at \(\widehat\theta_S\).
For \(S=\varnothing\), set \(T_n(S)=0\). For nonempty \(S\), set
\(T_n(S)=0\) if \(\widehat\Gamma_S\) is singular or
\(\widehat\sigma_0^2(S)=0\). In all other cases the standardized statistic is
\begin{equation}\label{eq:Tn-selected}
 T_n(S)
 =\frac{n\widehat V_n(S)}{\widehat\sigma_0^2(S)}
 =\begin{cases}
  \displaystyle
  \frac{n\widehat V_0(S)^2}{\widehat\sigma_0^2(S)},
  &\widehat q_S=0,\\[3mm]
  \displaystyle
  \frac{n|\widehat V_1(S)|}{\widehat\sigma_0^2(S)},
  &\widehat q_S>0.
 \end{cases}
\end{equation}
Under \(H_0\), Theorem~\ref{thm:stable-screening} guarantees  exact
support recovery, \(P(\widehat S^{\rm H}=S^\star)\to1\), and Theorem~\ref{thm:q-consistency} establishes
\(P(\widehat q_{S^\star}=0)\to1\).
If the standardized weighted-moment component at \(S^\star\)
converges in distribution to \(\chi_1^2\), then so does
\(T_n(\widehat S^{\rm H})\).
Section~\ref{sec:theory} gives the corresponding asymptotic analysis.
Therefore, for ISST-H, we evaluate the statistic at \(S=\widehat S^{\rm H}\). The significance level-\(\alpha\) rejection rule is
\begin{equation}\label{eq:complete-hard-test}
 \phi_{n,\alpha}^{\rm H}
 =\mathds 1\!\left\{
 T_n(\widehat S^{\rm H})>\chi^2_{1,1-\alpha}
 \right\},
\end{equation}
where \(\chi^2_{1,1-\alpha}\) is the
\((1-\alpha)\)-quantile of \(\chi_1^2\).

\section{Identification and inference for ISST-H}\label{sec:theory}
Exact support recovery connects invariant-support learning
with the inferential guarantees of ISST-H.
Under the corresponding recovery conditions, the
estimated-support statistic coincides with its known-support
counterpart with probability tending to one, allowing
asymptotic calibration and power guarantees to transfer
without sample splitting.
For local alternatives, this transfer relies on recovery
along the alternative sequence, with additional signal
requirements when weak invariant covariates enter the model.

\subsection{Identification and exact support recovery}
\label{sec:hd-regime}

Sparsity regularization yields variable-selection consistency
for environment-invariant linear least squares \citep{fan2024},
and a sparsity-penalized extension of FAIR is discussed in
\citet[Appendix~A.7]{gu2025}. We establish exact support
recovery for the cardinality-penalized ReLU-sieve estimator
\(\widehat S^{\rm H}\) in \eqref{eq:fair_emp}.
Under the identification conditions, supports in the candidate
family considered below that omit true coordinates or alter
the target conditional mean have a larger population profile
than \(S^\star\).
By contrast, strict supersets of \(S^\star\) that preserve
the target conditional mean in every environment have the
same population profile and must be distinguished by the
cardinality penalty.

For support comparisons, put
\(m_n=\min\{p_n,\lceil C_{\rm loc}/\lambda_n\rceil\}\) and
\(\mathscr S_n(m_n)=\{S\mathrel{\subseteq}[p_n]:|S|\le m_n\}\), where
\(C_{\rm loc}>0\) is the sufficiently large fixed constant chosen
in Appendix~\ref{app:profile-notation}.
Lemma~\ref{lem:penalty-localization} places \(\widehat S^{\rm H}\)
in this family with probability tending to one, and
\(S^\star\in\mathscr S_n(m_n)\) eventually.

For a support \(S\mathrel{\subseteq}[p_n]\), write
\(G^{(e,S)}(x_S)=E_e(Y^{(e)}\mid X_S^{(e)}=x_S)\) and
\(\bar G^{(S)}(X_S)=E(Y\mid X_S)\).
Let \(\|h\|_{2,e}^2=E_e\{h(X_S^{(e)})^2\}\) and
\(\|h\|_{2,\bar P}^2=\sum_e\pi_e\|h\|_{2,e}^2\).
Define the augmentation gain
\(b(S)=\|\bar G^{(S\cup S^\star)}-g^\star\|_{2,\bar P}^2\),
the conditional-mean heterogeneity
\(d(S)=\sum_e\pi_e\|G^{(e,S)}-\bar G^{(S)}\|_{2,e}^2\),
and the loss of pooled predictive variation
\(r(S)=\|\bar G^{(S\cup S^\star)}-\bar G^{(S)}\|_{2,\bar P}^2\).
Let \(\kappa_n^{\rm id}>0\) be the identification margin
defined in \eqref{eq:identification-margin}.
Proposition~\ref{prop:population-decomposition} gives
\(\mathcal R_\gamma(S)-\mathcal R_\gamma(S^\star)
\ge\kappa_n^{\rm id}\) for every \(S\in\mathscr S_n(m_n)\)
that omits true coordinates or changes the target conditional
mean in at least one environment.
By contrast, a support containing \(S^\star\) and satisfying
\(G^{(e,S)}(X_S)=g^\star(X_{S^\star})\) almost surely in every
environment has the same population profile as \(S^\star\).
For a strict superset of this kind, the cardinality penalty
introduces the positive difference
\(\lambda_n(|S|-s^\star)\).

The predictor sieve \(\mathcal G_{S,n}\) consists of fully
connected ReLU networks on \(X_S\), with depth at most \(L_n\),
width at most \(N_n\), and output clipped to \([-B_g,B_g]\).
The adversarial sieve \(\mathcal F_{e,S,n}\) has corresponding
depth, width, and output bounds \(L_n+2\), \(2N_n\), and
\(2B_g\).
The common architecture and fixed bound \(B_g\) satisfy
Assumption~\ref{c7}.
Use the approximation and complexity quantities from
Appendix~\ref{app:relu-sieve-notation}:
\(a_{{\rm NN},n}\) is the deterministic uniform-norm
approximation error bound in \eqref{eq:nn-approximation-scale} for the ReLU sieves, which applies
uniformly to \(\bar G^{(S)}\) and \(G^{(e,S)}\) over
\(S\in\mathscr S_n(m_n)\) and \(e\in\mathcal E\),
while \(V_n(k)\) is the network pseudo-dimension upper bound in \eqref{WV}
for a support of size \(k\).
With \(n_{\min}=\min_e n_e\), the complexity index and
comparison scale 
are
\[
\begin{aligned}
 D_{n,p_n}
 &=V_n(m_n)\log^2(en)
   +\log\left\{\sum_{k=0}^{m_n}\binom{p_n}{k}\right\}
   +\log n,\\
 \delta_{n,p_n}
 &=C_{\rm app}(1+\gamma)a_{{\rm NN},n}^2
   +C_{\rm ep}(1+\gamma)
   \left\{
   \sqrt{\frac{D_{n,p_n}}{n_{\min}}}\right.\\
   &\qquad\qquad\qquad
   \left.
   +\frac{D_{n,p_n}\log(en)}{n_{\min}}
   \right\},
\end{aligned}
\]
where \(C_{\rm app}\) and \(C_{\rm ep}\) are fixed constants.
The index \(D_{n,p_n}\) combines the complexity of the ReLU
sieves with the logarithm of the number of candidate supports
in \(\mathscr S_n(m_n)\).

More explicitly, \(V_n(m_n)\log^2(en)\) is the network-complexity term, the logarithmic support-count term is the support-search entropy, and \(\log n\) is a high-probability term. In \(\delta_{n,p_n}\), the first term is the approximation error, and the two terms in braces are sampling-error terms. Under \(\lambda_n\to0\) and \(\rho_{n,p_n}<\lambda_n\), we have \(\delta_{n,p_n}\to0\).
The first term in \(\delta_{n,p_n}\) controls sieve
approximation error, while the remaining terms control
sampling fluctuations uniformly over this support family.
For support comparisons, define
\(\rho_{n,p_n}=2\delta_{n,p_n}\).
By Lemma~\ref{lem:uniform-profile}
in Appendix~\ref{app:recovery-notation}, the empirical
profile uniformly approximates the population profile
over \(\mathscr S_n(m_n)\) with error bounded by
\(\delta_{n,p_n}\) with probability tending to one.
Consequently, the error in comparing the empirical
and population profile differences is bounded by
\(\rho_{n,p_n}\) in \eqref{eq:proof-basic-comparison}, uniformly over
\(\mathscr S_n(m_n)\).
The following theorem gives sufficient conditions on the invariance regularization parameter
\(\gamma\) and the sparsity regularization parameter
\(\lambda_n\) that
ensure that the global minimizer \(\widehat S^{\rm H}\)
recovers \(S^\star\) with probability tending to one.
\begin{theorem}[Exact invariant-support recovery]
\label{thm:stable-screening}
Assume that Assumptions~\ref{c1}--\ref{c7} hold, with \(s^\star\ge1\), and that \(\gamma\) and \(\lambda_n\) satisfy
 \begin{equation}\label{eq:gamma-support-recovery}
 \gamma_n^\star
 =\sup_{\substack{S\mathrel{\subseteq}[p_n]\\b(S)>0}}
   \frac{b(S)}{d(S)},
 \qquad
 \bar\gamma^\star=\sup_n\gamma_n^\star,
 \qquad
 \gamma>(1+\delta_\gamma)\bar\gamma^\star
\end{equation}
for some fixed \(\delta_\gamma>0\), and 
 \begin{equation}\label{eq:lambda-support-recovery}
 \lambda_n\to0,\qquad
 \rho_{n,p_n}
 <\lambda_n
 <\frac{\kappa_n^{\rm id}-\rho_{n,p_n}}{s^\star}
 \quad\text{for all sufficiently large }n.
\end{equation}
Then the global minimizer \(\widehat S^{\rm H}\)   in
\eqref{eq:fair_emp} satisfies 
\begin{equation}
 P(\widehat S^{\rm H}=S^\star)\longrightarrow1,
 \qquad
 P\{|\widehat S^{\rm H}|=s^\star\}\longrightarrow1.
 \label{eq:exact-support-recovery}
\end{equation}
\end{theorem}
The second assertion in \eqref{eq:exact-support-recovery} is an immediate consequence of the first and is recorded because it is used in the local analysis. The \(\lambda_n\) window is nonempty for all sufficiently large \(n\) if \(\kappa_n^{\rm id}>(s^\star+1)\rho_{n,p_n}\).
Nonemptiness in the limit also requires \(\delta_{n,p_n}\to0\). Since \(\delta_{n,p_n}\ge C_{\rm ep}(1+\gamma)\{D_{n,p_n}/n_{\min}\}^{1/2}\), this imposes \(D_{n,p_n}=o(n_{\min})\), an upper restriction on the network dimensions that is additional to the lower bounds in Assumption~\ref{c7}(iii) and is maintained in the growth calculations below.
The condition \(\gamma>(1+\delta_\gamma)\bar\gamma^\star\) uses a supremum over \(n\). It is stronger than a pointwise condition; if only \(\gamma>(1+\delta_\gamma)\limsup_n\gamma_n^\star\) is available, the proof still applies for all sufficiently large \(n\), so the global supremum can be replaced by the limsup.
In fact Assumption~\ref{c6} gives \(\Delta_{\gamma,n}\ge2\kappa_n^{\rm id}>0\) for every \(n\), hence \(\gamma\ge\gamma_n^\star\) for every \(n\) and \(\gamma\ge\bar\gamma^\star\). The factor \((1+\delta_\gamma)\) is not used in the proof of Theorem~\ref{thm:stable-screening} and only records a strict slack, so the condition may be read as \(\gamma>\bar\gamma^\star\) with \(\bar\gamma^\star=\sup_n\gamma_n^\star\).
The lower bound on the invariance regularization parameter
\(\gamma\) ensures that the invariance penalty is sufficiently
strong to offset the pooled prediction gain from including
additional covariates that induce non-invariant conditional means.
Specifically, \eqref{eq:gamma-support-recovery} gives
\(\gamma d(S)>b(S)\) for every support \(S\) with \(b(S)>0\).
This pointwise comparison controls the sign of \(\gamma d(S)-b(S)\); the uniform positive margin is supplied separately by Assumption~\ref{c6} through \(\kappa_n^{\rm id}>0\).
Adding redundant variables to \(S^\star\) leaves the
population profile unchanged.
When the uniform error bound holds, the empirical profile
can decrease by at most \(\rho_{n,p_n}\), whereas each
additional variable increases the penalty by \(\lambda_n\).
The lower bound \(\lambda_n>\rho_{n,p_n}\) in
\eqref{eq:lambda-support-recovery} therefore ensures that
such additions increase the penalized empirical criterion on the uniform-comparison event \(\mathcal B_n\) in \eqref{eq:uniform-comparison-event}.
The upper bound prevents true coordinates from being
discarded merely to reduce the cardinality penalty.
Within the localized candidate family, omitting true
coordinates increases the population profile by at least
\(\kappa_n^{\rm id}\), while the penalty can decrease by
at most \(s^\star\lambda_n\).
The requirement
\(\kappa_n^{\rm id}>s^\star\lambda_n+\rho_{n,p_n}\)
ensures that this population loss still outweighs the
penalty saving after allowing for profile-comparison error.

\begin{remark}
To illustrate the allowable growth of \(p_n\), consider
the null or a fixed alternative for which the identification margin satisfies
\(\liminf_{n\to\infty}\kappa_n^{\rm id}>0\). Under the remaining assumptions of Theorem~\ref{thm:stable-screening}, with \(\lambda_n\asymp(\log n)^{-a}\) for \(0<a<1/2\) and a compatible choice of the ReLU architecture, the recovery window holds when
\(
\log p_n=o\!\left\{\frac{n}{(\log n)^{1+2a}}\right\}.
\)

Theorem \ref{thm:stable-screening} shows that, under conditions that ensure exact recovery of the true support, the test statistic based on the estimated support coincides with its known-support counterpart with probability tending to 1. Consequently, null calibration and power results for the
known-support test transfer to the estimated-support test
whenever support recovery holds under the corresponding law.
\end{remark}
\subsection{Asymptotic properties of the statistic}

\subsubsection{Null and fixed alternative hypotheses}
\label{sec:oracle-null}

\begin{theorem}[Null distribution and asymptotic calibration]
\label{thm:null-clt}
Suppose the conditions of Theorem~\ref{thm:stable-screening}
hold under \(H_0\), and Assumptions~\ref{c8}--\ref{c9}
hold at \(S^\star\), with \(s^\star\ge1\).
Let \(c_{1n},c_{2n}>0\) satisfy
\(
 c_{1n},c_{2n}\to0,
n^2c_{1n}c_{2n}\to\infty,
\)
and fix \(\tau_{\rm q}\in(0,1)\). Then
\begin{equation}\label{eq:end-to-end-null-limit}
T_n(\widehat S^{\rm H})\Rightarrow\chi_1^2.
\end{equation}
\end{theorem}
\begin{remark}[Calibration error decomposition]
\label{rem:calibration-error}
For every fixed \(\alpha\in(0,1)\), the support-recovery event and the triangle inequality give
\[
\left|P\{\phi_{n,\alpha}^{\rm H}=1\}-\alpha\right|
\le P(\widehat S^{\rm H}\ne S^\star)
+P(\widehat q_{S^\star}\ne0)
+\left|P\!\left\{
\frac{n\widehat V_0(S^\star)^2}{\widehat\sigma_0^2(S^\star)}
>\chi^2_{1,1-\alpha}\right\}-\alpha\right|.
\]
The first term tends to zero by Theorem~\ref{thm:stable-screening}. The second term is the branch-selection error; it tends to zero by the branch-consistency statement in Theorem~\ref{thm:q-consistency}(i). The third term is the calibration error of the studentized weighted moment at the true support, which is handled by Lemma~\ref{lem:null-clt} of Appendix~\ref{app:fixed-support-results}. On the event where both the support is recovered and the zero branch is selected, the rejection indicator $\phi_{n,\alpha}^{\rm H}$ coincides with the indicator of the event in the third probability, so the triangle inequality gives the displayed bound. Its proof is given in Appendix~\ref{app:proofs-fixed}. This decomposition does not require independence between support learning and residual testing, so sample splitting is unnecessary under the stated conditions.
\end{remark}

Theorem~\ref{thm:null-clt} establishes that ISST-H retains the \(\chi_1^2\) null limit after support estimation. To characterize power against fixed alternatives, write \(\Delta_{S^\star}(x)=g^\star(x)-m_{S^\star}(x,\theta_{S^\star})\) for the conditional-mean discrepancy remaining after parametric fitting. Define \(c_\Delta=E\{\Delta_{S^\star}(X_{S^\star})^2\bar p(X_{S^\star})\}\) and \(\Sigma_{01}:=\sigma_0^2(S^\star)=E\{R_{S^\star}^{2}\psi_{S^\star}(X_{S^\star})^{2}\}\). Here \(c_\Delta\) measures the density-weighted squared discrepancy, while the second moment \(\Sigma_{01}\) is the probability limit of \(\widehat\sigma_0^2(S^\star)\) under the stated conditions.

\begin{theorem}[Consistency against detectable fixed alternatives]
\label{thm:fixed-alt}
Consider a fixed alternative under which the conditions of
Theorem~\ref{thm:stable-screening} hold.
Suppose Assumptions~\ref{c8}--\ref{c10} and \ref{TM} hold at \(S^\star\),
with \(s^\star\ge1\). Let \(c_{1n},c_{2n}>0\) satisfy
\(
 c_{1n},c_{2n}\to0,
n^2c_{1n}c_{2n}\to\infty,
\)  and fix \(\tau_{\rm q}\in(0,1)\).
 Then
\begin{equation}\label{eq:fixed-alternative-limit}
 \frac{T_n(\widehat S^{\rm H})}{n}
 \stackrel p\longrightarrow\frac{c_\Delta}{\Sigma_{01}}>0.
\end{equation}
\end{theorem}

Theorem~\ref{thm:fixed-alt} establishes that learning the
invariant support preserves consistency against the stated
fixed alternatives. With probability tending to one, the adaptive rule selects
the kernel component, which detects the conditional-mean
discrepancy remaining after parametric fitting.
This discrepancy generates linear growth in
\(T_n(\widehat S^{\rm H})\), so the test rejects the
misspecified parametric model with probability tending
to one at every fixed significance level \(\alpha\in(0,1)\).
\begin{remark}[Complementarity of the two test components]
\label{rem:TM-role}
\emph{(i)}
Under the remaining conditions of
Theorem~\ref{thm:fixed-alt}, if \(V_0(S^\star)\ne0\),
then \(c_\Delta>0\). Both test components therefore yield
consistent tests, regardless of branch selection.
Thus, Assumption~\ref{TM} ensures the kernel-branch
limit in \eqref{eq:fixed-alternative-limit} but is
unnecessary for consistency in this case.

\smallskip
\noindent
\emph{(ii)}
However, the weighted-moment component may fail to detect
departures that are orthogonal to the weight function
under the pooled covariate distribution, in which case
\[
    V_0(S^\star)
    =
    E\{\Delta_{S^\star}(X_{S^\star})
    w(X_{S^\star})\}=0.
\]
For such departures, the kernel conditional-moment component
can still detect the alternative whenever \(c_\Delta>0\),
provided that it is selected with probability tending to one.
Under the remaining conditions of Theorem~\ref{thm:fixed-alt},
Assumption~\ref{TM} ensures that
\(P(\widehat q_{S^\star}>0)\to1\),
thereby guaranteeing consistent detection of these
alternatives by the hybrid test.
\end{remark}

\subsubsection{Local alternative hypotheses}
\label{sec:local-alternatives}

Local alternatives distinguish departures within the
baseline support from those introducing weak invariant coordinates.
Let $S_0$ be the fixed baseline support and $S_\ell$
the set of coordinates on which the fixed departure
$\ell$ genuinely depends.
Write \(S_{\mathrm w}=S_\ell\setminus S_0\) for the
additional coordinates introduced by the departure.
Under the stated identification conditions, the target
support is
\(S^\star=S_0\cup S_\ell=S_0\,\dot\cup\,S_{\mathrm w}\)
when \(\eta_n\ne0\), whereas \(S^\star=S_0\) when
\(\eta_n=0\).
Under the local alternatives, the coordinates in
\(S_{\mathrm w}\) enter through the vanishing signal in
\begin{equation}
 Y^{(e)}
 =m_{S_0}(X_{S_0}^{(e)},\theta_0)
 +\eta_n\ell(X_{S_\ell}^{(e)})
 +\varepsilon^{(e)},
 \qquad
 \eta_n\to0,
 \qquad
 E_e(\varepsilon^{(e)}\mid X_{S^\star}^{(e)})=0.
 \label{eq:local-alternative}
\end{equation}
Along the local alternative sequence, the common conditional
mean is
\(
 g_n^\star(x_{S^\star})
 =m_{S_0}(x_{S_0},\theta_0)+\eta_n\ell(x_{S_\ell}).
\)
Under Assumption~\ref{c2}, the error satisfies
$E_e(\varepsilon^{(e)}\mid X_{S^\star}^{(e)})=0$
along the local alternative sequence.

Fix the invariance parameter \(\gamma\) as in
\eqref{eq:gamma-support-recovery} and evaluate the
profile-comparison bound \(\rho_{n,p_n}\).
Within the candidate family used for support recovery,
the stated conditions distinguish the target support
from three types of competing supports: those omitting
relevant variables, those including variables that induce
non-invariant conditional means, and those containing
redundant covariates.
If \(S\) retains all baseline coordinates in \(S_0\) but
omits at least one weak coordinate in \(S_{\mathrm w}\),
\eqref{eq:local-gap-lower} gives a gap of at least
\(\underline c_{\mathrm w}\eta_n^2\), where
\(\underline c_{\mathrm w}>0\) is fixed.
If \(S\) omits at least one baseline coordinate, the gap
is at least \(\kappa_{0,n}^{\rm miss}\), defined in
\eqref{eq:kappa-0-miss}.
Finally, if \(S\) contains \(S^\star\) but includes additional
covariates that change the conditional mean away from
\(g_n^\star(X_{S^\star})\) in at least one environment,
the gap is at least \(\kappa_n^{\rm unst,w}\), defined in
\eqref{eq:kappa-unst-w}.
To exclude redundant covariates while retaining both the
baseline and weak invariant covariates, set the sparsity regularization parameter \(\lambda_n>0\) so that the following
sufficient conditions hold for all sufficiently large \(n\):
{\small
\begin{subequations}\label{eq:weak-retention-condition}
 \begin{align}
 \lambda_n&\to0,\qquad \rho_{n,p_n}<\lambda_n,\\
 \rho_{n,p_n}+|S_{\mathrm w}|\lambda_n
 &<\underline c_{\mathrm w}\eta_n^2
 \qquad\text{if }S_{\mathrm w}\ne\varnothing,
 \label{eq:local-weak-block-condition}\\
 \rho_{n,p_n}+s^\star\lambda_n
 &<\kappa_{0,n}^{\rm miss}
 \qquad\text{if }S_0\ne\varnothing,\\
 \rho_{n,p_n}&<\kappa_n^{\rm unst,w}.
 \end{align}
\end{subequations}}
In words, the weak covariates must be strong enough to be retained against the cardinality penalty and the profile-comparison error, the baseline support must be protected by the omission margin, and non-invariant augmentations must be excluded. Such a \(\lambda_n\) exists for all sufficiently large \(n\) if \(\underline c_{\mathrm w}\eta_n^2>\rho_{n,p_n}(1+|S_{\mathrm w}|)\), \(\kappa_{0,n}^{\rm miss}>\rho_{n,p_n}(1+s^\star)\), and \(\rho_{n,p_n}<\kappa_n^{\rm unst,w}\); these inequalities are compatible in the regime described in Remark~\ref{rem:selection-detection-boundary}.
The following corollary shows that, under these conditions
and the stated assumptions, \(\widehat S^{\rm H}\) recovers
\(S_0\cup S_{\mathrm w}\) with probability tending to one
along the local alternative sequence.

\begin{coro}[Weak-block recovery]
\label{thm:local-screen}
Suppose Assumptions~\ref{c1}--\ref{c7} and \ref{c11} hold along the local alternative sequence \eqref{eq:local-alternative}, and suppose that the local separation conditions \eqref{eq:local-gap-lower} and \eqref{eq:local-remainder-margin} stated in Appendix~\ref{app:local-notation} hold. Assume that \(\gamma\) and \(\lambda_n\) satisfy \eqref{eq:gamma-support-recovery} and \eqref{eq:weak-retention-condition}, respectively.
Let \(\widehat S^{\rm H}\) be a global minimizer in
\eqref{eq:fair_emp}. Then, under this local sequence,
\[
 P\!\left\{
 \widehat S^{\rm H}=S_0\cup S_{\mathrm w}
 \right\}\longrightarrow1, \qquad
 P\{|\widehat S^{\rm H}|=s^\star\}\longrightarrow1.
\]
Here \(S_0\dot\cup S_{\mathrm w}=S^\star\) is the target support along the local sequence.
\end{coro}
Corollary~\ref{thm:local-screen}
reduces the local power analysis to that of the
known-support statistic \(T_n(S^\star)\).
For brevity, write
\(\dot m=\dot m_{S^\star}(X_{S^\star},\theta_0^{\rm ext})\),
\(\ell=\ell(X_{S_\ell})\), and
\(w=w(X_{S^\star})\),
where \(\theta_0^{\rm ext}\in\Theta_{S^\star}\) is the parameter
representing the baseline mean in Assumption~\ref{c11}.
At the baseline, write
\(
\Gamma_0^\star=E(\dot m\dot m^\top),
 b_0^\star=E(\dot m w)\), and \(
 \psi^\star(X_{S^\star})=w-\dot m^\top(\Gamma_0^\star)^{-1}b_0^\star.
\)
The baseline population counterpart of the studentizing factor
\(\widehat\sigma_0^2(S^\star)\) is
\(
(\sigma_0^\star)^2
 =E\!\left[\varepsilon^2\{\psi^\star(X_{S^\star})\}^2\right].
\)
Define
\begin{align*}
 \mu_0^\star
 &=
 E(\ell w)
 -(b_0^\star)^\top
  (\Gamma_0^\star)^{-1}E(\dot m\ell),\\
 \mu_1^\star
 &=
 E\!\left[
 \left\{
 \ell-\dot m^\top
       (\Gamma_0^\star)^{-1}E(\dot m\ell)
 \right\}^{2}\bar p(X_{S^\star})
 \right]/(\sigma_0^\star)^2,\\
 \Sigma_1^\star
 &=
 2\left\{
 \int_{\mathbb R^{s^\star}}K_{s^\star}(u)^2\,du
 \right\}
 \left\{
 \int_{\mathbb R^{s^\star}}
 \bigl[E(\varepsilon^2\mid X_{S^\star}=x)\bigr]^2
 \bar p(x)^2\,dx
 \right\},\\
 \operatorname{var}^\star
 &=
 \Sigma_1^\star/(\sigma_0^\star)^4.
\end{align*}
Here \(\mu_0^\star\) is the first-order weighted-moment signal after parametric refitting, \(\mu_1^\star\) is the normalized kernel signal, \(\Sigma_1^\star\) is the kernel-noise variance, and \(\operatorname{var}^\star\) is the normalized kernel variance. Equivalently, \(\mu_1^\star\) is the integral
\[
\mu_1^\star
=\frac{1}{(\sigma_0^\star)^2}
\int_{\mathbb R^{s^\star}}
\left[
\ell(x_{S_\ell})-\dot m(x)^\top(\Gamma_0^\star)^{-1}E(\dot m\ell)
\right]^2
\bar p(x)^2\,dx.
\]
Using the support-recovery result in
Corollary~\ref{thm:local-screen}, we obtain the following
asymptotic characterization of \(T_n(\widehat S^{\rm H})\)
under local alternatives with different decay rates of
\(\eta_n\), subject to the stated signal and ridge conditions.

\begin{theorem}[Local asymptotic behavior with an estimated invariant support]
\label{thm:local-power}
Suppose Assumptions~\ref{c10} and~\ref{c11}
and the conditions of Corollary~\ref{thm:local-screen}
hold along \eqref{eq:local-alternative},
with \(S_{\mathrm w}=S_\ell\setminus S_0\) and
\(s^\star=|S_0\cup S_{\mathrm w}|\ge1\).
Write \(h_n^\star=h_{n,s^\star}\) and
\(t_n=\sqrt n\,(h_n^\star)^{s^\star/4}\eta_n\).
Let \(c_{1n},c_{2n}>0\) tend to zero,
and fix \(\tau_{\rm q}\in(0,1)\).

\begin{enumerate}[(i)]
\item
If \(S_\ell\subseteq S_0\),
\(\sqrt n\,\eta_n\to\kappa\in[0,\infty)\),
and \(n^2c_{1n}c_{2n}\to\infty\), then
\[
 T_n(\widehat S^{\rm H})\Rightarrow
 \chi_1^2\!\left(
 \frac{\kappa^2(\mu_0^\star)^2}{(\sigma_0^\star)^2}
 \right).
\]

\item
Let \(\widetilde M^\star\) denote the local residual-target
matrix defined in Appendix~\ref{app:local-fit-notation}.
Suppose that \(\widetilde M^\star\ne0\),
\(\eta_n\to0\), \(\sqrt n\,\eta_n\to\infty\), and
\(c_{1n}c_{2n}=o(\eta_n^4)\).
If \(t_n\to t\in[0,\infty)\), then
\[
 \frac{T_n(\widehat S^{\rm H})}
      {(h_n^\star)^{-s^\star/2}}
 \Rightarrow
 |N(t^2\mu_1^\star,\operatorname{var}^\star)|.
\]

\item
Suppose that \(\widetilde M^\star\ne0\),
\(c_{1n}c_{2n}=o(\eta_n^4)\), and
\(t_n\to\infty\). Then
\[
 \frac{T_n(\widehat S^{\rm H})}{n\eta_n^2}
 \stackrel p\longrightarrow\mu_1^\star>0,
\]
where \(S_\ell\subseteq S_0\) or
\(S_{\mathrm w}=S_\ell\setminus S_0\ne\varnothing\),
subject to the recovery conditions in the theorem.
\end{enumerate}
\end{theorem}

Part~(ii) characterizes the finite-\(t\) regime
\(t\in[0,\infty)\) under the stated signal,
support-recovery, and ridge conditions.
In particular, the requirement
\(\sqrt n\,\eta_n\to\infty\) distinguishes the case
\(t=0\) in part~(ii) from the regime in part~(i).
In particular, \(t=0\) yields the central folded-normal
limit, whereas for \(0<t<\infty\), the kernel signal and
the \(U\)-statistic noise are of the same order.
The case \(t=1\) corresponds to
\(\eta_n\sim n^{-1/2}(h_n^\star)^{-s^\star/4}\).
By comparison, \(\kappa=1\) in part~(i) corresponds to
the \(n^{-1/2}\) local rate for the weighted-moment
component.
The condition \(\widetilde M^\star\ne0\) requires
that the local departure remaining after parametric
refitting be detectable through at least one of the
first- or second-order residual moments.
It also implies \(\mu_1^\star>0\), so the limiting
kernel signal \(t^2\mu_1^\star\) is positive
for every \(t>0\). 

\begin{remark}[Rejection probabilities in the local regimes]
\label{rem:local-rejection-probabilities}
In part~(i),
\(T_n(\widehat S^{\rm H})\Rightarrow
\chi_1^2(\kappa^2(\mu_0^\star)^2/(\sigma_0^\star)^2)\),
so the rejection probability tends to
\[
 P\left\{
 \chi_1^2\!\left(
 \frac{\kappa^2(\mu_0^\star)^2}{(\sigma_0^\star)^2}
 \right)>\chi^2_{1,1-\alpha}
 \right\},
\]
which lies strictly between \(\alpha\) and one when
\(\kappa\mu_0^\star\ne0\) and equals \(\alpha\)
when \(\kappa\mu_0^\star=0\).
In part~(ii), the baseline condition in
Assumption~\ref{c11} gives
\[
 0<(\sigma_0^\star)^2
 =\int_{\mathbb R^{s^\star}}
 \{\psi^\star(x)\}^2v(x)\bar p(x)\,dx,
\]
where \(v(x)=E(\varepsilon^2\mid X_{S^\star}=x)\).
Thus \(v(x)\bar p(x)>0\) on a set of positive
Lebesgue measure, implying \(\Sigma_1^\star>0\)
by \eqref{eq:local-kernel-constants}.
Consequently, the folded-normal limit has no atom
at zero, even when \(t=0\).
Since \((h_n^\star)^{-s^\star/2}\to\infty\),
it follows that
\(T_n(\widehat S^{\rm H})\to_p\infty\).
In part~(iii), the same conclusion follows from
\(n\eta_n^2\to\infty\) and \(\mu_1^\star>0\).
Hence the rejection probability tends to one
in both parts.
\end{remark}
\begin{remark}[Additional coordinates and local-power guarantees]
\label{rem:selection-detection-boundary}
When \(S_{\mathrm w}\ne\varnothing\), our sufficient
conditions for exact support recovery include the
weak-signal retention condition
\eqref{eq:local-weak-block-condition}.
Combined with the comparison-error bound in
Section~\ref{sec:hd-regime}, this condition implies
\(
 \eta_n^2
 >\rho_{n,p_n}/\underline c_{\mathrm w}
 \ge c\sqrt{D_{n,p_n}/n_{\min}},
\)
and hence
\(
 \eta_n
 \ge c\{D_{n,p_n}/n_{\min}\}^{1/4}.
\)
Here \(c>0\) is independent of \(n\) and may differ
between inequalities.
This signal requirement determines which local limits
are covered by our recovery guarantees.
Since \(t_n=\sqrt n\,(h_n^\star)^{s^\star/4}\eta_n\),
we have
\(
 t_n^2
 \ge c\sqrt{n(h_n^\star)^{s^\star}D_{n,p_n}}
 \longrightarrow\infty,
\)
using \(n_{\min}\le n\), \(D_{n,p_n}\ge\log n\),
and the bandwidth condition in Assumption~\ref{c10}.
Thus, when additional weak invariant coordinates are
present, the stated recovery conditions force the local
sequence into the stronger-signal regime \(t_n\to\infty\).
The guaranteed transfer of known-support power is
therefore restricted to
Theorem~\ref{thm:local-power}(iii), subject to its
remaining conditions.
By contrast, when \(S_{\mathrm w}=\varnothing\), this
additional signal requirement is absent, and the regimes
in parts~(i) and~(ii) may also apply under their
respective conditions.
The restriction for \(S_{\mathrm w}\ne\varnothing\)
describes the scope of our sufficient recovery conditions;
it does not imply that weaker alternatives introducing
new coordinates are undetectable.
In practice, if the new covariates are too weak for this signal requirement, the test may still detect the departure, but the theory does not guarantee exact support recovery; a larger sample or a sensitivity analysis is then needed. The constants in the displayed inequalities are universal and do not depend on \(n\).
\end{remark}

\section{Algorithms and computational implementation}
\label{sec:computation}

ISST-H provides the ideal hard-support formulation analyzed
in Section~\ref{sec:theory}.
For computation, we replace its discrete support search
with a soft-gated relaxation, ISST-S.
Following the shared-gate optimization framework of
\citet{gu2025}, we augment the training objective with
a differentiable sparsity penalty.
We use \(\widehat S^{\rm GB}\) to denote the support
estimate produced by the soft-gating implementation
of ISST-S.

\subsection{ISST-H algorithm}
\label{sec:hard-support-algorithm}

ISST-H selects \(\widehat S^{\rm H}\) as a measurable global
minimizer of the penalized empirical profile
\(\widehat{\mathcal R}^{\rm sv}_{\gamma,n}(S)+\lambda_n|S|\)
over all candidate supports, as defined in \eqref{eq:fair_emp}.
It then fits the prescribed parametric model on the selected
coordinates and uses the resulting residuals to compute
\(T_n(\widehat S^{\rm H})\) in \eqref{eq:Tn-selected}.
Algorithm~\ref{alg:hard-support-test} summarizes this construction.
We use the convention 
that if \(\widehat S^{\rm H}=\varnothing\), then \(T_n(\varnothing)=0\) and the null is not rejected.

\begin{algorithm}[!htbp]
\caption{ISST-H: the ideal hard-support version of ISST.}
\label{alg:hard-support-test}
\small
\begin{algorithmic}[1]
\REQUIRE Samples \(\{\mathcal D_e\}_{e\in\mathcal E}\), where
\(\mathcal D_e
=\{(X_i^{(e)},Y_i^{(e)})\}_{i=1}^{n_e}\);
predictor classes
\(\{\mathcal G_{S,n}\}_{S\subseteq[p_n]}\)
and adversarial classes
\(\{\mathcal F_{e,S,n}\}_{e\in\mathcal E,\,
S\subseteq[p_n]}\);
invariance regularization parameter \(\gamma>0\)
and sparsity regularization parameter \(\lambda_n>0\);
parametric families
\(\{m_S(\cdot,\theta):\theta\in\Theta_S\}\)
for every nonempty \(S\subseteq[p_n]\);
ridge parameters \(c_{1n},c_{2n}>0\);
branch-selection threshold \(\tau_{\rm q}\in(0,1)\);
weight function
\(w(x_S)\);
kernels \(K_{d_S}\) and
bandwidths \(h_{n,d_S}>0\);
significance level \(\alpha\in(0,1)\).
\FOR{each \(S\mathrel{\subseteq}[p_n]\)}
  \STATE Compute the empirical profile
  \(\widehat{\mathcal R}^{\rm sv}_{\gamma,n}(S)\)
  by solving the defining infimum--supremum problem globally,
  as specified in Section~\ref{sec:invariant-support-estimation}.
\ENDFOR
\STATE Select \(\widehat S^{\rm H}\) as a global minimizer of
\(\widehat{\mathcal R}^{\rm sv}_{\gamma,n}(S)+\lambda_n|S|\)
over \(S\subseteq[p_n]\), as in \eqref{eq:fair_emp},
breaking ties by choosing the lexicographically smallest index set.
\STATE Set \(S\leftarrow\widehat S^{\rm H}\).
\IF{\(\widehat S^{\rm H}=\varnothing\)}
  \RETURN \(\widehat S^{\rm H}=\varnothing\),
  \(T_n(\widehat S^{\rm H})=0\), and
  \(\phi_{n,\alpha}^{\rm H}=0\).
\ENDIF

\STATE Fit the prescribed parametric model by pooled least
squares as in \eqref{eq:theta-hat-support} to obtain
\(\widehat\theta_S\), and compute the residuals
\(\widehat R_{j,S}=Y_j-m_S(X_{j,S},\widehat\theta_S)\),
\(j=1,\ldots,n\).

\STATE Construct the target matrix \(\widehat M_S\)
using \eqref{eq:Mhat} and apply the rule in
\eqref{eq:tdrr} to obtain \(\widehat q_S\).

\STATE Compute the residual components
\(\widehat V_0(S)\) and \(\widehat V_1(S)\)
using \eqref{hatv0v1}, and the studentizing factor
\(\widehat\sigma_0^2(S)\).

\STATE Combine the residual components according to
\(\widehat q_S\) to obtain \(\widehat V_n(S)\)
as in \eqref{vns}, and form the standardized statistic
\(T_n(S)=n\widehat V_n(S)/\widehat\sigma_0^2(S)\)
as in \eqref{eq:Tn-selected}.
Use the convention in Section~\ref{sec:complete-residual-test} for singular \(\widehat\Gamma_S\) or a zero denominator.

\STATE Set
\(\phi_{n,\alpha}^{\rm H}
=\mathds 1\{T_n(S)>\chi^2_{1,1-\alpha}\}\).

\RETURN \(\widehat S^{\rm H}\),
\(T_n(\widehat S^{\rm H})\), and
\(\phi_{n,\alpha}^{\rm H}\).
\end{algorithmic}
\end{algorithm}

Algorithm~\ref{alg:hard-support-test} serves as a theoretical
benchmark.
An exhaustive implementation requires solving the profile
optimization problem globally for each of the \(2^{p_n}\)
candidate supports, making it impractical in high dimensions.
Each profile evaluation itself requires a nonconvex infimum--supremum solve, so the worst-case burden combines an exponential outer search with a nonconvex inner problem.
Related computational hardness results show that invariant
prediction can be challenging even in linear models
\citep{GuEtAl2025Computational}.
These computational considerations motivate ISST-S,
introduced in the next subsection, which replaces exhaustive
support search with finite-step optimization of a
Gumbel-relaxed objective.

\subsection{ISST-S algorithm}
\label{sec:gumbel-soft-implementation}

For ISST-S, we replace binary selection indicators with
differentiable Gumbel gates
\citep{JangEtAl2017,MaddisonEtAl2017}, following the
shared-gate construction of
\citet[Section~5.1 and Appendix~C.1]{gu2025}.
We augment the training objective with a differentiable
gate-count penalty to encourage sparse selection.
The resulting objective is optimized using Adam-based
stochastic gradient descent--ascent (SGDA).

Let \(g_\vartheta\) denote the common neural-network predictor,
with trainable weights and biases \(\vartheta\), and let
\(f_{\phi_e}^{(e)}\) denote the adversary in environment \(e\),
with parameters \(\phi_e\).
Write \(\boldsymbol\phi=(\phi_e)_{e\in\mathcal E}\).
The gate logits \(\omega=(\omega_1,\ldots,\omega_{p_n})^\top\)
determine the gate probabilities
\(\varpi_j(\omega)=\operatorname{sigmoid}(\omega_j)\),
where \(\operatorname{sigmoid}(u)=(1+\exp(-u))^{-1}\) is the logistic map.
For a fixed logit vector, let
\(G^{(1)}_j,G^{(0)}_j
\stackrel{\mathrm{i.i.d.}}{\sim}\operatorname{Gumbel}(0,1)\) and
\(L_j=G^{(1)}_j-G^{(0)}_j\), so that
\(P(L_j\le z)=e^{z}/(1+e^{z})\) and
\(L_j\sim\operatorname{Logistic}(0,1)\). The hard gate is the
indicator \(B_j=\mathds 1\{\omega_j+L_j>0\}\), and
\(\varpi_j(\omega)=P(B_j=1\mid\omega)=\operatorname{sigmoid}(\omega_j)\)
is its inclusion probability.

At each inner update of outer iteration \(t\), draw
\(G_{j,t}^{(0)},G_{j,t}^{(1)}
\stackrel{\mathrm{i.i.d.}}{\sim}\operatorname{Gumbel}(0,1)\)
independently across coordinates and updates.
Then set
\begin{equation}\label{eq:soft-gumbel-gate}
 A_{j,t}
 =\operatorname{sigmoid}\!\left\{
 \frac{\omega_{j,t}+G_{j,t}^{(1)}-G_{j,t}^{(0)}}{\tau_t}
 \right\},
 \qquad j=1,\ldots,p_n,
\end{equation}
where \(\omega_{j,t}\) is the current logit,
and the temperature \(\tau_t>0\) is fixed within outer
iteration \(t\).
Inner-update indices are suppressed.
The vector \(A_t=(A_{1,t},\ldots,A_{p_n,t})^\top\)
provides a continuous relaxation of binary selection.
Within each update, the same draw is applied to all
mini-batch observations across environments and shared
by the predictor and every adversary.
Write \(A=A_t\) for the current draw and \(\odot\) for
coordinatewise multiplication.

Let \(\mathcal B^{(e)}\subseteq\{1,\ldots,n_e\}\) index
the current mini-batch in environment \(e\), and write
\(\mathcal B=(\mathcal B^{(e)})_{e\in\mathcal E}\).
For \(i\in\mathcal B^{(e)}\), define the residual and
adversary output as
\[
 r_{i,A}^{(e)}
 =Y_i^{(e)}-g_\vartheta(A\odot X_i^{(e)}),
 \qquad
 a_{i,A}^{(e)}
 =f_{\phi_e}^{(e)}(A\odot X_i^{(e)}).
\]
The mini-batch prediction loss and adversarial term are
\begin{equation}\label{eq:soft-batch-fair}
\begin{aligned}
 \widehat{\mathcal L}_{\mathcal B}
 &=\frac12\sum_{e\in\mathcal E}
   \frac{\pi_{e,n}}{|\mathcal B^{(e)}|}
   \sum_{i\in\mathcal B^{(e)}}\{r_{i,A}^{(e)}\}^2,\\
 \widehat{\mathcal J}_{\mathcal B}
 &=\sum_{e\in\mathcal E}
   \frac{\pi_{e,n}}{|\mathcal B^{(e)}|}
   \sum_{i\in\mathcal B^{(e)}}
   \left[
     r_{i,A}^{(e)}a_{i,A}^{(e)}
     -\frac12\{a_{i,A}^{(e)}\}^2
   \right],
\end{aligned}
\end{equation}
with dependence on the current parameters and gate draw
suppressed.
To encourage sparse selection, define
\begin{align}
 \mathcal P_n(\omega)
 &=\lambda_n\sum_{j=1}^{p_n}\varpi_j(\omega),
 \label{eq:gumbel-count}\\
 \widehat{\mathcal Q}_{\mathcal B,t}^{\rm GB}
 &=\widehat{\mathcal L}_{\mathcal B}
   +\gamma\widehat{\mathcal J}_{\mathcal B}
   +\mathcal P_n(\omega),
 \label{eq:soft-saddle-objective}
\end{align}
where \(\sum_j\varpi_j(\omega)\) is the expected number
of active binary gates.
At a fixed temperature, the training target is the
expectation over the Gumbel draws of the full-data objective,
with minimization over \((\vartheta,\omega)\) and maximization
over \(\boldsymbol\phi\).
The full-data objective is obtained by setting
\(\mathcal B^{(e)}=\{1,\ldots,n_e\}\) in
\eqref{eq:soft-batch-fair}.

Training runs for \(T\) outer iterations, each consisting
of \(D\) Adam ascent steps in \(\boldsymbol\phi\) on
\(\widehat{\mathcal J}_{\mathcal B}\), followed by \(G\)
Adam descent steps in \((\vartheta,\omega)\) on
\(\widehat{\mathcal Q}_{\mathcal B,t}^{\rm GB}\)
\citep{KingmaBa2015}.
Mini-batches are read sequentially within each environment.
Whenever fewer observations remain than the prescribed
batch size, the data in that environment are reshuffled
and reading restarts from the beginning.

After training, let \(\omega_T\) denote the terminal logits and set
\[
 \widehat\varpi_j=\operatorname{sigmoid}(\omega_{j,T}),
 \quad j=1,\ldots,p_n,
 \qquad
 \widehat{\boldsymbol\varpi}
 =(\widehat\varpi_1,\ldots,\widehat\varpi_{p_n})^\top.
\]
Define
\begin{equation}\label{eq:terminal-gumbel-support}
 \widehat S^{\rm GB}
 =\begin{cases}
   \{j\in[p_n]:\widehat\varpi_j>\tau_{\rm gate}\},
     &\max_{j\in[p_n]}\widehat\varpi_j>\tau_{\rm gate},\\[1mm]
   \{j_{\max}\},
     &\text{otherwise},
  \end{cases}
 \qquad \tau_{\rm gate}\in(0,1).
\end{equation}
No coordinate is forced into the model during training;
the singleton fallback applies only when thresholding
selects no variables.

Finally, we fit the prescribed parametric model on all
pooled observations using the selected covariates, and apply the adaptive test statistic on
\(S=\widehat S^{\rm GB}\).
Compute \(\widehat q_S\) from \eqref{eq:Mhat} and \eqref{eq:tdrr}
with the same \(c_{1n},c_{2n},\tau_{\rm q}\).
With the same convention for exceptional samples as in Section~\ref{sec:complete-residual-test}, the statistic is
\[
 T_n^{\rm GB}{}:=T_n(\widehat S^{\rm GB})
 =\frac{n}{\widehat\sigma_0^2(S)}
 \left\{
  \widehat V_0(S)^2
     \mathds 1\{\widehat q_S=0\}
  +|\widehat V_1(S)|
     \mathds 1\{\widehat q_S>0\}
 \right\}.
\]
Algorithm~\ref{alg:soft-gumbel-sgda} summarizes the implementation.

\begin{algorithm}[!htbp]
\caption{ISST-S: the soft-gated implementation of ISST.}
\label{alg:soft-gumbel-sgda}
\small
\begin{algorithmic}[1]
\REQUIRE
Samples \(\{\mathcal D_e\}_{e\in\mathcal E}\);
predictor \(g_\vartheta\) and adversaries
\(\{f_{\phi_e}^{(e)}\}_{e\in\mathcal E}\);
regularization parameters \(\gamma,\lambda_n>0\);
iteration counts \(T,D,G\);
mini-batch size and Adam hyperparameters;
temperature schedule \(\{\tau_t\}_{t=0}^{T-1}\);
gate-selection threshold \(\tau_{\rm gate}\in(0,1)\);
parametric families
\(\{m_S(\cdot,\theta):\theta\in\Theta_S\}\)
for every nonempty \(S\subseteq[p_n]\);
ridge parameters \(c_{1n},c_{2n}>0\);
branch-selection threshold \(\tau_{\rm q}\in(0,1)\);
weight function
\(w(x_S)\);
kernels \(K_{d_S}\) and
bandwidths \(h_{n,d_S}>0\);
significance level \(\alpha\in(0,1)\).

\STATE  Initialize the predictor parameters \(\vartheta\),
the adversarial parameters \(\boldsymbol\phi\), and
the gate logits \(\omega\). Set up separate Adam optimizers for these parameter
groups and a mini-batch iterator for each environment
\(e\in\mathcal E\).

\FOR{\(t=0,\ldots,T-1\)}
  \STATE Set the temperature to \(\tau_t\).

  \FOR{\(k=1,\ldots,D\)}
    \STATE Read the next environment-wise mini-batches
    \(\mathcal B\) and draw a fresh shared gate \(A\)
    using \eqref{eq:soft-gumbel-gate}.

    \STATE Fix \(\vartheta,\omega\), detach \(A\) and
    the predictor output, and take one Adam ascent step
    in \(\boldsymbol\phi\) on
    \(\widehat{\mathcal J}_{\mathcal B}\)
    defined in \eqref{eq:soft-batch-fair}.
  \ENDFOR

  \FOR{\(\ell=1,\ldots,G\)}
  \STATE Read the next environment-wise mini-batches
  \(\mathcal B\) and draw a fresh differentiable shared
  gate \(A\) using \eqref{eq:soft-gumbel-gate}.

  \STATE Hold \(\boldsymbol\phi\) fixed and form
  \(\widehat{\mathcal Q}_{\mathcal B,t}^{\rm GB}\)
  in \eqref{eq:soft-saddle-objective}, including
  the sparsity penalty.

  \STATE Compute both gradients with respect to
  \(\vartheta\) and \(\omega\) at the current parameter
  values, retaining derivatives through the predictor
  and the adversaries with respect to their gated inputs.
  Then take one Adam descent step in each parameter block.
\ENDFOR
\ENDFOR

\STATE From the terminal logits \(\omega_T\), compute
\(\widehat\varpi_j=\operatorname{sigmoid}(\omega_{j,T})\),
\(j=1,\ldots,p_n\), and set
$\widehat S^{\rm GB}
=\{j\in[p_n]:\widehat\varpi_j>\tau_{\rm gate}\}$ if this set is
nonempty, and otherwise \(\widehat S^{\rm GB}=\{j_{\max}\}\), where
\(j_{\max}=\arg\max_{j\in[p_n]}\widehat\varpi_j\) with ties broken by
the smallest index. 

\STATE Set \(S\leftarrow\widehat S^{\rm GB}\).

\STATE Fit the prescribed parametric model by pooled
least squares as in \eqref{eq:theta-hat-support},
using the selected covariates without gating.
Obtain \(\widehat\theta_{S}\) and compute
\(\widehat R_{j,S}
=Y_j-m_S(X_{j,S},\widehat\theta_S)\),
\(j=1,\ldots,n\).

\STATE Compute \(\widehat M_S\) from \eqref{eq:Mhat}
and obtain \(\widehat q_S\) by the TDRR rule \eqref{eq:tdrr}.

\STATE Compute \(\widehat V_0(S)\) and
\(\widehat V_1(S)\) using \eqref{hatv0v1},
and the studentizing factor \(\widehat\sigma_0^2(S)\).
If \(\widehat\Gamma_S\) is singular or the denominator is zero, set \(T_n^{\rm GB}=0\) and skip the branch calculation below.

\IF{\(\widehat q_S=0\)}
  \STATE Set
  \(T_n^{\rm GB}
  =n\widehat V_0(S)^2/\widehat\sigma_0^2(S)\).
\ELSE
  \STATE Set
  \(T_n^{\rm GB}
  =n|\widehat V_1(S)|/\widehat\sigma_0^2(S)\).
\ENDIF

\STATE Set
\(\phi_{n,\alpha}^{\rm GB}
=\mathds 1\{T_n^{\rm GB}>\chi^2_{1,1-\alpha}\}\).

\RETURN \(\widehat{\boldsymbol\varpi}\),
\(\widehat S^{\rm GB}\), \(T_n^{\rm GB}\),
and \(\phi_{n,\alpha}^{\rm GB}\).
\end{algorithmic}

\end{algorithm}

\section{Monte Carlo experiments}\label{sec:monte-carlo}

We evaluate the finite-sample size and power of ISST-S
under linear and nonlinear invariant regression models.
Each configuration consists of two balanced environments,
with
\[
 n_1=n_2=n_0,\qquad
 n=2n_0,\qquad
 n_{\min}=n_0,
\]
so that \(\pi_{1,n}=\pi_{2,n}=1/2\).
Throughout this section, \(p_n\) denotes the number of
candidate covariates and \(n_0\) the sample size in each
environment, with \(p_n=\rho n_0\).
In the baseline designs, we set \(\rho=0.1\) and consider
\((p_n,n_0)\in\{(20,200),(100,1000)\}\).
For each configuration, we perform \(R=500\) Monte Carlo
replications at significance level \(\alpha=0.05\), with
\(a\in\{0,0.25,0.50,0.75,1\}\).
Rejection frequencies at \(a=0\) estimate size, whereas
those at \(a>0\) estimate power.

The common predictor has one hidden layer with 128 units,
and each environment-specific adversary has two hidden
layers with 196 units each.
Training uses \(T=30{,}000\) outer iterations, with
\(D=2\) adversary ascent steps followed by \(G=1\)
predictor/gate descent step per iteration.
We set the invariance regularization parameter to
\(\gamma=36\) and the nominal mini-batch size to 256.
The gate logits are initialized at
\(\omega_{j,0}=-1\), \(j=1,\ldots,p_n\), and the selection threshold is \(\tau_{\rm gate}=0.6\).
The temperature \(\tau_t\) starts at \(5\) and is
multiplied by \(0.985\) every 100 outer iterations,
with a lower bound of \(0.05\).
The sparsity regularization parameter is set to
\begin{equation}\label{eq:simulation-lambda-calibration}
 \lambda_n
 =194\left(\frac{p_n}{n_{\min}}\right)^2n_{\min}^{-1/2},
 \qquad n_{\min}=n_0.
\end{equation}

For the residual test, let
\(\widehat d=|\widehat S^{\rm GB}|\).
We use the weight
\(w(x)=0.01\exp\{-\|\mathbf 1_{\widehat d}+x\|_2\}\).
The PHD-based TDRR rule uses the branch-selection
threshold \(\tau_{\rm q}=0.5\) and ridge parameters
\(
 c_{1n}=c_{2n}
 =0.3\sqrt{\widehat d}\,\frac{\log n}{\sqrt n}.
\)
The kernel component uses bandwidth
\(h_{n,\widehat d}=n^{-1/(2\widehat d)}\)
and the product kernel
\(
 K_{\widehat d}(u)
 =\prod_{j=1}^{\widehat d}
 \frac{15}{16}(1-u_j^2)^2
 \mathds 1\{|u_j|\le1\}.
\)
Both the ridge parameters and the bandwidth are computed
using the pooled sample size \(n=2n_0\).

The procedure is implemented in Python using NumPy,
SciPy, and PyTorch, with CUDA acceleration.
Random seeds are specified for data generation,
FAIR initialization, and nonlinear parametric fitting.

\subsection{Linear regression}

For each observation in environment \(e\in\{1,2\}\),
we generate \(u_1^{(e)},\ldots,u_{100}^{(e)}\) and
\(\varepsilon^{(e)}\) independently from \(N(0,1)\).
The draws are independent across observations and environments.
The first seven covariates and the response are then
generated as follows:
\[
\renewcommand{\arraystretch}{1.25}
\begin{array}{@{}l@{\qquad\qquad\qquad\qquad\qquad\qquad}l@{}}
\multicolumn{2}{@{}l@{}}{
 X_1^{(e)}\leftarrow u_1^{(e)}
}\\
 X_4^{(1)}\leftarrow u_4^{(1)}
 &X_4^{(2)}\leftarrow\{u_4^{(2)}\}^2-1
\\
\multicolumn{2}{@{}l@{}}{
 X_2^{(e)}\leftarrow\sin\{X_4^{(e)}\}+u_2^{(e)}
}\\
\multicolumn{2}{@{}l@{}}{
 X_3^{(e)}\leftarrow\cos\{X_4^{(e)}\}+u_3^{(e)}
}\\
\multicolumn{2}{@{}l@{}}{
 X_5^{(e)}\leftarrow\sin\{u_5^{(e)}\}+\{u_5^{(e)}\}^2
}\\
\multicolumn{2}{@{}l@{}}{
 Y^{(e)}\leftarrow3\{0.8X_1^{(e)}-0.6X_2^{(e)}+0.8X_3^{(e)}\}
       +0.25a\{X_5^{(e)}\}^2+\varepsilon^{(e)}
}\\
 X_6^{(1)}\leftarrow0.5X_3^{(1)}+Y^{(1)}+u_6^{(1)}
 &X_6^{(2)}\leftarrow4X_3^{(2)}+\tanh\{Y^{(2)}\}+u_6^{(2)}
\\
\multicolumn{2}{@{}l@{}}{
 X_7^{(e)}\leftarrow X_6^{(e)}+\tanh\{Y^{(e)}\}
                         +X_4^{(e)}+u_7^{(e)}
}
\end{array}
\]
The invariant support is
\[
 S^\star(a)=
 \begin{cases}
  \{1,2,3\},&a=0,\\
  \{1,2,3,5\},&a>0.
 \end{cases}
\]
The covariate \(X_4\) induces a covariate shift, whereas
\(X_6\) and \(X_7\) are descendants of \(Y\).
The remaining covariates are generated without using
\(Y\), as specified in
Table~\ref{tab:extra-covariate-panels} of
Appendix~\ref{app:simulation-data}.
The base generator produces 100 coordinates,
of which only \(X_1,\ldots,X_{p_n}\) are retained
in each configuration.

We consider the linear model
\(m_S(x_S,\theta)=\beta_0+x_S^\top\beta_S,
 \theta=(\beta_0,\beta_S^\top)^\top,
\)
where \(\beta_0\) is the intercept. Under the null (\(a=0\)), the true support is
\(S_0=\{1,2,3\}\), with  \(\beta_0=0\) and 
\(\beta_{S_0}=(2.4,-1.8,2.4)^\top\).
For \(a>0\), the departure involves only \(X_5\), so
\(S_\ell=S_{\mathrm w}=\{5\}\).
The model is fitted by ordinary least squares on the
selected support \(\widehat S^{\rm GB}\).
\begin{table}[!htbp]
\centering
\small
\caption{Empirical distribution of selected variable sets in the linear design with \(n_0=200\) and \(p_n=20\).}
\label{tab:selected-support-linear-200}
\setlength{\tabcolsep}{5pt}
\renewcommand{\arraystretch}{1.06}
\begin{tabular*}{\textwidth}{@{\extracolsep{\fill}}lrrr@{}}
\toprule
Selected set \(\widehat S^{\rm GB}\) & \(a=0\) & \(a=0.25\) & \(a=0.5\) \\
\midrule
\(\{1,2,3\}\) & 492 (98.40\%) & 150 (30.00\%) & 1 (0.20\%) \\
\(\{1,2,3,5\}\) & 0 & 310 (62.00\%) & 380 (76.00\%) \\
\(\{1,2,3,4,5\}\) & 0 & 1 (0.20\%) & 13 (2.60\%) \\
\(\{1,2,3,5,7\}\) & 0 & 5 (1.00\%) & 25 (5.00\%) \\
\(\{1,2,3,5,20\}\) & 0 & 22 (4.40\%) & 50 (10.00\%) \\
\(\{1,2,3,5,7,20\}\) & 0 & 2 (0.40\%) & 9 (1.80\%) \\
Other & 8 (1.60\%) & 10 (2.00\%) & 22 (4.40\%) \\
\midrule
Total & 500 (100.00\%) & 500 (100.00\%) & 500 (100.00\%) \\
\bottomrule
\end{tabular*}
\par\vspace{4pt}
\begin{minipage}{\textwidth}
\footnotesize
\raggedright
\textit{Notes:} Entries are counts (within-column percentages)
of exact selected sets.
``Other'' combines all unlisted sets.
\end{minipage}
\end{table}

\begin{table}[!htbp]
\centering
\small
\caption{Empirical distribution of selected variable sets in the linear design with \(n_0=1000\) and \(p_n=100\).}
\label{tab:selected-support-linear-1000}
\setlength{\tabcolsep}{5pt}
\renewcommand{\arraystretch}{1.06}
\begin{tabular*}{\textwidth}{@{\extracolsep{\fill}}lrrr@{}}
\toprule
Selected set \(\widehat S^{\rm GB}\) & \(a=0\) & \(a=0.25\) & \(a=0.5\) \\
\midrule
\(\{1,2,3\}\) & 293 (58.60\%) & 32 (6.40\%) & 0 \\
\(\{1,2,3,5\}\) & 0 & 283 (56.60\%) & 296 (59.20\%) \\
\(\{1,2,3,20\}\) & 162 (32.40\%) & 12 (2.40\%) & 0 \\
\(\{1,2,3,21\}\) & 30 (6.00\%) & 3 (0.60\%) & 0 \\
\(\{1,2,3,5,20\}\) & 0 & 134 (26.80\%) & 160 (32.00\%) \\
\(\{1,2,3,5,21\}\) & 0 & 20 (4.00\%) & 23 (4.60\%) \\
Other & 15 (3.00\%) & 16 (3.20\%) & 21 (4.20\%) \\
\midrule
Total & 500 (100.00\%) & 500 (100.00\%) & 500 (100.00\%) \\
\bottomrule
\end{tabular*}
\par\vspace{4pt}
\begin{minipage}{\textwidth}
\footnotesize
\raggedright
\textit{Notes:} Entries are counts (within-column percentages)
of exact selected sets.
``Other'' combines all unlisted sets.
\end{minipage}
\end{table}
Tables~\ref{tab:selected-support-linear-200} and
\ref{tab:selected-support-linear-1000} report the
support-selection frequencies for the linear design.
Under the null, ISST-S recovers \(\{1,2,3\}\) exactly
in \(98.40\%\) and \(58.60\%\) of replications for
\((p_n,n_0)=(20,200)\) and \((p_n,n_0)=(100,1000)\),
respectively.
Under the alternatives, the true support is
\(\{1,2,3,5\}\).
As \(a\) increases from \(0.25\) to \(0.5\), the exact
recovery frequency rises from \(62.00\%\) to \(76.00\%\)
for \((p_n,n_0)=(20,200)\) and from \(56.60\%\) to
\(59.20\%\) for \((p_n,n_0)=(100,1000)\).
At \(a=0.5\), all four relevant variables are retained
in at least \(95.40\%\) and \(95.80\%\) of replications,
respectively, based on the listed supports.
Overall, ISST-S frequently recovers the invariant support
under both the null and the alternatives, with higher
exact recovery rates for \((p_n,n_0)=(20,200)\) than for
\((p_n,n_0)=(100,1000)\).
Under the alternatives, recovery improves in both
configurations as the additional signal strengthens.
\begin{table}[t]
\centering
\caption{Empirical size and power for the linear model with
\(\varepsilon\sim\mathcal N(0,1)\) and \(\rho=0.1\), at nominal
level \(0.05\), based on \(500\) replications per configuration.}
\label{tab:simulation-size-power}
\small
\setlength{\tabcolsep}{6pt}
\renewcommand{\arraystretch}{1.12}
\begin{tabular}{rrrrccccc}
\toprule
&&&& Size & \multicolumn{4}{c}{Power}\\
\cmidrule(lr){5-5}\cmidrule(lr){6-9}
Method&\(n_0\) & \(n\) & \(p_n\) & \(a=0\) & \(a=0.25\)
 & \(a=0.5\) & \(a=0.75\) & \(a=1\)\\
\midrule ISST-S &
200  & 400  & 20  & 0.052 & 0.556 & 0.972 & 0.998 & 1\\
Oracle &
200  & 400  & 20  & 0.050 & 0.680 & 0.976 & 1 & 1\\
\midrule
ISST-S & 1000 & 2000 & 100 & 0.052 & 0.900 & 1 & 1 & 1\\
Oracle & 1000 & 2000 & 100 & 0.058 & 0.998 & 1 & 1 & 1\\
\bottomrule
\end{tabular}
\end{table}

Table~\ref{tab:simulation-size-power} first shows null rejection
frequencies of \(0.052\) for both sample sizes, close to the significance level. At \(n_0=200\), power increases
from \(0.556\) at \(a=0.25\) to \(0.972\) at \(a=0.50\) and
is nearly one for the larger departures. At \(n_0=1000\), power is
\(0.900\) at \(a=0.25\) and equals one in the recorded simulations
for \(a\geq0.50\). These results demonstrate the good finite-sample performance
of ISST-S in both configurations.
Even with an unknown invariant support, the test maintains
near-nominal size and achieves high power against moderate
and strong departures.

To examine sensitivity to non-Gaussian errors, we replace
the exogenous response error in the linear design with
\(\varepsilon^{(e)}\sim t_5\), where \(t_5\) denotes
Student's \(t\)-distribution with five degrees of freedom.
The covariate-noise distributions, structural equations,
mean coefficients, and tuning rules remain unchanged.
In particular, \(X_6\) and \(X_7\) are regenerated from
the new response using the same structural equations.
Table~\ref{tab:simulation-linear-t5} reports the results
for \((p_n,n_0)=(20,200)\) and \((p_n,n_0)=(100,1000)\).

\begin{table}[t]
\centering
\caption{Empirical size and power for the linear model with \(\varepsilon\sim t_5\) response errors and \(\rho=0.1\), at nominal
level \(0.05\), based on \(500\) replications per configuration.}
\label{tab:simulation-linear-t5}
\small
\setlength{\tabcolsep}{6pt}
\renewcommand{\arraystretch}{1.12}
\begin{tabular}{rrrrccccc}
\toprule
&&&& Size & \multicolumn{4}{c}{Power}\\
\cmidrule(lr){5-5}\cmidrule(lr){6-9}
Method&\(n_0\) & \(n\) & \(p_n\) & \(a=0\) & \(a=0.25\)
 & \(a=0.5\) & \(a=0.75\) & \(a=1\)\\
\midrule ISST-S &
200  & 400  & 20  & 0.060&0.410 & 0.838 & 0.954 &0.982\\
Oracle &
200  & 400  & 20  & 0.048 & 0.616 & 0.948 & 0.998 & 1\\
\midrule
ISST-S & 1000 & 2000 & 100 & 0.048 & 0.608 & 1 & 1 & 1\\
Oracle & 1000 & 2000 & 100 & 0.040 & 0.992 & 1 & 1 & 1\\
\bottomrule
\end{tabular}
\end{table}
Table~\ref{tab:simulation-linear-t5} reports an empirical
size of \(0.060\) under \(t_5\) errors for
\((p_n,n_0)=(20,200)\), slightly above the significance level
of \(0.05\).
For \((p_n,n_0)=(100,1000)\), the empirical size is
\(0.048\), close to the significance level and comparable
to \(0.052\) under Gaussian errors.
Relative to the Gaussian baseline, power is lower
primarily for weak departures but remains high for
moderate and strong departures.
Thus, in these configurations, ISST-S retains
specified significance level and high power against moderate
and strong departures without retuning.
\subsection{Nonlinear regression}

For the nonlinear baseline, we again set \(\rho=0.1\)
and use an independent response error
\(\varepsilon^{(e)}\sim N(0,1)\).
The covariate noises, the first seven covariates, and
the response are specified as follows:
\begin{equation}\label{eq:simulation-nonlinear-dgp}
\renewcommand{\arraystretch}{1.25}
\begin{array}{@{}l@{\qquad\qquad\qquad\qquad\qquad\qquad}l@{}}
\multicolumn{2}{@{}l@{}}{
 X_1^{(e)}\leftarrow u_1^{(e)}
}\\
 X_4^{(1)}\leftarrow u_4^{(1)}
 &X_4^{(2)}\leftarrow\{u_4^{(2)}\}^2-1
\\
\multicolumn{2}{@{}l@{}}{
 X_2^{(e)}\leftarrow\sin\{X_4^{(e)}\}+u_2^{(e)}
}\\
\multicolumn{2}{@{}l@{}}{
 X_3^{(e)}\leftarrow\cos\{X_4^{(e)}\}+u_3^{(e)}
}\\
\multicolumn{2}{@{}l@{}}{
 X_5^{(e)}\leftarrow\sin\{u_5^{(e)}\}+\{u_5^{(e)}\}^2
}\\
\multicolumn{2}{@{}l@{}}{
 Y^{(e)}\leftarrow5\sin\{0.8X_1^{(e)}-0.6X_2^{(e)}+0.8X_3^{(e)}
\}+3\{0.8X_1^{(e)}-0.6X_2^{(e)}+0.8X_3^{(e)}
\}
                     +1.5a|X_5^{(e)}|+\varepsilon^{(e)}
}\\
 X_6^{(1)}\leftarrow0.5X_3^{(1)}+Y^{(1)}+u_6^{(1)}
 &X_6^{(2)}\leftarrow4X_3^{(2)}+\tanh\{Y^{(2)}\}+u_6^{(2)}
\\
\multicolumn{2}{@{}l@{}}{
 X_7^{(e)}\leftarrow X_6^{(e)}+\tanh\{Y^{(e)}\}
                         +X_4^{(e)}+u_7^{(e)}
}
\end{array}
\end{equation}
The invariant support is
\[
 S^\star(a)=
 \begin{cases}
  \{1,2,3\},&a=0,\\
  \{1,2,3,5\},&a>0.
 \end{cases}
\]
The base panels for \(X_8,\ldots,X_{100}\) are
shared with the linear design.
We retain the first \(p_n\) coordinates of the
generator described in Appendix~\ref{app:simulation-data}.
To examine sensitivity to dimensionality, we extend
the nonlinear design by adding \(X_{101},\ldots,X_{200}\),
consisting of \(70\) structured redundant covariates
and \(30\) independent standard normal noise variables.
These additional covariates are specified in
Table~\ref{tab:extra-covariate-panels-101-200}
of the same appendix.

We consider the nonlinear model
\(
 m_S(x_S,\theta)
 =\beta_0+5\sin(x_S^\top\beta_S)+3x_S^\top\beta_S,
 \theta=(\beta_0,\beta_S^\top)^\top,
\)
where \(\beta_0\) is the intercept.
Under the null (\(a=0\)), the true support is
\(S_0=\{1,2,3\}\), with \(\beta_0=0\) and
\(\beta_{S_0}=(0.8,-0.6,0.8)^\top\).
On the selected support \(\widehat S^{\rm GB}\), we fit the parametric model
by nonlinear least squares using a damped Gauss--Newton
algorithm.

\begin{table}[!htbp]
\centering
\small
\caption{Empirical distribution of selected variable sets in the nonlinear design with \(n_0=200\) and \(p_n=20\).}
\label{tab:selected-support-nonlinear-200}
\setlength{\tabcolsep}{5pt}
\renewcommand{\arraystretch}{1.06}
\begin{tabular*}{\textwidth}{@{\extracolsep{\fill}}lrrr@{}}
\toprule
Selected set \(\widehat S^{\rm GB}\) & \(a=0\) & \(a=0.25\) & \(a=0.5\) \\
\midrule
\(\{1,2,3\}\) & 492 (98.40\%) & 247 (49.40\%) & 0 \\
\(\{1,2,3,5\}\) & 0 & 243 (48.60\%) & 484 (96.80\%) \\
Other & 8 (1.60\%) & 10 (2.00\%) & 16 (3.20\%) \\
\midrule
Total & 500 (100.00\%) & 500 (100.00\%) & 500 (100.00\%) \\
\bottomrule
\end{tabular*}
\par\vspace{4pt}
\begin{minipage}{\textwidth}
\footnotesize
\raggedright
\textit{Notes:} Entries are counts (within-column percentages)
of exact selected sets.
``Other'' combines all unlisted sets.
\end{minipage}
\end{table}

\begin{table}[!htbp]
\centering
\small
\caption{Empirical distribution of selected variable sets in the nonlinear design with \(n_0=1000\) and \(p_n=100\).}
\label{tab:selected-support-nonlinear-1000}
\setlength{\tabcolsep}{5pt}
\renewcommand{\arraystretch}{1.06}
\begin{tabular*}{\textwidth}{@{\extracolsep{\fill}}lrrr@{}}
\toprule
Selected set \(\widehat S^{\rm GB}\) & \(a=0\) & \(a=0.25\) & \(a=0.5\) \\
\midrule
\(\{1,2,3\}\) & 264 (52.80\%) & 93 (18.60\%) & 0 \\
\(\{1,2,3,5\}\) & 0 & 204 (40.80\%) & 294 (58.80\%) \\
\(\{1,2,3,20\}\) & 142 (28.40\%) & 32 (6.40\%) & 0 \\
\(\{1,2,3,21\}\) & 12 (2.40\%) & 0 & 0 \\
\(\{1,2,3,44\}\) & 19 (3.80\%) & 0 & 0 \\
\(\{1,2,3,5,20\}\) & 0 & 104 (20.80\%) & 125 (25.00\%) \\
\(\{1,2,3,5,21\}\) & 0 & 7 (1.40\%) & 7 (1.40\%) \\
\(\{1,2,3,5,44\}\) & 0 & 10 (2.00\%) & 11 (2.20\%) \\
\(\{1,2,3,20,21\}\) & 26 (5.20\%) & 7 (1.40\%) & 0 \\
\(\{1,2,3,20,44\}\) & 17 (3.40\%) & 3 (0.60\%) & 0 \\
\(\{1,2,3,5,20,21\}\) & 0 & 14 (2.80\%) & 25 (5.00\%) \\
\(\{1,2,3,5,20,44\}\) & 0 & 7 (1.40\%) & 10 (2.00\%) \\
\(\{1,2,3,5,20,21,44\}\) & 0 & 3 (0.60\%) & 8 (1.60\%) \\
Other & 20 (4.00\%) & 16 (3.20\%) & 20 (4.00\%) \\
\midrule
Total & 500 (100.00\%) & 500 (100.00\%) & 500 (100.00\%) \\
\bottomrule
\end{tabular*}
\par\vspace{4pt}
\begin{minipage}{\textwidth}
\footnotesize
\raggedright
\textit{Notes:} Entries are counts (within-column percentages)
of exact selected sets.
``Other'' combines all unlisted sets.
\end{minipage}
\end{table}
Tables~\ref{tab:selected-support-nonlinear-200} and
\ref{tab:selected-support-nonlinear-1000} report null
exact recovery rates of \(98.40\%\) and \(52.80\%\)
for \((p_n,n_0)=(20,200)\) and \((p_n,n_0)=(100,1000)\),
respectively.
At \(a=0.50\), the corresponding rates are \(96.80\%\)
and \(58.80\%\), while ISST-S rarely omits any of the four
true variables in either configuration, but more
frequently includes additional variables for
\((p_n,n_0)=(100,1000)\).
\begin{table}[t]
\centering
\caption{Empirical size and power for the nonlinear model with
\(\varepsilon\sim\mathcal N(0,1)\), departure \(1.5a|X_5|\), and
\(\rho=0.1\), at significance level \(0.05\), based on \(500\)
replications per configuration.}
\label{tab:simulation-size-power-nonlinear}
\small
\setlength{\tabcolsep}{6pt}
\renewcommand{\arraystretch}{1.12}
\begin{tabular}{rrrrccccc}
\toprule
&&&& Size & \multicolumn{4}{c}{Power}\\
\cmidrule(lr){5-5}\cmidrule(lr){6-9}
Method&\(n_0\) & \(n\) & \(p_n\) & \(a=0\) & \(a=0.25\)
 & \(a=0.5\) & \(a=0.75\) & \(a=1\)\\
\midrule ISST-S &
200  & 400  & 20  & 0.048 & 0.484 & 1 & 1 & 1\\
Oracle &
200  & 400  & 20  & 0.048 & 0.986 & 1 & 1 & 1\\
\midrule
ISST-S & 1000 & 2000 & 100 & 0.042 & 0.744 & 1 & 1 & 1\\
Oracle & 1000 & 2000 & 100 & 0.044 & 1 & 1 & 1 & 1\\
\bottomrule
\end{tabular}
\end{table}

Table~\ref{tab:simulation-size-power-nonlinear} reports
empirical sizes of \(0.048\) and \(0.042\) for
\((p_n,n_0)=(20,200)\) and \((100,1000)\), respectively;
both are close to the significance level of \(0.05\).
At \(a=0.25\), empirical power is \(0.484\) and \(0.744\),
respectively.
For all reported values of \(a\ge0.50\), the test rejects
in every replication in both configurations.
Together with the linear results, these findings show
that ISST-S performs well in both regression settings.

Table~\ref{tab:simulation-nonlinear-t5} reports an empirical
size of \(0.070\) under \(t_5\) errors for
\((p_n,n_0)=(20,200)\), above the significance level of \(0.05\)
and the corresponding Gaussian-error result.
As in the linear design, this size inflation may reflect
the test's finite-sample sensitivity to heavy-tailed errors.
For \((p_n,n_0)=(100,1000)\), the empirical size is
\(0.044\), close to both the significance level and the
Gaussian-error result.
Relative to the Gaussian baseline, power decreases
mainly for weak departures but remains high for
moderate and strong departures.
Overall, ISST-S retains good power under the \(t_5\)
errors considered here, with more accurate size control
for \((p_n,n_0)=(100,1000)\).
\begin{table}[t]
\centering
\caption{Empirical size and power for the nonlinear model with \(\varepsilon\sim t_5\) response errors and \(\rho=0.1\), at nominal
level \(0.05\), based on \(500\) replications per configuration.}
\label{tab:simulation-nonlinear-t5}
\small
\setlength{\tabcolsep}{6pt}
\renewcommand{\arraystretch}{1.12}
\begin{tabular}{rrrrccccc}
\toprule
&&&& Size & \multicolumn{4}{c}{Power}\\
\cmidrule(lr){5-5}\cmidrule(lr){6-9}
Method&\(n_0\) & \(n\) & \(p_n\) & \(a=0\) & \(a=0.25\)
 & \(a=0.5\) & \(a=0.75\) & \(a=1\)\\
\midrule ISST-S &
200  & 400  & 20  & 0.070 & 0.410 & 0.994 & 1 &1\\
Oracle &
200  & 400  & 20  & 0.054 & 0.858 & 0.998 & 1 & 1\\
\midrule
ISST-S & 1000 & 2000 & 100 & 0.044 & 0.728 & 1 & 1 & 1\\
Oracle & 1000 & 2000 & 100 & 0.042 & 1 & 1 & 1 & 1\\
\bottomrule
\end{tabular}
\end{table}

To examine sensitivity to dimensionality, we fix
\(n_1=n_2=n_0=1000\), giving \(n=2000\), and vary
\(\rho\) over \(\{0.09,0.10,0.13,0.15\}\).
The nonlinear response equation is unchanged, with
\(\varepsilon^{(e)}\sim N(0,1)\).
Table~\ref{tab:simulation-nonlinear-dimension} presents
the available results.

\begin{table}[t]
\centering
\caption{Dimension sensitivity of the nonlinear model with Gaussian
response errors and the unchanged departure \(1.5a|X_5|\), for
\(n_1=n_2=n_0=1000\) and pooled sample size \(n=2000\).
The ratio is relative to the per-environment sample size \(n_0\).
Each configuration specifies \(500\) replications at significance level
\(0.05\).}
\label{tab:simulation-nonlinear-dimension}
\small
\setlength{\tabcolsep}{6pt}
\renewcommand{\arraystretch}{1.12}
\begin{tabular}{rrrrccccc}
\toprule
&&&& Size & \multicolumn{4}{c}{Power}\\
\cmidrule(lr){5-5}\cmidrule(lr){6-9}
Method&\(n_0\) & \(p_n\) & \(\rho\) & \(a=0\) & \(a=0.25\)
 & \(a=0.5\) & \(a=0.75\) & \(a=1\)\\
\midrule
ISST-S&1000 & 90  & 0.09 &    0.044    &      0.580    &   1      & 1        &  1  \\
&1000 & 100 & 0.1 & 0.042 & 0.744 & 1 & 1 & 1\\
&1000 & 130 & 0.13 & 0.044        &    0.764     &    1     & 1        & 1   \\
&1000 & 150 & 0.15 & 0.040 & 0.668 &    1     &  1       &  1  \\
Oracle & 1000 & 100 & 0.1 & 0.042 & 1 & 1 & 1 & 1\\
\bottomrule
\end{tabular}
\end{table}

Table~\ref{tab:simulation-nonlinear-dimension} reports
empirical sizes between \(0.040\) and \(0.044\) as
\(p_n\) ranges from \(90\) to \(150\), close to the
significance level of \(0.05\).
At \(a=0.25\), empirical power is \(0.580\), \(0.744\),
\(0.764\), and \(0.668\) for \(p_n=90,100,130,150\),
respectively.
This nonmonotone pattern may reflect the joint effects
of the expanding candidate set and the increasing
sparsity penalty.
At fixed \(n_0\), \(\lambda_n\) increases quadratically
with \(p_n\) under \eqref{eq:simulation-lambda-calibration}.
Stronger penalization may reduce the inclusion of
redundant variables, but may also make the weak signal
variable \(X_5\) harder to retain.
For \(a\in\{0.50,0.75,1\}\), the test rejects in all
\(500\) replications at every dimension considered.
Overall, ISST-S maintains stable size control and high
power against moderate and strong departures over
the examined dimension range.

Overall, the simulations support the use of ISST-S
for specification testing when the invariant support
must be learned from the data.
In the settings considered, the procedure generally
combines satisfactory size control with high power, despite the
presence of endogenous and redundant candidate covariates.

\section{Application to a Light-Chamber Physical System}\label{sec:application}
We apply ISST-S to the light-chamber data of
\citet{GamellaEtAl2025}, also used in the FAIR neural-network (FAIR-NN) study
of \citet{gu2025}.
The response is \(Y=\texttt{ir\_3}\), the infrared reading
after the polarizers.
The candidate covariates are
\(\texttt{red}\), \(\texttt{green}\), \(\texttt{blue}\),
\(\texttt{pol\_1}\), \(\texttt{pol\_2}\), \(\texttt{vis\_1}\),
\(\texttt{vis\_2}\), \(\texttt{vis\_3}\), \(\texttt{ir\_1}\),
\(\texttt{ir\_2}\), and \(\texttt{current}\).
The variables \texttt{red}, \texttt{green}, and \texttt{blue}
control light-source brightness, while \texttt{pol\_1}
and \texttt{pol\_2} specify the polarizer angles.
The remaining covariates record light intensity and current.
The analysis uses a reference environment with
\(10{,}000\) observations and a weak-intervention
environment with \(3{,}000\) observations.
Following the subsampling scheme of \citet{gu2025},
we draw \(1000\) observations without replacement
from each environment and apply our sparsity-regularized
support-learning procedure.
We repeat the subsampling and fitting \(100\) times.

We use the same network architectures, invariance parameter
\(\gamma\), and training settings as in Section~\ref{sec:monte-carlo}.
The residual test uses the same weight \(w(x)=0.01\exp\{-\|\mathbf 1_{\widehat d}+x\|\}\), bandwidth \(h_{n,\widehat d}=n^{-1/(2\widehat d)}\), ridge parameters \(c_{1n}=c_{2n}=0.3\sqrt{\widehat d}\log n/\sqrt n\), and branch threshold \(\tau_{\rm q}=0.5\) as in Section~\ref{sec:monte-carlo}.
For \(p_n=11\) and \(n_{\min}=1000\), the tuning rule in
\eqref{eq:simulation-lambda-calibration} gives
\(\lambda_n\approx7.423\times10^{-4}\).
Let \(\widehat\varpi_{jr}\) denote the fitted gate
probability for variable \(j\) in trial \(r\).
A variable is selected within a trial if
\(\widehat\varpi_{jr}>0.9\) and retained in the final
conditioning set if it is selected in more than half
of the trials.
Specifically, define
\[
 \widehat\Pi_j
 =\frac{1}{100}\sum_{r=1}^{100}
   \mathds 1\{\widehat\varpi_{jr}>0.9\},
 \qquad
 \widehat S_{\rm app}
 =\{j:\widehat\Pi_j>0.5\}.
\]
Table~\ref{tab:light-selection} reports the selection
counts and frequencies.
The resulting conditioning set is
\[
 \widehat S_{\rm app}
 =
 \{\texttt{red},\texttt{green},\texttt{blue},
   \texttt{pol\_1},\texttt{pol\_2}\}.
\]
\begin{table}[t]
\centering
\caption{Variable-selection counts and frequencies across
\(100\) trials of the proposed sparsity-regularized procedure.
Variables with selection frequency greater than \(0.5\) form
the final conditioning set.}
\label{tab:light-selection}
\small
\begin{tabular}{lccc}
\hline
Variable & Selection frequency
& Selection count
& Included in \(\widehat S_{\rm app}\) \\
\hline
\(\texttt{red}\)     & 1.000 & 100 & Yes \\
\(\texttt{green}\)   & 1.000 & 100 & Yes \\
\(\texttt{blue}\)    & 0.990 & 99  & Yes \\
\(\texttt{pol\_1}\)  & 0.950 & 95  & Yes \\
\(\texttt{pol\_2}\)  & 0.970 & 97  & Yes \\
\(\texttt{vis\_1}\)  & 0.010 & 1   & No \\
\(\texttt{vis\_2}\)  & 0.010 & 1   & No \\
\(\texttt{vis\_3}\)  & 0.000 & 0   & No \\
\(\texttt{ir\_1}\)   & 0.000 & 0   & No \\
\(\texttt{ir\_2}\)   & 0.030 & 3   & No \\
\(\texttt{current}\) & 0.000 & 0   & No \\
\hline
\end{tabular}
\end{table}
We pool all \(13{,}000\) observations from the reference
and weak-intervention environments for specification
testing, keeping the conditioning set
\(\widehat S_{\rm app}\) fixed across models.
Here \(\widehat d=|\widehat S_{\rm app}|=5\).
Let \(X=(X_1,\ldots,X_5)^\top\) denote
\(\texttt{red}\), \(\texttt{green}\), \(\texttt{blue}\),
\(\texttt{pol\_1}\), and \(\texttt{pol\_2}\), respectively.
We consider five nested polynomial conditional-mean
families, \(\mathcal M_1,\ldots,\mathcal M_5\),
containing all terms up to total degrees one through
five, respectively.
In the expressions below, all summation indices range
from \(1\) to \(5\) and are nondecreasing, with repeated
indices allowed:
\begin{subequations}
\label{eq:light-polynomial-models}
\begin{align}
\mathcal M_1: 
m_1(X;\beta_1)
={}&\beta_{1,0}
+\sum_j\beta_{1,j}X_j,
\label{eq:light-polynomial-linear}\\[4pt]
\mathcal M_2:
m_2(X;\beta_2)
={}&\beta_{2,0}
+\sum_j\beta_{2,j}X_j
+\sum_{j\le k}\beta_{2,jk}X_jX_k,
\label{eq:light-polynomial-quadratic}\\[4pt]
\mathcal M_3:
m_3(X;\beta_3)
={}&\beta_{3,0}
+\sum_j\beta_{3,j}X_j
+\sum_{j\le k}\beta_{3,jk}X_j X_k +\sum_{j\le k\le\ell}
  \beta_{3,jk\ell}X_jX_kX_\ell,
\label{eq:light-polynomial-cubic}\\[4pt]
\mathcal M_4:
m_4(X;\beta_4)
={}&\beta_{4,0}
+\sum_j\beta_{4,j}X_j
+\sum_{j\le k}\beta_{4,jk}X_jX_k
+\sum_{j\le k\le\ell}
  \beta_{4,jk\ell}X_jX_kX_\ell+\sum_{j\le k\le\ell\le r}
  \beta_{4,jk\ell r}X_jX_kX_\ell X_r,
\label{eq:light-polynomial-quartic}\\[4pt]
\mathcal M_5:
m_5(X;\beta_5)
={}&\beta_{5,0}
+\sum_j\beta_{5,j}X_j
+\sum_{j\le k}\beta_{5,jk}X_jX_k
+\sum_{j\le k\le\ell}
  \beta_{5,jk\ell}X_jX_kX_\ell
+\sum_{j\le k\le\ell\le r}
  \beta_{5,jk\ell r}X_jX_kX_\ell X_r
\notag\\
&\quad\quad+\sum_{j\le k\le\ell\le r\le s}
  \beta_{5,jk\ell rs}X_jX_kX_\ell X_rX_s.
\label{eq:light-polynomial-quintic}
\end{align}
\end{subequations}
The families are nested,
\(
\mathcal M_1\subset\mathcal M_2\subset\mathcal M_3
\subset\mathcal M_4\subset\mathcal M_5,
\)
with respective numbers of coefficients
\(
(K_1,K_2,K_3,K_4,K_5)=(6,21,56,126,252),
\)
including the intercept.
For \(D=1,\ldots,5\), we test
\[
 H_{0,D}:\quad
 E(Y\mid X)=m_D(X;\beta_D)
 \quad\text{for some }\beta_D\in\mathbb R^{K_D}.
\]
The estimated indicative dimension is \(\widehat q_D=0\)
for each model, so all five tests use the weighted-moment
branch.
Table~\ref{tab:light-test} reports the results, with
\(p\)-values computed from the \(\chi_1^2\) reference
distribution.

\begin{table}[t]
\centering
\caption{Full-data specification tests for complete polynomial
conditional-mean models in the light-chamber application.}
\label{tab:light-test}
\small
\setlength{\tabcolsep}{4pt}
\renewcommand{\arraystretch}{1.12}
\begin{tabular}{lrrrrrl}
\hline
Model & \(K_D\) & \(R^2\) & RMSE & \(T_n\)
& \(p\)-value & Decision at \(5\%\) \\
\hline
Linear
& 6
& 0.873215
& 72.0567
& 9.271269
& \(0.002328\)
& Reject \\
Quadratic
& 21
& 0.910304
& 60.6076
& 307.265148
& \(8.6\times10^{-69}\)
& Reject \\
Cubic
& 56
& 0.918729
& 57.6910
& 6.658403
& \(0.009869\)
& Reject \\
Quartic
& 126
& 0.919602
& 57.3803
& 5.601170
& \(0.017948\)
& Reject \\
Quintic
& 252
& 0.920428
& 57.0847
& 0.336315
& \(0.561964\)
& Do not reject \\
\hline
\end{tabular}

\medskip
\begin{minipage}{\linewidth}
\footnotesize
\textit{Notes:} All models use the same \(13{,}000\)
observations and five selected covariates.
\(K_D\) is the number of coefficients, including the intercept.
\(T_n\) is the weighted-moment test statistic
(\(\widehat q_D=0\) for all models), with \(p\)-values
based on the \(\chi_1^2\) reference distribution. The in-sample measures are
\(R^2=1-\sum_{i=1}^n(Y_i-\widehat Y_{i,D})^2/
\sum_{i=1}^n(Y_i-\bar Y)^2\)
and
\(\mathrm{RMSE}
=\{n^{-1}\sum_{i=1}^n(Y_i-\widehat Y_{i,D})^2\}^{1/2}\),
where \(\widehat Y_{i,D}=m_D(X_i;\widehat\beta_D)\)
and \(\bar Y=n^{-1}\sum_{i=1}^nY_i\).
Here \(R^2\) measures the proportion of sample variation
explained by the fitted model, while RMSE measures
the magnitude of fitting errors on the original response scale.
Larger \(R^2\) and smaller RMSE indicate better in-sample fit.
\end{minipage}
\end{table}

Table~\ref{tab:light-selection} shows that, 
in the light-chamber application, the stability-selection ensemble
based on ISST-S described in Section~\ref{sec:application} selects the
three light-source controls and the two polarizer angles
as the conditioning variables. As noted in that section, the ensemble
is a heuristic that is not covered by the theory, and the reported
\(p\)-values are conditional on the selected support.
On this set, the weighted-moment test rejects the linear
through quartic specifications at  \(5\%\)
level but does not reject the complete quintic model.
These results suggest that the conditional mean of the
infrared response depends nonlinearly on the selected
covariates. The quintic polynomial model may be considered
a candidate specification.

\section{Discussion}\label{sec:discussion}
We have proposed ISST for testing the parametric form
of an invariant conditional mean when its sparse support
is unknown.
The support is learned from environmental heterogeneity
without imposing the parametric null.
For the ideal hard-support procedure, our results establish
conditions under which this learning step preserves
the calibration and power of the corresponding
known-support test.
Thus, under these conditions, the same observations can
be used to identify the conditioning variables and assess
the functional form.
The simulations and light-chamber application illustrate
the practical use of the soft-gated implementation.
An important direction is to extend the theoretical
guarantees from ISST-H to ISST-S.
The current theory concerns a global minimizer of the
hard-support criterion, whereas ISST-S uses a continuous
relaxation and a finite number of optimization steps.
It remains to determine when the support obtained by
this implementation is sufficiently reliable for the
subsequent test to retain its calibration and power.


A further direction is to relax the requirement that
the invariant relation holds in every environment.
Recent work on robust invariant regression
\citep{KnightEtAl2026} motivates extending ISST to settings
in which some environments violate this relation.
Such an extension would require distinguishing violations
of invariance from misspecification of the common
conditional mean, while accounting for the selection
of environments in the subsequent test.
Another direction is to learn a low-dimensional invariant
representation rather than select a subset of the original
covariates, drawing on \citet{DharmakeerthiEtAl2026}.
The resulting specification test would need to account
for representation-estimation error in its calibration
and power analysis.
\appendix
\numberwithin{equation}{section}
\setcounter{secnumdepth}{3}

\section*{Supplementary roadmap}
\phantomsection
\addcontentsline{toc}{section}{Supplementary roadmap}
\makeatletter
\def\@currentlabel{Supplementary roadmap}
\makeatother
\label{app}\label{app:roadmap}

This supplement collects the regularity conditions, proof-specific notation,
auxiliary results, proofs, and covariate constructions used in the main paper.

\begin{description}
\item[Appendix~\ref{app:regularity}.] Regularity conditions for support
recovery, fixed-support inference, local alternatives, and optional geometry.
\item[Appendix~\ref{app:recovery-notation}.] Population and sieve profiles,
identification margins, network scales, and support-recovery lemmas.
\item[Appendix~\ref{app:fixed-support-results}.] Exact-support transfer,
least-squares fitting, residual replacement, studentization, and branch indication.
\item[Appendix~\ref{app:local-notation}.] Weak-support margins,
local population quantities, and local fitting and branch results.
\item[Appendix~\ref{app:proofs}.] Proofs grouped in the order support recovery,
transfer and fixed-support inference, local analysis, and optional geometry.
\item[Appendix~\ref{app:simulation-data}.] Covariate constructions for the
numerical experiments.
\end{description}
\section{Regularity conditions}\label{app:regularity}

Assumptions~\ref{c1}--\ref{c7} concern support recovery.  
Assumptions~\ref{c8}--\ref{TM} are collected in a single subsection.
They concern fixed-support regression, studentization, the kernel branch,
local alternatives, fixed-alternative detectability, and the optional geometric interpretation of the
residual target matrix.
For a random variable \(Z\) and \(\alpha\in\{1,2\}\), write
\[
 \|Z\|_{\psi_\alpha}
 =\inf\left\{c>0:E\exp(|Z|^\alpha/c^\alpha)\le2\right\}.
\]
We use the standard inequalities
\(\|UV\|_{\psi_1}\le C\|U\|_{\psi_2}\|V\|_{\psi_2}\) and
\(\|U^2\|_{\psi_1}\le C\|U\|_{\psi_2}^2\).

\begin{definition}[Support-uniform smooth class]\label{def:holder}
For an integer \(s\ge1\), a function
\(h:[-C_X,C_X]^k\to\mathbb R\) belongs to
\(\mathcal C^s(k,C_H)\) when all mixed partial derivatives
\(\partial^\alpha h\), \(|\alpha|_1\le s\), exist, are continuous, and satisfy
\[
 \|h\|_{\mathcal C^s}
 :=\max_{|\alpha|_1\le s}
   \|\partial^\alpha h\|_{\infty,[-C_X,C_X]^k}
 \le C_H.
\]
For \(k=0\), the class consists of constants bounded by \(C_H\).  
\end{definition}

\subsection{Support recovery}

\begin{assumption}[High-dimensional multi-environment sampling with fixed structural sparsity]
\label{c1}
Let \(\mathcal E\) be a fixed finite set of environments.
For each \(e\in\mathcal E\), the observations
\(
\{(X_i^{(e)},Y_i^{(e)})\}_{i=1}^{n_e}
\)
are independently and identically distributed, and the samples
from different environments are mutually independent. 
The ambient dimension satisfies \(p_n\to\infty\).
Let \(S^\star\) denote the set of important variables and let
\(S_{\rm e}\) denote the set of endogenously spurious
variables. These two sets are disjoint and, for all sufficiently
large \(n\), are embedded in \([p_n]\). Their cardinalities satisfy
\[
|S^\star|=s^\star,
\qquad
|S_{\rm e}|=s_{\rm e},
\]
where \(s^\star\) and \(s_{\rm e}\) are fixed constants independent
of \(n\). Thus, the numbers of important variables and endogenously
spurious variables remain fixed, whereas the number of the remaining
candidate variables may increase with \(p_n\).
The allocation satisfies
\[
 \max_{e\in\mathcal E}|\pi_{e,n}-\pi_e|
 =o(n^{-1/2}),
 \qquad\text{so that}\quad n_{\min}\asymp n.
\]
In each environment, the joint law of
\((X_{S^\star}^{(e)},Y^{(e)})\) is fixed as
\(p_n\to\infty\) under the null and each fixed
alternative. Under local alternatives, the joint law of
\((X_{S^\star}^{(e)},\varepsilon^{(e)})\)
remains fixed.
\end{assumption}

\begin{assumption}[Invariant conditional mean on the true support]\label{c2}
The invariant conditional-mean \[Y^{(e)}
 =g^\star(X_{S^\star}^{(e)})+\varepsilon^{(e)},
 \qquad
 E_e\{\varepsilon^{(e)}\mid X_{S^\star}^{(e)}\}=0,
 \qquad e\in\mathcal E.\]
holds in every environment.
\end{assumption}

\begin{assumption}[Sub-Gaussian response]\label{c3}
There is a constant \(C_Y<\infty\), independent of \(n\) and \(e\), such
that
\[
 \sup_{n,e}\|Y^{(e)}\|_{\psi_2}\le C_Y.
\]
In addition, the conditional fourth moment of the regression error is bounded:
\[
 \sup_{n,e}\ \sup_{x\in[-C_X,C_X]^{s^\star}}
 E_e\bigl\{(\varepsilon^{(e)})^4\mid X_{S^\star}^{(e)}=x\bigr\}<\infty .
\]
\end{assumption}

\begin{assumption}[Bounded design and conditional means]\label{c4}
For fixed constants \(C_X,C_G<\infty\),
\[
 \sup_{n,e}\|X^{(e)}\|_\infty\le C_X\quad\text{a.s.},
 \qquad
 \sup_{n,e,S\in\mathscr S_n(m_n)}
 \|G^{(e,S)}\|_\infty\vee\|\bar G^{(S)}\|_\infty\le C_G,
\]
where the supremum is taken over the chosen
versions of the conditional means.
\end{assumption}

\begin{assumption}[Possibly vanishing omission margin]
\label{c5}
There is a deterministic sequence \(s_{\min,n}>0\) such that
\[
 \inf_{\substack{S\in\mathscr S_n(m_n):\\
                  S^\star\nsubseteq S}}
 \inf_{\varphi\in L_2(X_S)}
 \bigl\|
 \varphi(X_S)-g^\star(X_{S^\star})
 \bigr\|_{2,\bar P}^2
 \ge s_{\min,n}.
\]
\end{assumption}

\begin{assumption}[Cross-environment and augmentation separation]
\label{c6}
For every \(S\subseteq[p_n]\), \(b(S)>0\) implies
\(d(S)>0\). Moreover,
\(\bar\gamma^\star<\infty\). The tuning condition \(\gamma>(1+\delta_\gamma)\bar\gamma^\star\) is stated in Theorem~\ref{thm:stable-screening} rather than repeated here. We assume 
\[
 \kappa_n^{\rm id}>0
 \qquad\text{for every }n.
\]
\end{assumption}

\subsection{ReLU-sieve definition and architecture scales}
\label{app:relu-sieve-notation}

Let \(\sigma(u)=u\vee0\) be the ReLU activation and define the truncation
operator
\[
 \mathsf T_B(u)=\max\{-B,\min\{u,B\}\}.
\]
Let \(B_g>0\) and the integer sequences \(N_n,L_n\ge1\) be deterministic,
set \(B_f=2B_g\), and impose their restrictions in
Assumption~\ref{c7}.

\begin{definition}[Predictor and adversarial ReLU sieves]
\label{def:relu-sieves}
For integers \(k\ge0\), \(L,N\ge1\), and \(B>0\), let
\(\mathcal H_{\rm nn}(k,L,N,B)\) denote the class of fully connected
ReLU networks with \(k\)-dimensional input, depth at most \(L\), and
width at most \(N\), post-composed with \(\mathsf T_B\).
For \(k=0\), the class consists of constant functions with values in
\([-B,B]\).
For every \(S\mathrel{\subseteq}[p_n]\) and \(e\in\mathcal E\), define
\[
 \mathcal G_{S,n}
 =\mathcal H_{\rm nn}(|S|,L_n,N_n,B_g),
 \qquad
 \mathcal F_{e,S,n}
 =\mathcal H_{\rm nn}(|S|,L_n+2,2N_n,B_f).
\]
The zero function belongs to both classes.  In particular,
\[
 \sup_{g\in\mathcal G_{S,n}}\|g\|_\infty\le B_g,
 \qquad
 \sup_{f\in\mathcal F_{e,S,n}}\|f\|_\infty\le B_f.
\]
\end{definition}

Let \(s_0\ge1\), \(C_H>0\), and the integer approximation indices
\(\bar N_n,\bar L_n\ge2\) be deterministic quantities restricted in
Assumption~\ref{c7}.  Following the constructive constants in
\citet[Theorem~1.1]{LuEtAl2021}, for \(k\ge1\), define
\[
 A_W(k)=17s_0^{k+1}3^k k,
 \qquad A_W(0)=1,
 \qquad
 C_{H,X}=C_H\max\{1,(2C_X)^{s_0}\}.
\]
The quantities \(m_n\) and \(\mathscr S_n(m_n)\) are the
localization radius and localized support family defined in
Section~\ref{sec:hd-regime}.  The common architecture used for
all \(k\le m_n\) is required to satisfy
\begin{align}
 N_n&\ge A_W(m_n)(\bar N_n+2)\log_2(8\bar N_n),
 \nonumber\\
 L_n&\ge18s_0^2(\bar L_n+2)\log_2(4\bar L_n)+2m_n.
 \label{eq:inflated-architecture}
\end{align}
For fixed universal constants \(C_W\ge8\) chosen so that \(W_n(k)\) dominates the parameter counts of both the predictor class and the adversarial class of Definition~\ref{def:relu-sieves}, and \(C_V>0\), define, for a support of
size \(k\),
\begin{equation}
\begin{aligned}\label{WV}
 W_n(k)&=C_W\{(k+1)N_n+L_nN_n^2\},
 \\
 V_n(k)&=C_VW_n(k)(L_n+2)\log\{eW_n(k)\}.
\end{aligned}
\end{equation}
The associated support-uniform constructive approximation scale is
\begin{equation}
 a_{{\rm NN},n}
 =85(s_0+1)^{m_n}8^{s_0}C_{H,X}
 (\bar N_n\bar L_n)^{-2s_0/m_n}.
 \label{eq:nn-approximation-scale}
\end{equation}
For \(k=0\), constants are represented exactly.

\begin{assumption}[Support-uniform smoothness and network growth]
\label{c7}
The following conditions hold.
\begin{enumerate}[(i)]
\item \textit{Support-uniform smoothness.}
The integer \(s_0\ge1\) and the constant \(C_H\ge C_G\) do not depend on
\(n\).  Uniformly over \(e\in\mathcal E\),
\(S\in\mathscr S_n(m_n)\), and \(k=|S|\), the functions
\(G^{(e,S)}\) and \(\bar G^{(S)}\) have versions in
\(\mathcal C^{s_0}(k,C_H)\) on \([-C_X,C_X]^k\).

\item \textit{Output truncation and approximation indices.}
The predictor bound \(B_g\ge C_G\) is fixed in \(n\), with
\(B_f=2B_g\) as in Definition~\ref{def:relu-sieves}.  The approximation
indices \(\bar N_n,\bar L_n\) are integers satisfying
\(\bar N_n,\bar L_n\ge2\).

\item \textit{Common network growth.}
The actual integer dimensions \(N_n,L_n\) used in
Definition~\ref{def:relu-sieves} satisfy
\eqref{eq:inflated-architecture}.  The same dimensions are used for
all environments and all supports in \(\mathscr S_n(m_n)\).
\item \textit{Vanishing approximation error.}
The support-uniform approximation scale in
\eqref{eq:nn-approximation-scale} satisfies
\(a_{{\rm NN},n}\to0\). Equivalently, the architecture grows fast
enough that the sieve bias vanishes. The recovery window
\eqref{eq:lambda-support-recovery} imposes the stronger requirement
that the squared sieve bias be dominated by the comparison scale and by
\(\lambda_n\), in the precise sense
\(a_{{\rm NN},n}^2\le\lambda_n/\{2C_{\rm app}(1+\gamma)\}\), which is \(a_{{\rm NN},n}^2=O(\lambda_n)\); only this order is used.
\end{enumerate}
\end{assumption}

\begin{remark}[On the strength of support-uniform smoothness]
\label{rem:smoothness-strength}
Assumption~\ref{c7}(i) imposes a common smoothness
bound on both the environment-specific and pooled
conditional means for every support in the localized
family, including supports that contain descendants
of \(Y\).
Smooth structural equations alone do not ensure
this property.

For the sieve comparison, one may instead impose
the direct uniform approximation condition
\[
\sup_{S\in\mathscr S_n(m_n)}
\sup_{e\in\mathcal E}
\left\{
\inf_{g\in\mathcal G_{S,n}}
\|g-\bar G^{(S)}\|_\infty
\vee
\inf_{g\in\mathcal G_{S,n}}
\|g-G^{(e,S)}\|_\infty
\right\}
\le a_{{\rm NN},n}.
\]
This condition replaces the smoothness requirement
in Assumption~\ref{c7}(i).
The boundedness conditions in Assumption~\ref{c4}
continue to hold for the chosen versions of the
conditional means, with the remaining growth
conditions unchanged.
\end{remark}

\subsection{Fixed-support regression, adaptive testing, and local-power conditions}
\label{app:oracle-conditions}

We retain the sampling structure of Assumption~\ref{c1} and the
bounds in Assumptions~\ref{c3}--\ref{c4}.
The support-indexed quantities are those of
Section~\ref{sec:complete-residual-test}, evaluated at \(S=S^\star\).
For studentization, let
\(R_S=Y-m_S(X_S,\theta_S)\), where \(\theta_S\) is the
population least-squares parameter defined in
Section~\ref{sec:complete-residual-test}, and write
\(\dot m_S(x_S,\theta_S)
=\left.\partial m_S(x_S,\theta)/\partial\theta
\right|_{\theta=\theta_S}\).
Set
\[
\begin{aligned}
 \Gamma_S
 &=E\!\left[
 \dot m_S(X_S,\theta_S)
 \dot m_S(X_S,\theta_S)^\top
 \right],\\
 b_S
 &=E\!\left[
 \dot m_S(X_S,\theta_S)w(X_S)
 \right],\\
 \psi_S(x_S)
 &=w(x_S)
 -\dot m_S(x_S,\theta_S)^\top\Gamma_S^{-1}b_S,\\
 \sigma_0^2(S)
 &=E\!\left[
 R_S^2\{\psi_S(X_S)\}^2
 \right].
\end{aligned}
\]
Here \(w\) is the weight function used in
Section~\ref{sec:complete-residual-test}, and the definitions
involving \(\Gamma_S^{-1}\) apply when \(\Gamma_S\) is
nonsingular.
In every environment \(X_{S^\star}\) has a density \(p_{e}\),
uniformly bounded in \(e,n\). The pooled density is
\(
 \bar p=\sum_e\pi_ep_{e}.
\)

\begin{assumption}[Regression regularity and identification]
\label{c8}
The parameter space \(\Theta_{S^\star}\subset\mathbb R^r\) is compact
and convex, with \(r\) fixed as \(n,p_n\to\infty\); ``fixed'' means independent of \(n\), not necessarily small, and the finite-sample adequacy of the asymptotic approximation when \(r\) is large relative to \(n\) requires separate verification. The function \(m_{S^\star}(x,\theta)\)
is twice continuously differentiable in \(\theta\); it and its
first two parameter derivatives are jointly continuous on
\([-C_X,C_X]^{s^\star}\times\Theta_{S^\star}\).
The 
risk
\(
 E\{Y-m_{S^\star}(X_{S^\star},\theta)\}^2
\)
has a unique minimizer, which is interior under the null.
\end{assumption}

\begin{assumption}[Information and studentization]
\label{c9}
The population information matrix \(\Gamma_{S^\star}\) is nonsingular, and the fitting-adjusted second moment satisfies
\(\sigma_0^2(S^\star)>0.\)
\end{assumption}

\begin{assumption}[Kernel regularity]
\label{c10}
The kernel \(K_{s^\star}\) is nonnegative, even, continuous,
bounded, and compactly supported, with \(\int K_{s^\star}=1\).
The bandwidth satisfies \(h_{n,s^\star}\to0\) and
\(nh_{n,s^\star}^{s^\star}\to\infty\).
\end{assumption}

\begin{assumption}[Local baseline and departure]
\label{c11}
There exists an interior point \(\theta_0^{\rm ext}\) of the
parameter space \(\Theta_{S^\star}\) such that
\[
 m_{S^\star}(X_{S^\star},\theta_0^{\rm ext})
 =
 m_{S_0}(X_{S_0},\theta_0)
 \quad\text{almost surely in every environment}.
\]
This is a compatibility condition between the baseline model on \(S_0\) and the extended parametric family on \(S^\star\); it is not automatic. It states that the baseline conditional mean is nested in the extended model at the interior parameter \(\theta_0^{\rm ext}\).
Assumptions~\ref{c8}--\ref{c9} hold under this baseline model,
and \(x_{S^\star}\mapsto\ell(x_{S_\ell})\) is continuous on
\([-C_X,C_X]^{s^\star}\).
For kernel-branch conclusions, Assumption~\ref{c10} also holds.
\end{assumption}

\begin{assumption}[Residual-target geometry]
\label{c12}
For the support \(S\) under consideration, the moments \(M_S\) exist and \(E(R_S)=0\).
For \(q_S>0\), let \(B_S\) span
\(\mathcal S_{E(R_S\mid X_S)}\), with
\(\Sigma_S=E(X_SX_S^\top)\) the pooled covariance matrix and
\(B_S^\top\Sigma_SB_S\) nonsingular. Assume
\[
 E(X_S\mid B_S^\top X_S)
 =\Sigma_SB_S(B_S^\top\Sigma_SB_S)^{-1}B_S^\top X_S,
 \qquad \operatorname{Var}(X_S\mid B_S^\top X_S)
 \text{ is constant}.
\]
\end{assumption}

\begin{assumption}[Target matrix detectability]
\label{TM}
Under the fixed alternative under consideration, the population
residual target matrix on the true support satisfies
\[
    \|M_{S^\star}\| > 0.
\]
\end{assumption}

\section{Support-recovery notation and auxiliary results}
\label{app:recovery-notation}

This appendix introduces only the additional objects needed for the
support-recovery proofs. The conditional means, pooled laws, norms,
\(b(S)\), \(d(S)\), and identification margin retain their
main-text definitions in Section~\ref{sec:hd-regime}.
For local alternatives, the same objects are evaluated under
\eqref{eq:local-alternative}, as stipulated in the main text.

\subsection{Additional profile notation and localization}
\label{app:profile-notation}

For pooled square-integrable variables, the associated inner product is
\(\langle U,V\rangle_{\bar P}=E(UV)\).
Since the population mixing weights are positive,
\(\mu_{X_S}^{(e)}\ll\bar\mu_{X_S}\) and
\(d\mu_{X_S}^{(e)}/d\bar\mu_{X_S}\le\pi_e^{-1}\).
The main-text pooled conditional mean therefore also has the representation
\[
 \bar G^{(S)}(x_S)=\sum_e\pi_e
 \frac{d\mu_{X_S}^{(e)}}{d\bar\mu_{X_S}}(x_S)
 G^{(e,S)}(x_S).
\]
For \(Z_i^{(e)}=(X_i^{(e)},Y_i^{(e)})\), write
\(P_{e,n_e}h=n_e^{-1}\sum_i h(Z_i^{(e)})\) and
\(P_e h=E_eh(Z^{(e)})\).  Define
\[
 q_{e,S}(z;g,f^{(e)})
 =\frac12\{y-g(x_S)\}^2
 +\gamma\left[\{y-g(x_S)\}f^{(e)}(x_S)-\frac12f^{(e)}(x_S)^2\right],
\]
and
\begin{align*}
 \widehat Q_{n,S}(g,\boldsymbol f)
 &=\sum_e\pi_{e,n}P_{e,n_e}q_{e,S}(\cdot;g,f^{(e)}),\\
 Q_S(g,\boldsymbol f)
 &=\sum_e\pi_eP_eq_{e,S}(\cdot;g,f^{(e)}).
\end{align*}
The identity in
\eqref{eq:adversarial-duality} gives the population FAIR profile
\begin{equation}
 \begin{aligned}
 \mathcal R_\gamma(S)
 =\inf_{g\in L_2(\bar\mu_{X_S})}\Bigg\{
 &\frac12\sum_e\pi_e
 E_e\{Y^{(e)}-g(X_S^{(e)})\}^2
 +\frac\gamma2\sum_e\pi_e
 \|G^{(e,S)}-g\|_{2,e}^2\Bigg\}.
 \end{aligned}
 \label{eq:population-profile-risk}
\end{equation}
The population ReLU-sieve counterpart is
\[
 \mathcal R_{\gamma,n}^{\rm sv}(S)
 =\inf_{g\in\mathcal G_{S,n}}
   \sup_{\boldsymbol f\in\prod_e\mathcal F_{e,S,n}}
   Q_S(g,\boldsymbol f).
\]
The empirical profile is the one defined in Section~\ref{sec:isst}, with
\(\widehat Q_{n,S}
 =\widehat{\mathcal L}_n(S,g)+\gamma\widehat{\mathcal J}_n(S,g,\boldsymbol f)\).
The hard-support estimator and its global optimality property are
those of \eqref{eq:fair_emp}; no additional estimator is introduced.

With \(B_f=2B_g\) and the sieve classes defined in
Definition~\ref{def:relu-sieves}, define
\[
U_n^{\rm loc}=\frac1{2n}\sum_{e,i}(Y_i^{(e)})^2
 +\gamma B_f\frac1n\sum_{e,i}|Y_i^{(e)}|
 +\frac\gamma2B_f^2.
\]
Assumptions~\ref{c1} and \ref{c3} imply
\[
 \sup_n E(U_n^{\rm loc})<\infty,\qquad
 U_n^{\rm loc}-E(U_n^{\rm loc})=o_p(1).
\]
Fix
\(C_{\rm loc}>\sup_nE(U_n^{\rm loc})+1\), enlarging it if necessary to absorb the
fixed value of \(s^\star\), and put
\(\mathcal A_n=\{U_n^{\rm loc}+\lambda_ns^\star\le C_{\rm loc}\}\).
{Since \(\lambda_n\to0\),}
\(P(\mathcal A_n)\to1\).  The proof-localization radius is
\begin{equation}
 m_n=\min\left\{p_n,
 \left\lceil\frac{C_{\rm loc}}{\lambda_n}\right\rceil\right\},
 \qquad
 \mathscr S_n(m_n)=\{S\mathrel{\subseteq}[p_n]:|S|\le m_n\}.
 \label{eq:proof-localization-radius}
\end{equation}

\subsection{Population decomposition and identification margins}
Support comparisons in the recovery argument are restricted to
\(\mathscr S_n(m_n)\). In addition to the main-text quantities
\(b(S)\) and \(d(S)\), define the loss of pooled predictive variation
\[
 r(S)=\|\bar G^{(S\cup S^\star)}-\bar G^{(S)}\|_{2,\bar P}^2,
 \qquad S\mathrel{\subseteq}[p_n].
\]
When comparing functions that depend on different subsets of
covariates, we evaluate each function using the corresponding
coordinates of the same observation, as in
Section~\ref{sec:hd-regime}.
We call a candidate support \(S\) \emph{clean} if it contains
all variables in \(S^\star\) and conditioning on the additional
variables in \(S\setminus S^\star\) does not change the target
conditional mean in any environment.
The family of such supports is
\[
 \mathfrak C_n^{\rm cl}(m_n)
 =
 \left\{
 S\in\mathscr S_n(m_n):
 S^\star\subseteq S,\ 
 G^{(e,S)}(X_S)=g^\star(X_{S^\star})
 \ \text{a.s. for every }e\in\mathcal E
 \right\}.
\]

The margins below use the full candidate support family in
\eqref{eq:gamma-support-recovery}. Define
\begin{align*}
 \Delta_{\gamma,n}
 &=\inf_{\substack{S\mathrel{\subseteq}[p_n]\\b(S)>0}}
   \{\gamma d(S)-b(S)\},\\
 d_{0,n}
 &=\inf_{\substack{S\mathrel{\subseteq}[p_n],\ S^\star\subseteq S,\\
                  b(S)=0,\ d(S)>0}}d(S).
\end{align*}
The margin used in Proposition~\ref{prop:population-decomposition} is
\begin{equation}
 \kappa_n^{\rm id}
 =\frac12\min\{s_{\min,n},\Delta_{\gamma,n},\gamma d_{0,n}\}.
 \label{eq:identification-margin}
\end{equation}
Here \(\sup\varnothing=0\), \(\inf\varnothing=+\infty\), and
\(s_{\min,n}\) is the omission margin in
Assumption~\ref{c5}.  The fixed coefficient \(\gamma\) satisfies \eqref{eq:gamma-support-recovery}.

\begin{prop}[Population identification]\label{prop:population-decomposition}
Under Assumptions~\ref{c2}, \ISSTrev{\ref{c3}}, \ref{c5}, and \ref{c6}, every
\(S\in\mathscr S_n(m_n)\) that contains \(S^\star\) and satisfies
\[
 G^{(e,S)}(X_S)={g^\star}(X_{S^\star})
 \quad\text{a.s. for every }e
\]
has \(\mathcal R_\gamma(S)=\mathcal R_\gamma(S^\star)\).
For every other \(S\in\mathscr S_n(m_n)\),
\begin{equation}
 \mathcal R_\gamma(S)-\mathcal R_\gamma(S^\star)
 \ge\kappa_n^{\rm id}>0.
 \label{eq:population-separation}
\end{equation}
\end{prop}

Under the assumptions of
Proposition~\ref{prop:population-decomposition}, the exact identity
underlying the population comparison is
\begin{equation}
 \mathcal R_\gamma(S)-\mathcal R_\gamma(S^\star)
 =\frac12r(S)+\frac12\{\gamma d(S)-b(S)\},
 \qquad S\in\mathscr S_n(m_n).
 \label{eq:population-decomposition}
\end{equation}
On \(\mathfrak C_n^{\rm cl}(m_n)\), all three terms vanish.  On its
complement, the omission and cross-environment identification
conditions give
\[
 \inf_{S\in\mathscr S_n(m_n)\setminus
 \mathfrak C_n^{\rm cl}(m_n)}
 \{\mathcal R_\gamma(S)-\mathcal R_\gamma(S^\star)\}
 \ge\kappa_n^{\rm id}>0.
\]
This yields the quantitative separation in
\eqref{eq:population-separation}.

\subsection{Support-search entropy and empirical-process scales}
The predictor and adversarial classes are defined in
Definition~\ref{def:relu-sieves}; the architecture quantities
\(A_W(k)\), \(C_{H,X}\), \(N_n\), \(L_n\), \(W_n(k)\),
\(V_n(k)\), and \(a_{{\rm NN},n}\) are defined in
Subsection~\ref{app:relu-sieve-notation}.  Lemma~\ref{lem:relu-difference-closure}
supplies the deterministic closure property used in the sieve-profile
comparison.  This subsection combines the network quantities with the
entropy of the localized support search.

The support-search entropy and total complexity index are
\begin{align}
 \mathcal H_{n,p_n}(m_n)
 &=\log\left\{\sum_{k=0}^{m_n}\binom{p_n}{k}\right\}
 \le m_n\log\left(\frac{ep_n}{m_n}\right),
 \nonumber\\
 D_{n,p_n}
 &=V_n(m_n)\log^2(en)+\mathcal H_{n,p_n}(m_n)+\log n.
 \label{eq:complexity-index}
\end{align}

With \(\gamma\) fixed as in \eqref{eq:gamma-support-recovery}, 
Let \(C_{\rm app}\) be the constant in the uniform sieve-approximation
bound, and choose \(C_{\rm ep}\ge2C\), where \(C\) is the constant in
Lemma~\ref{lem:uniform-profile}.  The comparison scales are
\begin{align}
 \delta_{n,p_n}
 &=C_{\rm app}(1+\gamma)a_{{\rm NN},n}^2
 +C_{\rm ep}(1+\gamma)
 \left\{
 \sqrt{\frac{D_{n,p_n}}{n_{\min}}}
 +\frac{D_{n,p_n}\log(en)}{n_{\min}}
 \right\},
 \label{eq:delta-high-dimensional}\\
 \rho_{n,p_n}&=2\delta_{n,p_n}.
 \label{eq:rho-high-dimensional}
\end{align}
For subsequent proofs, denote the uniform-comparison event by
\begin{equation}\label{eq:uniform-comparison-event}
 \mathcal B_n=
 \left\{\sup_{S\in\mathscr S_n(m_n)}
 \left|\widehat{\mathcal R}_{\gamma,n}^{\rm sv}(S)
       -\mathcal R_\gamma(S)\right|\le\delta_{n,p_n}\right\}.
\end{equation}
Lemma~\ref{lem:uniform-profile} gives \(P(\mathcal B_n)\to1\)
under its stated assumptions.

\begin{remark}[An illustrative ambient-dimension regime]
\label{rem:feasible-growth}
Fix \(\gamma\) as in \eqref{eq:gamma-support-recovery}.
Take \(\lambda_n\asymp(\log n)^{-a}\) with
\(0<a<1/2\), \(\bar N_n\asymp n^\nu\) with
\(0<\nu<1/2\), and \(\bar L_n=2\).
Choose \(N_n,L_n\) by rounding up the lower bounds
in \eqref{eq:inflated-architecture}.
Then \(m_n=O((\log n)^a)\), \(m_n\to\infty\),
\(N_n=n^{\nu+o(1)}\), and \(L_n=O(1+m_n)\).
Consequently, \(V_n(m_n)=n^{2\nu+o(1)}\) and
\[
 \log a_{{\rm NN},n}
 \le C m_n-c(\log n)/m_n
 \le -c'(\log n)^{1-a}
\]
eventually.
If
\[
 \log p_n=o\{n/(\log n)^{1+2a}\},
\]
the logarithm of the support count is at most
\(m_n\log(ep_n)\).
Thus \(D_{n,p_n}=o\{n/(\log n)^{1+a}\}\).
Both sampling terms and the squared approximation
bound are \(o(\lambda_n)\), giving
\(\rho_{n,p_n}=o(\lambda_n)\).

For the null or a fixed alternative with
\(\liminf_n\kappa_n^{\rm id}>0\), this verifies
\eqref{eq:lambda-support-recovery}.
For local alternatives with additional coordinates,
suppose \eqref{eq:local-gap-lower} and
\eqref{eq:local-remainder-margin} hold.
Taking \(\eta_n=(\log n)^{-b}\) with \(0<b<a/2\)
gives \(\lambda_n=o(\eta_n^2)\), verifying
\eqref{eq:weak-retention-condition}
under the remaining assumptions.
\end{remark}

\subsection{Technical lemmas and derived margins}

\begin{lemma}[Difference closure of the adversarial ReLU sieve]
\label{lem:relu-difference-closure}
Under Assumption~\ref{c7}, for every \(S\mathrel{\subseteq}[p_n]\) and
\(e\in\mathcal E\),
\[
 \{g_1-g_2:g_1,g_2\in\mathcal G_{S,n}\}
 \subseteq\mathcal F_{e,S,n}.
\]
\end{lemma}
It is the support-indexed
version of the difference construction in \citet[Lemma~E.4]{gu2025}.
Its proof is given in Appendix~\ref{app:proof-relu-difference}.
\begin{lemma}[Penalty localization]\label{lem:penalty-localization}
Under Assumptions~\ref{c1}, \ref{c3}, and \ref{c7},
\[
 P\{\widehat S^{\rm H}\in\mathscr S_n(m_n)\}\longrightarrow1.
\]
More precisely, \(|\widehat S^{\rm H}|\le m_n\) on
\(\mathcal A_n\).
\end{lemma}

\begin{lemma}[Uniform sieve approximation]
\label{lem:sieve-profile-approximation}
Under Assumptions~\ref{c1}, \ref{c3}, \ref{c4},
and~\ref{c7},
\begin{equation}
 \sup_{S\in\mathscr S_n(m_n)}
 |\mathcal R_{\gamma,n}^{\rm sv}(S)-\mathcal R_\gamma(S)|
 \le C_{\rm app}(1+\gamma)a_{{\rm NN},n}^2.
 \label{eq:sieve-profile-approximation}
\end{equation}
\end{lemma}

\begin{lemma}[Uniform empirical approximation]
\label{lem:uniform-profile}
Under Assumptions~\ref{c1}, \ref{c3}, \ref{c4}, and \ref{c7}, there are
constants \(C,c>0\) such that, for every \(t\ge1\),
\begin{multline}
P\Bigg[
\sup_{S\in\mathscr S_n(m_n)}
\left|\widehat{\mathcal R}_{\gamma,n}^{\rm sv}(S)
-\mathcal R_\gamma(S)\right|
>C_{\rm app}(1+\gamma)a_{{\rm NN},n}^2\\
{}+C(1+\gamma)\left\{
\sqrt{\frac{D_{n,p_n}+t}{n_{\min}}}
+\frac{(D_{n,p_n}+t)\log(en)}{n_{\min}}
\right\}\Bigg]
\le Ce^{-t}+Cn^{-c}.
\label{eq:uniform-profile-probability}
\end{multline}
With \(C_{\rm ep}\) chosen as \(C_{\rm ep}\ge2C\), for all sufficiently large \(n\),
\[
 P\left\{
 \sup_{S\in\mathscr S_n(m_n)}
 \left|\widehat{\mathcal R}_{\gamma,n}^{\rm sv}(S)
       -\mathcal R_\gamma(S)\right|
 >\delta_{n,p_n}
 \right\}
 \le\frac{C}{n}+Cn^{-c}\longrightarrow0.
\]
Consequently,
\[
 \sup_{S\in\mathscr S_n(m_n)}
 |\widehat{\mathcal R}_{\gamma,n}^{\rm sv}(S)
 -\mathcal R_\gamma(S)|=O_p(\delta_{n,p_n}).
\]
\end{lemma}

The last lemma is a conclusion of the architecture and tail conditions.  Its proof combines the pseudo-dimension bound for
piecewise-linear networks \citep{BartlettEtAl2019}, the corresponding
empirical covering bound \citep{AnthonyBartlett1999}, the maximal inequality
of \citet{Adamczak2008}, and a union bound over the localized support family.

For completeness, define the derived penalized margin
\[
 \kappa_n^{\rm pen}
 =\inf_{S\in\mathscr S_n(m_n)\setminus\mathfrak C_n^{\rm cl}(m_n)}
 \left[\mathcal R_\gamma(S)-\mathcal R_\gamma(S^\star)
 +\lambda_n\{|S|-s^\star\}\right].
\]
Proposition~\ref{prop:population-decomposition} implies
\begin{equation}
 \kappa_n^{\rm pen}\ge\kappa_n^{\rm id}-\lambda_ns^\star.
 \label{eq:primitive-to-penalized-margin}
\end{equation}

For use only in the proof of Theorem~\ref{thm:stable-screening}, define
\[
 \kappa_n^{\rm miss}
 :=\frac12\min\{s_{\min,n},\Delta_{\gamma,n}\},
 \qquad
 \kappa_n^{\rm unst}
 :=\frac12\min\{\Delta_{\gamma,n},\gamma d_{0,n}\},
\]
and
\[
 \Lambda_n^{\max}
 :=\begin{cases}
 \{\kappa_n^{\rm miss}-\rho_{n,p_n}\}/s^\star,&s^\star>0,\\[1mm]
 +\infty,&s^\star=0.
 \end{cases}
\]
The compact sufficient conditions in
\eqref{eq:lambda-support-recovery}
imply the three proof inequalities
\(\rho_{n,p_n}<\lambda_n<\Lambda_n^{\max}\) and
\(\rho_{n,p_n}<\kappa_n^{\rm unst}\) for all sufficiently large \(n\).

\section{Fixed-support inference and auxiliary results}
\label{app:fixed-support-results}

The calculations use the quantities in
Section~\ref{sec:complete-residual-test} at the deterministic
support \(S^\star\), with the same support-indexed notation.

\subsection{Exact-support transfer}
For repeated use in the proofs, write
\(\Omega_n^{\rm H}=\{\widehat S^{\rm H}=S^\star\}\)
for the support-recovery event.
For each nonempty support \(S\), fix a measurable selection
\(\widehat\theta_S\) of the argmin in \eqref{eq:theta-hat-support}, for
instance the lexicographically smallest minimizer in a fixed coordinate
ordering. The same measurable minimizer convention is used for every
support and for both the ideal and the selected-support fits. When two
fitted parameters with different support indices are compared, the
comparison is made only on the event where the supports coincide; off
that event the parameter spaces may have different dimensions and no
comparison is defined. This convention is used in
Lemmas~\ref{lem:theta-expansion}--\ref{lem:null-clt} and in the local
analysis.
The same convention governs matrix- and function-valued
comparisons. An object computed at \(\widehat S^{\rm H}\) and compared
with an object indexed by \(S^\star\) is compared only after
multiplication by \(\mathds 1_{\Omega_n^{\rm H}}\), the product being
the zero matrix or the zero function off \(\Omega_n^{\rm H}\); since
\(P(\Omega_n^{\rm H})\to1\), this extension changes no asymptotic
statement. A norm of a matrix computed at \(\widehat S^{\rm H}\) alone
needs no convention, being scalar-valued.

\begin{prop}[Exact-support transfer]\label{prop:oracle-transfer}
Suppose \(P(\widehat S^{\rm H}=S^\star)\to1\) under the sequence of
laws being considered. Let \(\mathsf Z_n(S)\) be a real-valued statistic computed
by the same fitting, preprocessing, and tuning rules for each support.
Use the same fixed convention on samples where a fitted statistic is
undefined. Then, for every Borel set \(B\),
\begin{equation}\label{eq:oracle-transfer-bound}
 \left|P\{\mathsf Z_n(\widehat S^{\rm H})\in B\}
       -P\{\mathsf Z_n(S^\star)\in B\}\right|
 \le P(\widehat S^{\rm H}\ne S^\star)=o(1).
\end{equation}
Consequently, every distributional or probability limit for
\(a_n\{\mathsf Z_n(S^\star)-b_n\}\), with deterministic \(a_n,b_n\), transfers
to the corresponding statistic at \(\widehat S^{\rm H}\).
\end{prop}

\begin{coro}[Oracle equivalence]
\label{thm:exact-statistic-transfer}
Suppose the conditions of Theorem~\ref{thm:stable-screening}
hold. Then we have 
\begin{equation}
P\!\left\{
T_n(\widehat S^{\rm H})=T_n(S^\star)
\right\}\longrightarrow1.
\label{eq:exact-statistic-transfer}
\end{equation}
\end{coro}

\subsection{Least-squares fit and residual replacement}

\begin{lemma}[Least-squares fit at the true support and exact-support transfer]
\label{lem:theta-expansion}
Suppose Assumptions~\ref{c1},  \ref{c2}, \ref{c3}, \ref{c4},
and~\ref{c8} hold at \(S^\star\), with
\(\theta_{S^\star}\in\operatorname{int}(\Theta_{S^\star})\).
Under \(H_0\), suppose further that Assumption~\ref{c9} holds.
Then
\begin{equation}\label{eq:fixed-support-parameter-expansion}
 \widehat\theta_{S^\star}-\theta_{S^\star}
 =\Gamma_{S^\star}^{-1}\frac1n\sum_{j=1}^n
 \dot m_{S^\star}(X_{j,S^\star},\theta_{S^\star})
R_{j,S^\star}+o_p(n^{-1/2}).
\end{equation}
If, in addition, the conditions of
Theorem~\ref{thm:stable-screening} hold under \(H_0\), then
\[
 P(\Omega_n^{\rm H})\longrightarrow1,
 \qquad
 \widehat\theta_{\widehat S^{\rm H}}
 =\widehat\theta_{S^\star}
 \quad\text{on }\Omega_n^{\rm H},
\]
and
\begin{equation}\label{eq:selected-support-parameter-expansion}
 \widehat\theta_{\widehat S^{\rm H}}-\theta_{S^\star}
 =\Gamma_{S^\star}^{-1}\frac1n\sum_{j=1}^n
 \dot m_{S^\star}(X_{j,S^\star},\theta_{S^\star})
 R_{j,S^\star}+o_p(n^{-1/2}),
\end{equation}
under the zero-extension convention of Appendix~C.1.

Under a fixed alternative, the same expansions hold
with \(\Gamma_{S^\star}\) replaced by
\[
 J_{S^\star}
 =E\{\dot m\dot m^{\top}\}
  -E\{\ddot m\,R_{S^\star}\},
\]
provided \(J_{S^\star}\) is nonsingular, where the
derivatives are evaluated at
\((X_{S^\star},\theta_{S^\star})\).
The selected-support expansion additionally requires the
conditions of Theorem~\ref{thm:stable-screening} under that
alternative. In particular,
\(\widehat\theta_{S^\star}-\theta_{S^\star}
=O_p(n^{-1/2})\).
\end{lemma}

\begin{lemma}[Residual replacement and studentization]
\label{lem:residual-replacement}

(i) \textit{Fixed support.}
Suppose Assumptions~\ref{c1}, \ref{c2}, \ref{c3},
\ref{c4}, \ref{c8}, and~\ref{c9} hold at \(S^\star\)
under the law being considered.
Under \(H_0\),
\begin{equation}\label{eq:moment-residual-replacement-true}
 \widehat V_0(S^\star)
 =\frac1n\sum_{j=1}^n
 R_{j,S^\star}
 \psi_{S^\star}(X_{j,S^\star})
 +o_p(n^{-1/2}).
\end{equation}
Under the null or a fixed alternative,
\[
 \widehat\sigma_0^2(S^\star)
 -\sigma_0^2(S^\star)=o_p(1).
\]
Let \(\widetilde V_1(S^\star)\) denote
the kernel statistic obtained by replacing the fitted
residuals in \(\widehat V_1(S^\star)\) with the
population residuals \(R_{j,S^\star}\).
Under a fixed alternative, if
Assumption~\ref{c10} also holds,
\begin{equation}\label{eq:kernel-residual-replacement-true}
 \widehat V_1(S^\star)
 -\widetilde V_1(S^\star)=o_p(1).
\end{equation}

(ii) \textit{Exact-support transfer.}
If, in addition, the conditions of
Theorem~\ref{thm:stable-screening} hold under the
same law, then, under \(H_0\),
\begin{equation}\label{eq:moment-residual-replacement}
 \widehat V_0(\widehat S^{\rm H})
 =\frac1n\sum_{j=1}^n
 R_{j,S^\star}
 \psi_{S^\star}(X_{j,S^\star})
 +o_p(n^{-1/2}),
\end{equation}
under the null or a fixed alternative,
\[
 \widehat\sigma_0^2(\widehat S^{\rm H})
 -\sigma_0^2(S^\star)=o_p(1),
\]
and, under a fixed alternative, if
Assumption~\ref{c10} also holds,
\begin{equation}\label{eq:kernel-residual-replacement}
 \widehat V_1(\widehat S^{\rm H})
 -\widetilde V_1(S^\star)=o_p(1).
\end{equation}
\end{lemma}

\begin{lemma}[Null central limit theorem at the true support]
\label{lem:null-clt}
Suppose Assumptions~\ref{c1}, \ref{c2}, \ref{c3}, \ref{c4}, \ref{c8}, and \ref{c9} hold at \(S^\star\), and suppose \(H_0\) holds. Write
\(\sigma_{0,n}^2(S^\star)
=\sum_e\pi_{e,n}E_e\bigl[\{R_{S^\star}
\psi_{S^\star}(X_{S^\star})\}^2\bigr]\)
for the variance of the normalized sum in \eqref{eq:null-clt-true-support} under the sample
allocation. Assumptions~\ref{c1} and~\ref{c9} give
\begin{equation}\label{eq:null-variance-two-sided}
\lim_{n\to\infty}\sigma_{0,n}^2(S^\star)=\sigma_0^2(S^\star)\in(0,\infty).
\end{equation}
Then
\begin{equation}\label{eq:null-clt-true-support}
\sqrt n\,\widehat V_0(S^\star)
=\frac1{\sqrt n}\sum_{j=1}^n
R_{j,S^\star}\psi_{S^\star}(X_{j,S^\star})+o_p(1)
\Rightarrow N\{0,\sigma_0^2(S^\star)\},
\end{equation}
and
\begin{equation}\label{eq:null-chi-true-support}
\frac{n\widehat V_0(S^\star)^2}{\widehat\sigma_0^2(S^\star)}
\Rightarrow\chi_1^2.
\end{equation}
The limit in
\eqref{eq:null-clt-true-support} is a triangular-array limit for the
\(n\)-indexed variance \(\sigma_{0,n}^2(S^\star)\). In standardized
form, with \(\Phi\) the standard normal distribution function,
\[
\sup_{t\in\mathbb R}
\Bigl|P\Bigl\{\frac{\sqrt n\,\widehat V_0(S^\star)}
{\sigma_{0,n}(S^\star)}\le t\Bigr\}-\Phi(t)\Bigr|
\longrightarrow0,
\]
an equivalent formulation by \eqref{eq:null-variance-two-sided}.
\end{lemma}

\subsection{Residual target matrix and branch indication}

\begin{theorem}[Residual target on the true and estimated invariant supports]
\label{thm:M-rate}
Suppose the conditions of Theorem~\ref{thm:stable-screening} hold
under the law being considered, and Assumptions~\ref{c8}--\ref{c9}
hold at \(S^\star\). Under \(H_0\),
\[
 \|\widehat M_{S^\star}\|=O_p(n^{-1}),
 \qquad
 \|\widehat M_{\widehat S^{\rm H}}\|=O_p(n^{-1}).
\]
Under a fixed alternative,
\[
 \|\widehat M_{S^\star}-M_{S^\star}\|=o_p(1),
 \qquad
\bigl\|\bigl(\widehat M_{\widehat S^{\rm H}}
-M_{S^\star}\bigr)\mathds 1_{\Omega_n^{\rm H}}\bigr\|=o_p(1).
\]
The last difference uses the zero-extension convention
of Appendix~C.1.
\end{theorem}

\begin{theorem}[Branch consistency with an estimated invariant support]
\label{thm:q-consistency}
Suppose the conditions of Theorem~\ref{thm:stable-screening}
hold under the law being considered, and
Assumptions~\ref{c8}--\ref{c9} hold at \(S^\star\),
with \(s^\star\ge1\).
Let \(c_{1n},c_{2n}>0\) tend to zero, and fix
\(\tau_{\rm q}\in(0,1)\).

\begin{enumerate}[(i)]
\renewcommand{\labelenumi}{(\roman{enumi})}
    \item 
 Under \(H_0\), if \(n^2c_{1n}c_{2n}\to\infty\), then
\[
 P(\widehat q_{S^\star}=0)\longrightarrow1,\qquad
 P(\widehat q_{\widehat S^{\rm H}}=0)\longrightarrow1.
\]

\item Under a fixed alternative satisfying Assumption~\ref{TM}, 
\[
 P(\widehat q_{S^\star}>0)\longrightarrow1,\qquad
 P(\widehat q_{\widehat S^{\rm H}}>0)\longrightarrow1.
\]
\end{enumerate}
\end{theorem}

\section{Local-support and local-power auxiliary results}
\label{app:local-notation}

The support sets and local departure are those of
Section~\ref{sec:local-alternatives}. In particular, no new baseline or
weak-support partition is introduced here. Assumption~\ref{c11} specifies
the local baseline conditions.

\subsection{Weak-block separation and tuning endpoints}

For \(S_0\subseteq S\), writing
\(\varphi(X_S)=m_{S_0}(X_{S_0},\theta_0)+\eta_n\mathfrak d(X_S)\) gives
\[
 \inf_{\varphi\in L_2(X_S)}
 \|\varphi(X_S)-g_n^\star(X_{S^\star})\|_{2,\bar P}^2
 =\eta_n^2\inf_{\mathfrak d\in L_2(X_S)}
 \|\mathfrak d(X_S)-{\ell(X_{S_\ell})}\|_{2,\bar P}^2.
\]
Define
\[
 \mathscr W_n
 =\{S\in\mathscr S_n(m_n):S_0\subseteq S,\ S_{\mathrm w}\nsubseteq S\}.
\]
The weak-block population separation condition is
\begin{equation}
 \inf_{S\in\mathscr W_n}
 \{\mathcal R_\gamma(S)-\mathcal R_\gamma(S^\star)\}
 \ge\underline c_{\mathrm w}\eta_n^2
 \quad\text{for some }\underline c_{\mathrm w}>0.
 \label{eq:local-gap-lower}
\end{equation}
For the remaining supports, put
\begin{align*}
 s_{{\rm core},n}
 &=\inf_{\substack{S\in\mathscr S_n(m_n):\\S_0\nsubseteq S}}
   \inf_{\varphi\in L_2(X_S)}
   \|\varphi(X_S)-g_n^\star(X_{S^\star})\|_{2,\bar P}^2,\\
 \Delta_{\gamma,n}^{\rm rem}
 &=\inf_{\substack{S\in\mathscr S_n(m_n)\setminus\mathscr W_n:\\b(S)>0}}
   \{\gamma d(S)-b(S)\},\\
 d_{0,n}^{\rm rem}
 &=\inf_{\substack{S\in\mathscr S_n(m_n)\setminus\mathscr W_n:\\
 S^\star\subseteq S,\ b(S)=0,\ d(S)>0}}d(S).
\end{align*}
Assume, for a fixed \(c_{\rm rem}>0\),
\begin{equation}
 \min\{s_{{\rm core},n},\Delta_{\gamma,n}^{\rm rem},
 \gamma d_{0,n}^{\rm rem}\}\ge c_{\rm rem}
 \quad\text{eventually}.
 \label{eq:local-remainder-margin}
\end{equation}
The quantities used in the proof of Corollary~\ref{thm:local-screen} are
\begin{align}
 \kappa_{\mathrm w,n}^{\rm miss}
 &=\underline c_{\mathrm w}\eta_n^2,
 \label{eq:kappa-w-miss}\\
 \kappa_{0,n}^{\rm miss}
 &=\tfrac12\min\{s_{{\rm core},n},\Delta_{\gamma,n}^{\rm rem}\},
 \label{eq:kappa-0-miss}\\
 \kappa_n^{\rm unst,w}
 &=\tfrac12\min\{\Delta_{\gamma,n}^{\rm rem},
                  \gamma d_{0,n}^{\rm rem}\}.
 \label{eq:kappa-unst-w}
\end{align}
Moreover,
\begin{align*}
 \Lambda_{\mathrm w,n}^{\max}
 &=\begin{cases}
 (\kappa_{\mathrm w,n}^{\rm miss}-\rho_{n,p_n})/|S_{\mathrm w}|,&|S_{\mathrm w}|>0,\\
 +\infty,&|S_{\mathrm w}|=0,
 \end{cases}\\
 \Lambda_{0,n}^{\max}
 &=\begin{cases}
 (\kappa_{0,n}^{\rm miss}-\rho_{n,p_n})/s^\star,&|S_0|>0,\\
 +\infty,&|S_0|=0,
 \end{cases}\\
 \Lambda_{n,\mathrm w}^{\max}
 &=\min\{\Lambda_{\mathrm w,n}^{\max},\Lambda_{0,n}^{\max}\}.
\end{align*}

The interval inequalities in \eqref{eq:weak-retention-condition}
can be written in endpoint form as
\[
 \rho_{n,p_n}<\lambda_n<\Lambda_{n,\mathrm w}^{\max},
 \qquad
 \rho_{n,p_n}<\kappa_n^{\rm unst,w},
 \qquad
 \lambda_n\to0.
\]
For \(S_{\mathrm w}\ne\varnothing\), its weak-block component is equivalent to
\(\rho_{n,p_n}+|S_{\mathrm w}|\lambda_n<\underline c_{\mathrm w}\eta_n^2\),
together with \(\lambda_n>\rho_{n,p_n}\).

\subsection{Local fitting, target matrices, and branch indication}
\label{app:local-fit-notation}

The local population quantities are those defined in
Section~\ref{sec:local-alternatives}.
Write
\[
 v(x)=E(\varepsilon^2\mid X_{S^\star}=x).
\]
With \(\ell_\perp^\star\) as defined below, the unnormalized kernel quantities are
\begin{equation}
\begin{aligned}
 c_\ell^\star
 &=\int_{\mathbb R^{s^\star}}
   \{\ell_\perp^\star(x)\}^2\bar p(x)^2\,dx,\\
 \Sigma_1^\star
 &=2\left\{\int_{\mathbb R^{s^\star}}K_{s^\star}(u)^2\,du\right\}
   \left\{\int_{\mathbb R^{s^\star}}
   v(x)^2\bar p(x)^2\,dx\right\}.
\end{aligned}
\label{eq:local-kernel-constants}
\end{equation}
Equivalently,
\[
 c_\ell^\star=(\sigma_0^\star)^2\mu_1^\star,
 \qquad
 \Sigma_1^\star=(\sigma_0^\star)^4
                         \operatorname{var}^\star.
\]

At the baseline parameter \(\theta_0^{\rm ext}\), define
\[
\begin{aligned}
 a^\star
 &=(\Gamma_0^\star)^{-1}
 E\!\left[
 \dot m_{S^\star}(X_{S^\star},\theta_0^{\rm ext})
 \ell(X_{S_\ell})
 \right],\\
 \ell_\perp^\star(x_{S^\star})
 &=\ell(x_{S_\ell})
 -\dot m_{S^\star}(x_{S^\star},\theta_0^{\rm ext})^\top a^\star.
\end{aligned}
\]
The function \(\ell_\perp^\star\) is the departure remaining
after first-order parametric refitting.
Using the same pooled-centering convention as for
\(M_{S^\star}\), define the local residual-target matrix
\[
\begin{aligned}
 \widetilde M^\star
 ={}&
 E\!\left[
 \ell_\perp^\star(X_{S^\star})X_{S^\star}
 \right]
 E\!\left[
 \ell_\perp^\star(X_{S^\star})X_{S^\star}
 \right]^\top\\
 &+
 E\!\left[
 \ell_\perp^\star(X_{S^\star})
 X_{S^\star}X_{S^\star}^\top
 \right]
 E\!\left[
 \ell_\perp^\star(X_{S^\star})
 X_{S^\star}X_{S^\star}^\top
 \right]^\top.
\end{aligned}
\]
This matrix describes the leading local signal in the
residual target after parametric refitting.

\begin{theorem}[Local fit and branch indication on the estimated invariant support]
\label{thm:local-M-q}
Suppose Assumption~\ref{c11} and the conditions of
Corollary~\ref{thm:local-screen} hold along
\eqref{eq:local-alternative}. Let \(s^\star\ge1\) and
\(\eta_n\ge0\) with \(\eta_n\to0\).
The following conclusions hold for both \(S=S^\star\)
and \(S=\widehat S^{\rm H}\), with the zero-extension convention of
Appendix~C.1 for the latter. In particular,
\begin{align}
 \widehat\theta_S-\theta_0^{\rm ext}
 &= (\Gamma_0^\star)^{-1}\frac1n\sum_{j=1}^n
 \dot m_{S^\star}(X_{j,S^\star},\theta_0^{\rm ext})\varepsilon_j
 +\eta_n a^\star+O_p(\eta_n^2)+o_p(n^{-1/2}),
 \label{eq:local-parameter-expansion}\\
 \|\widehat M_S-\eta_n^2\widetilde M^\star\|
 &=O_p\!\left(n^{-1}+\frac{\eta_n}{\sqrt n}+\eta_n^3\right).
 \notag
\end{align}
Let \(c_{1n},c_{2n}>0\) tend to zero and fix
\(\tau_{\rm q}\in(0,1)\).
\begin{enumerate}[(i)]
\item If \(\eta_n=O(n^{-1/2})\) and \(n^2c_{1n}c_{2n}\to\infty\),
then \(P(\widehat q_S=0)\to1\).

\item Suppose \(\sqrt n\,\eta_n\to\infty\)
and \(c_{1n}c_{2n}=o(\eta_n^4)\). Write
\(r_M=\operatorname{rank}(\widetilde M^\star)\).
If \(\widetilde M^\star\ne0\), then
\(P(\widehat q_S>0)\to1\). More precisely,
\begin{enumerate}[(a)]
\item If \(r_M=s^\star\), then
\(P(\widehat q_S=s^\star)\to1\).
\item If \(1\le r_M<s^\star\), then
\(P(\widehat q_S\ge r_M)\to1\).
\end{enumerate}
\end{enumerate}
\end{theorem}

\begin{remark}When \(1\le r_M<s^\star\), overestimating \(r_M\)
does not affect branch selection. The product bound in the proof of
part~(ii) gives \(P(\widehat q_S<r_M)\to0\) without requiring
the individual ratios beyond \(r_M\) to converge to one.
This avoids the additional lower bounds on \(c_{1n}c_{2n}\)
used to control those ratios in the supplementary proof of
Theorem~5 of \citet{lizhu}.
\end{remark}

\begin{lemma}[Degenerate \(U\)-statistic limit]
\label{lem:degenerate-U}
Suppose Assumptions~\ref{c1}--\ref{c4} and~\ref{c10}
hold along \eqref{eq:local-alternative} at \(S^\star\), with
\(d=s^\star\ge1\) and \(h=h_n^\star\). Assume the environment
densities \(p_e\) of \(X_{S^\star}\) are uniformly bounded, as in
Appendix~\ref{app:oracle-conditions}. Let
\[
 U_n=\frac{1}{n(n-1)h^d}\sum_{j\ne k}
 \varepsilon_j\varepsilon_k
 K_d\!\left(\frac{X_{j,S^\star}-X_{k,S^\star}}{h}\right).
\]
Then
\[
 nh^{d/2}U_n\Rightarrow N(0,\Sigma_1^\star),
\]
where \(\Sigma_1^\star\) is given by \eqref{eq:local-kernel-constants}.
If \(\Sigma_1^\star=0\), the limit is degenerate at zero.
\end{lemma}

\section{Proofs}\label{app:proofs}

The selection arguments concern the ideal hard-support estimator
\(\widehat S^{\rm H}\), not the numerical Gumbel support.
The organization follows the dependence of the inferential results on
support recovery and fixed-support calculations.

\subsection{Support recovery}\label{app:proofs-recovery}

\subsubsection{Proof of Lemma~\ref{lem:relu-difference-closure}}
\label{app:proof-relu-difference}
\begin{proof}[\unskip\nopunct]
Fix \(S\mathrel{\subseteq}[p_n]\), \(e\in\mathcal E\), and
\(g_1,g_2\in\mathcal G_{S,n}\).  If \(|S|=0\), then \(g_1\) and
\(g_2\) are constants in \([-B_g,B_g]\), so
\(g_1-g_2\) is a constant in \([-2B_g,2B_g]=[-B_f,B_f]\) and hence
belongs to \(\mathcal F_{e,S,n}\).

Now suppose \(|S|\ge1\).  By Definition~\ref{def:relu-sieves}, there are
untruncated ReLU networks \(\widetilde g_1,\widetilde g_2\), each of
depth at most \(L_n\) and width at most \(N_n\), such that
\[
 g_j=\mathsf T_{B_g}\circ\widetilde g_j,
 \qquad j=1,2.
\]
The two networks can be run in parallel, producing
\((\widetilde g_1,\widetilde g_2)\) with width at most \(2N_n\).
For every \(u\in\mathbb R\),
\[
 \mathsf T_{B_g}(u)
 =\sigma(u+B_g)-\sigma(u-B_g)-B_g.
\]
Thus one additional ReLU layer can compute the clipped outputs
\(g_1\) and \(g_2\), and a final affine layer can form
\(g_1-g_2\).  The resulting network has depth at most \(L_n+2\)
and width at most
\(\max\{2N_n,4\}=2N_n\), since
Assumption~\ref{c7} implies \(N_n\ge2\).
Finally,
\[
 |g_1-g_2|\le2B_g=B_f,
\]
so the terminal truncation \(\mathsf T_{B_f}\) leaves the constructed
function unchanged.  Hence
\(g_1-g_2\in\mathcal F_{e,S,n}\), proving the inclusion.
\end{proof}

\subsubsection{Proof of Lemma~\ref{lem:penalty-localization}}
\label{app:proof-penalty-localization}
\begin{proof}[\unskip\nopunct]
By Definition~\ref{def:relu-sieves}, every adversarial class contains zero.
\[
 \sup_{\boldsymbol f}\widehat Q_{n,S}(g,\boldsymbol f)
 \ge \widehat Q_{n,S}(g,\boldsymbol 0)
 =\frac1{2n}\sum_{e,i}\{Y_i^{(e)}-g(X_{i,S}^{(e)})\}^2\ge0.
\]
Hence \(\widehat{\mathcal R}_{\gamma,n}^{\rm sv}(S)\ge0\) for every support.
By the defining global-minimum property in
\eqref{eq:fair_emp},
\begin{align*}
 \lambda_n|\widehat S^{\rm H}|
 &\le \widehat{\mathcal R}_{\gamma,n}^{\rm sv}(\widehat S^{\rm H})
      +\lambda_n|\widehat S^{\rm H}|\\
 &\le \widehat{\mathcal R}_{\gamma,n}^{\rm sv}(S^\star)
      +\lambda_ns^\star
 \le U_n^{\rm loc}+\lambda_ns^\star.
\end{align*}
The last inequality follows by choosing \(g=0\) and using
\(|f^{(e)}|\le B_f\).  Assumption~\ref{c3} gives
\[
 \frac1n\sum_{e,i}Y_i^{(e)2}=O_p(1),
 \qquad
 \frac1n\sum_{e,i}|Y_i^{(e)}|=O_p(1),
\]
so \(U_n^{\rm loc}=O_p(1)\).  On
\(\mathcal A_n\),
\(|\widehat S^{\rm H}|\le C_{\rm loc}/\lambda_n\).
Together with \(|\widehat S^{\rm H}|\le p_n\),
this implies
\(|\widehat S^{\rm H}|\le m_n\).
Since \(P(\mathcal A_n)\to1\), the lemma follows.

\end{proof}

\subsubsection{Proof of Lemma~\ref{lem:sieve-profile-approximation}}
\label{app:proof-sieve-profile}
\begin{proof}[\unskip\nopunct]
Fix an arbitrary support \(S\in\mathscr S_n(m_n)\), put
\(k=|S|\), and abbreviate
\[
 G_e=G^{(e,S)},\qquad
 \bar G=\bar G^{(S)}.
\]
Because
\(d\mu_{X_S}^{(e)}/d\bar\mu_{X_S}\le\pi_e^{-1}\), every
\(g\in L_2(\bar\mu_{X_S})\) also belongs to
\(L_2(\mu_{X_S}^{(e)})\).  We prove the two one-sided bounds separately.

\paragraph{Step 1: exact profiling of the ideal adversary.}
For any \(g\in L_2(\bar\mu_{X_S})\) and
\(f^{(e)}\in L_2(\mu_{X_S}^{(e)})\), the fact that \(f^{(e)}(X_S)\) is
\(X_S\)-measurable gives
\begin{align}
 E_e\left[\{Y-g(X_S)\}f^{(e)}(X_S)-\frac12f^{(e)}(X_S)^2\right]
 &=E_e\left[\{G_e(X_S)-g(X_S)\}f^{(e)}(X_S)
             -\frac12f^{(e)}(X_S)^2\right] \nonumber\\
 &=\frac12\|G_e-g\|_{2,e}^2
   -\frac12\|f^{(e)}-(G_e-g)\|_{2,e}^2.
 \label{eq:proof-square-completion}
\end{align}
The first equality is the tower property, and the second is the identity
\(ab-b^2/2=a^2/2-(b-a)^2/2\), integrated under
\(\mu_{X_S}^{(e)}\).  The last term is nonpositive and vanishes at
\(f^{(e)}=G_e-g\).  Therefore
\[
 \sup_{f^{(e)}\in L_2(\mu_{X_S}^{(e)})}
 E_e\left[\{Y-g\}f^{(e)}-\frac12\{f^{(e)}\}^2\right]
 =\frac12\|G_e-g\|_{2,e}^2.
\]

We next derive the pooled decompositions used below.  Let
\(\rho_{e,S}=d\mu_{X_S}^{(e)}/d\bar\mu_{X_S}\).  The definitions of the
mixture marginal and \(\bar G\) imply
\[
 \sum_e\pi_e\rho_{e,S}=1,
 \qquad
 \sum_e\pi_e\rho_{e,S}G_e=\bar G
 \quad \bar\mu_{X_S}\text{-a.s.}
\]
Hence, for every \(h\in L_2(\bar\mu_{X_S})\),
\begin{align*}
 \sum_e\pi_e\langle G_e-\bar G,h\rangle_e
 &=\int h(x_S)
   \left\{\sum_e\pi_e\rho_{e,S}(x_S)
   [G_e(x_S)-\bar G(x_S)]\right\}
   d\bar\mu_{X_S}(x_S)\\
 &=0.
\end{align*}
Taking \(h=\bar G-g\) and expanding the square yields
\begin{align*}
 \sum_e\pi_e\|G_e-g\|_{2,e}^2
 &=\sum_e\pi_e
   \|G_e-\bar G+\bar G-g\|_{2,e}^2\\
 &=\sum_e\pi_e\|G_e-\bar G\|_{2,e}^2
   +\|\bar G-g\|_{2,\bar P}^2\\
 &=d(S)+\|\bar G-g\|_{2,\bar P}^2.
\end{align*}
Similarly, because
\(E_e\{Yg(X_S)\}=E_e\{G_e g(X_S)\}\),
\begin{align*}
 \frac12\sum_e\pi_eE_e\{Y-g(X_S)\}^2
 &=c_{Y,2}-\sum_e\pi_eE_e\{G_e g\}
   +\frac12\|g\|_{2,\bar P}^2\\
 &=c_{Y,2}-\langle\bar G,g\rangle_{\bar P}
   +\frac12\|g\|_{2,\bar P}^2\\
 &=c_{Y,2}-\frac12\|\bar G\|_{2,\bar P}^2
   +\frac12\|g-\bar G\|_{2,\bar P}^2,
\end{align*}
where \(c_{Y,2}=\frac12\sum_e\pi_eE_eY^2\).
The pooled inner product is the one introduced in
Appendix~\ref{app:profile-notation}.
Combining these two decompositions with the ideal adversarial supremum gives,
for every \(g\in L_2(\bar\mu_{X_S})\),
\[
 \sup_{\boldsymbol f\in\prod_eL_2(\mu_{X_S}^{(e)})}
 Q_S(g,\boldsymbol f)
 =c_{Y,2}-\frac12\|\bar G\|_{2,\bar P}^2
  +\frac\gamma2d(S)
  +\frac{1+\gamma}{2}\|g-\bar G\|_{2,\bar P}^2.
\]
The final term is nonnegative and equals zero at \(g=\bar G\).  It follows
that
\begin{equation}
 \mathcal R_\gamma(S)
 =c_{Y,2}-\frac12\|\bar G\|_{2,\bar P}^2
  +\frac\gamma2d(S),
 \qquad
 \sup_{\boldsymbol f\in\prod_eL_2}Q_S(g,\boldsymbol f)
 =\mathcal R_\gamma(S)
  +\frac{1+\gamma}{2}\|g-\bar G\|_{2,\bar P}^2.
 \label{eq:explicit-ideal-profile}
\end{equation}
Thus \(\bar G\) is the ideal profiled predictor, and the excess ideal
profile at an arbitrary \(g\) is exactly
\((1+\gamma)\|g-\bar G\|_{2,\bar P}^2/2\).

\paragraph{Step 2: uniformly accurate sieve elements.}
Assumption~\ref{c7}, Definition~\ref{def:relu-sieves}, and the
constructive ReLU approximation theorem of \citet{LuEtAl2021}, after
rescaling \([-C_X,C_X]^k\) to \([0,1]^k\), provide, simultaneously
for all \(e\in\mathcal E\), functions
\(g_S,u_{e,S}\in\mathcal G_{S,n}\) satisfying
\[
 \|g_S-\bar G\|_\infty\le a_{{\rm NN},n},
 \qquad
 \|u_{e,S}-G_e\|_\infty\le a_{{\rm NN},n}.
\]
For \(k=0\), the relevant functions are constants and are represented
exactly.  For \(k\ge1\), the common architecture in
\eqref{eq:inflated-architecture} dominates the dimension-\(k\) architecture
required by the approximation theorem.  Because
\(\|G_e\|_\infty\vee\|\bar G\|_\infty\le C_G\le B_g\), truncation to
\([-B_g,B_g]\) cannot increase either approximation error.  Consequently,
\[
 \|g_S-\bar G\|_{2,\bar P}^2\le a_{{\rm NN},n}^2,
 \qquad
 \sum_e\pi_e\|u_{e,S}-G_e\|_{2,e}^2\le a_{{\rm NN},n}^2.
\]
Moreover, Lemma~\ref{lem:relu-difference-closure} gives
\[
 u_{e,S}-g\in\mathcal F_{e,S,n}
 \qquad\text{for every }g\in\mathcal G_{S,n}
 \text{ and every }e\in\mathcal E.
\]
This inclusion is the key device for the lower bound: it supplies an
explicit feasible sieve discriminator that approximates the ideal maximizer
\(G_e-g\).

\paragraph{Step 3: upper bound for the sieve profile.}
Evaluate the outer infimum at \(g_S\), and then enlarge each adversarial
class from \(\mathcal F_{e,S,n}\) to its ideal \(L_2\) space.  Using
\eqref{eq:explicit-ideal-profile},
\begin{align*}
 \mathcal R_{\gamma,n}^{\rm sv}(S)
 &=\inf_{g\in\mathcal G_{S,n}}
   \sup_{\boldsymbol f\in\prod_e\mathcal F_{e,S,n}}
   Q_S(g,\boldsymbol f)\\
 &\le
   \sup_{\boldsymbol f\in\prod_e\mathcal F_{e,S,n}}
   Q_S(g_S,\boldsymbol f)\\
 &\le
   \sup_{\boldsymbol f\in\prod_eL_2(\mu_{X_S}^{(e)})}
   Q_S(g_S,\boldsymbol f)\\
 &=\mathcal R_\gamma(S)
   +\frac{1+\gamma}{2}\|g_S-\bar G\|_{2,\bar P}^2\\
 &\le\mathcal R_\gamma(S)
   +\frac{1+\gamma}{2}a_{{\rm NN},n}^2.
\end{align*}
The direction of each inequality is now explicit: fixing one feasible
predictor can only increase the outer infimum, whereas enlarging the
adversarial class can only increase the inner supremum.

\paragraph{Step 4: lower bound for the sieve profile.}
Fix an arbitrary \(g\in\mathcal G_{S,n}\).  For each environment choose the
specific feasible discriminator
\[
 f_{e,g}=u_{e,S}-g\in\mathcal F_{e,S,n}.
\]
Substituting this choice into the completed-square identity
\eqref{eq:proof-square-completion} gives
\begin{align*}
 &E_e\left[\{Y-g\}(u_{e,S}-g)
       -\frac12(u_{e,S}-g)^2\right]\\
 &\quad=\frac12\|G_e-g\|_{2,e}^2
       -\frac12\|(u_{e,S}-g)-(G_e-g)\|_{2,e}^2\\
 &\quad=\frac12\|G_e-g\|_{2,e}^2
       -\frac12\|u_{e,S}-G_e\|_{2,e}^2.
\end{align*}
The supremum over the sieve adversaries is at least the value at this
particular vector \((f_{e,g})_{e\in\mathcal E}\).  Therefore
\begin{align*}
 &\sup_{\boldsymbol f\in\prod_e\mathcal F_{e,S,n}}
 Q_S(g,\boldsymbol f)\\
 &\quad\ge
 \frac12\sum_e\pi_eE_e\{Y-g\}^2
 +\frac\gamma2\sum_e\pi_e\|G_e-g\|_{2,e}^2
 -\frac\gamma2\sum_e\pi_e
      \|u_{e,S}-G_e\|_{2,e}^2\\
 &\quad=
 \mathcal R_\gamma(S)
 +\frac{1+\gamma}{2}\|g-\bar G\|_{2,\bar P}^2
 -\frac\gamma2\sum_e\pi_e
      \|u_{e,S}-G_e\|_{2,e}^2\\
 &\quad\ge
 \mathcal R_\gamma(S)-\frac\gamma2a_{{\rm NN},n}^2.
\end{align*}
The equality is the fixed-\(g\) identity in
\eqref{eq:explicit-ideal-profile}; the last inequality uses
\(\|g-\bar G\|_{2,\bar P}^2\ge0\) and the pooled approximation bound for
\(u_{e,S}\).  Since this inequality holds for every
\(g\in\mathcal G_{S,n}\), taking the infimum over \(g\) gives
\[
 \mathcal R_{\gamma,n}^{\rm sv}(S)
 \ge\mathcal R_\gamma(S)-\frac\gamma2a_{{\rm NN},n}^2.
\]

\paragraph{Step 5: uniformization over the support class.}
The preceding argument was carried out for an arbitrary
\(S\in\mathscr S_n(m_n)\).
By Assumption~\ref{c7}, Definition~\ref{def:relu-sieves},
Lemma~\ref{lem:relu-difference-closure}, and
\eqref{eq:inflated-architecture}, the approximation scale
\(a_{{\rm NN},n}\), the predictor and adversary output bounds, and the
difference-closure construction are common to all
\(S\in\mathscr S_n(m_n)\).
Hence, for every such \(S\),
\[
 -\frac{\gamma}{2}a_{{\rm NN},n}^2
 \le
 \mathcal R_{\gamma,n}^{\rm sv}(S)
 -\mathcal R_\gamma(S)
 \le
 \frac{1+\gamma}{2}a_{{\rm NN},n}^2 .
\]
Since \(\gamma\le 1+\gamma\), it follows simultaneously for all
\(S\in\mathscr S_n(m_n)\) that
\[
 \left|
 \mathcal R_{\gamma,n}^{\rm sv}(S)
 -\mathcal R_\gamma(S)
 \right|
 \le
 \frac{1+\gamma}{2}a_{{\rm NN},n}^2 .
\]
Therefore,
\[
 \sup_{S\in\mathscr S_n(m_n)}
 \left|
 \mathcal R_{\gamma,n}^{\rm sv}(S)
 -\mathcal R_\gamma(S)
 \right|
 \le
 \frac{1+\gamma}{2}a_{{\rm NN},n}^2 .
\]
Thus \eqref{eq:sieve-profile-approximation} holds with
\(C_{\rm app}=1/2\).

\end{proof}

\subsubsection{Proof of Proposition~\ref{prop:population-decomposition}}
\label{app:proof-population-identification}
\begin{proof}[\unskip\nopunct]
Fix \(S\in\mathscr S_n(m_n)\). Expectations, conditional means,
norms, and the pooled inner product follow Section~\ref{sec:hd-regime}
and Appendix~\ref{app:profile-notation}.

\paragraph{Step 1: an explicit expression for the ideal population
profile.}
For a fixed predictor \(g\in L_2(\bar\mu_{X_S})\), a fixed environment
\(e\), and any \(f^{(e)}\in L_2(\mu_{X_S}^{(e)})\), the fact that
\(f^{(e)}(X_S)\) is \(X_S\)-measurable gives
\begin{align*}
 &E_e\left[\{Y-g(X_S)\}f^{(e)}(X_S)-\frac12f^{(e)}(X_S)^2\right]\\
 &\quad=E_e\left[\{G^{(e,S)}(X_S)-g(X_S)\}f^{(e)}(X_S)
                 -\frac12f^{(e)}(X_S)^2\right]\\
 &\quad=\frac12\|G^{(e,S)}-g\|_{2,e}^2
       -\frac12\|f^{(e)}-\{G^{(e,S)}-g\}\|_{2,e}^2.
\end{align*}
The candidate maximizer is admissible.  Indeed, conditional Jensen gives
\[
 \|G^{(e,S)}\|_{2,e}^2\le E_e(Y^2)<\infty.
\]
Moreover, since
\(d\mu_{X_S}^{(e)}/d\bar\mu_{X_S}\le\pi_e^{-1}\),
\[
 \|g\|_{2,e}^2
 \le\pi_e^{-1}\|g\|_{2,\bar P}^2<\infty
 \qquad\text{for every }g\in L_2(\bar\mu_{X_S}).
\]
Consequently, the supremum is attained at
\(f^{(e),\circ}=G^{(e,S)}-g\), and
\[
 \sup_{f^{(e)}\in L_2(\mu_{X_S}^{(e)})}
 E_e\left[\{Y-g(X_S)\}f^{(e)}(X_S)-\frac12f^{(e)}(X_S)^2\right]
 =\frac12\|G^{(e,S)}-g\|_{2,e}^2.
\]
Because the adversarial class is a Cartesian product over environments,
the supremum separates across its environment-specific coordinates.  Thus,
after profiling out the adversaries, the ideal criterion at support \(S\) is
\[
 \Phi_S(g)
 =\frac12\sum_e\pi_eE_e\{Y-g(X_S)\}^2
  +\frac\gamma2\sum_e\pi_e
        \|G^{(e,S)}-g\|_{2,e}^2.
\]

We next decompose the two terms in \(\Phi_S(g)\).  For every square-integrable
\(X_S\)-measurable function \(a(X_S)\),
\begin{align*}
 \sum_e\pi_eE_e\bigl[G^{(e,S)}(X_S)a(X_S)\bigr]
 &=\sum_e\pi_eE_e\bigl[Ya(X_S)\bigr]\\
 &=E\bigl[Ya(X_S)\bigr]\\
 &=E\bigl[\bar G^{(S)}(X_S)a(X_S)\bigr].
\end{align*}
It follows that
\[
 \sum_e\pi_eE_e\left[
 \{G^{(e,S)}-\bar G^{(S)}\}a(X_S)\right]=0.
\]
Taking \(a=\bar G^{(S)}-g\) and expanding the square yields
\begin{equation*}
 \sum_e\pi_e\|G^{(e,S)}-g\|_{2,e}^2
 =d(S)+\|\bar G^{(S)}-g\|_{2,\bar P}^2.
\end{equation*}
Moreover, since \(\bar G^{(S)}=E(Y\mid X_S)\), conditional-expectation orthogonality gives
\[
 E\left[
 \{Y-\bar G^{(S)}(X_S)\}
 \{\bar G^{(S)}(X_S)-g(X_S)\}\right]=0.
\]
Therefore,
\begin{align*}
 \frac12\sum_e\pi_eE_e\{Y-g(X_S)\}^2
 &=\frac12E\{Y-\bar G^{(S)}(X_S)\}^2
   +\frac12\|g-\bar G^{(S)}\|_{2,\bar P}^2\\
 &=c_{Y,2}-\frac12\|\bar G^{(S)}\|_{2,\bar P}^2
   +\frac12\|g-\bar G^{(S)}\|_{2,\bar P}^2,
\end{align*}
with \(c_{Y,2}\) as in the proof of Lemma~\ref{lem:sieve-profile-approximation}.
Combining the last two
displays gives
\[
 \Phi_S(g)
 =c_{Y,2}-\frac12\|\bar G^{(S)}\|_{2,\bar P}^2
  +\frac\gamma2d(S)
  +\frac{1+\gamma}{2}\|g-\bar G^{(S)}\|_{2,\bar P}^2.
\]
Because the ideal predictor class is the full space
\(L_2(\bar\mu_{X_S})\), the last term is minimized at
\(g=\bar G^{(S)}\).  Hence
\begin{equation*}
 \mathcal R_\gamma(S)
 =c_{Y,2}-\frac12\|\bar G^{(S)}\|_{2,\bar P}^2
  +\frac\gamma2d(S).
\end{equation*}
Assumption~\ref{c2} implies
\(G^{(e,S^\star)}={g^\star}\) in every environment.  Consequently,
\(\bar G^{(S^\star)}={g^\star}\) and \(d(S^\star)=0\), so
\begin{equation*}
 \mathcal R_\gamma(S)-\mathcal R_\gamma(S^\star)
 =\frac12\left\{\|{g^\star}\|_{2,\bar P}^2
                  -\|\bar G^{(S)}\|_{2,\bar P}^2\right\}
  +\frac\gamma2d(S).
\end{equation*}

\paragraph{Step 2: the two pooled-law orthogonal projections.}
Put \(T=S\cup S^\star\).  Since
\(\sigma(X_S)\subseteq\sigma(X_T)\), the tower property gives
\begin{align*}
 E\{\bar G^{(T)}(X_T)\mid X_S\}
 &=E\bigl[
     E(Y\mid X_T)\mid X_S\bigr]\\
 &=E(Y\mid X_S)
 =\bar G^{(S)}(X_S).
\end{align*}
Therefore,
\[
 E\{\bar G^{(T)}-\bar G^{(S)}\mid X_S\}=0.
\]
Because \(\bar G^{(S)}\) is \(X_S\)-measurable,
\begin{align*}
 \left\langle \bar G^{(T)}-\bar G^{(S)},\bar G^{(S)}\right\rangle_{\bar P}
 &=E\left[
   \bar G^{(S)}
   E\{\bar G^{(T)}-\bar G^{(S)}\mid X_S\}
   \right]\\
 &=0.
\end{align*}
Expanding the squared norm now yields the first Pythagorean identity
\begin{equation*}
 \|\bar G^{(T)}\|_{2,\bar P}^2
 =\|\bar G^{(S)}\|_{2,\bar P}^2
  +\|\bar G^{(T)}-\bar G^{(S)}\|_{2,\bar P}^2.
\end{equation*}

Likewise, \(\sigma(X_{S^\star})\subseteq\sigma(X_T)\), and the tower
property together with Assumption~\ref{c2} gives
\begin{align*}
 E\{\bar G^{(T)}(X_T)\mid X_{S^\star}\}
 &=E(Y\mid X_{S^\star})\\
 &=\bar G^{(S^\star)}(X_{S^\star})
 ={g^\star}(X_{S^\star}).
\end{align*}
Thus
\[
 E\{\bar G^{(T)}-{g^\star}\mid X_{S^\star}\}=0.
\]
Since \({g^\star}\) is \(X_{S^\star}\)-measurable, this implies
\[
 \left\langle \bar G^{(T)}-{g^\star},{g^\star}\right\rangle_{\bar P}=0,
\]
and hence the second Pythagorean identity is
\begin{equation*}
 \|\bar G^{(T)}\|_{2,\bar P}^2
 =\|{g^\star}\|_{2,\bar P}^2
  +\|\bar G^{(T)}-{g^\star}\|_{2,\bar P}^2.
\end{equation*}
Equating the right-hand sides of the preceding two identities gives
\begin{align*}
 \|{g^\star}\|_{2,\bar P}^2-\|\bar G^{(S)}\|_{2,\bar P}^2
 &=\|\bar G^{(T)}-\bar G^{(S)}\|_{2,\bar P}^2
   -\|\bar G^{(T)}-{g^\star}\|_{2,\bar P}^2\\
 &=r(S)-b(S).
\end{align*}
Substitution into the profile difference obtained in Step~1 proves
\eqref{eq:population-decomposition}.

\paragraph{Step 3: separation of clean and nonclean supports.}
First suppose \(S\in\mathfrak C_n^{\rm cl}(m_n)\).  By definition,
\(S^\star\subseteq S\) and
\(G^{(e,S)}(X_S)={g^\star}(X_{S^\star})\) almost surely for every
\(e\).  Hence \(T=S\), \(\bar G^{(S)}={g^\star}\), and
\[
 r(S)=b(S)=d(S)=0.
\]
Equation~\eqref{eq:population-decomposition} therefore gives
\(\mathcal R_\gamma(S)=\mathcal R_\gamma(S^\star)\).

Now let
\(S\in\mathscr S_n(m_n)\setminus\mathfrak C_n^{\rm cl}(m_n)\).
The following three mutually exclusive cases exhaust this complement.

\smallskip
\noindent\emph{Case 1: \(b(S)>0\).}
Since \(r(S)\ge0\), Assumption~\ref{c6} and the definition of
\(\Delta_{\gamma,n}\) imply
\begin{align*}
 \mathcal R_\gamma(S)-\mathcal R_\gamma(S^\star)
 &\ge\frac12\{\gamma d(S)-b(S)\}\\
 &\ge\frac12\Delta_{\gamma,n}.
\end{align*}

\smallskip
\noindent\emph{Case 2: \(b(S)=0\) and \(S^\star\nsubseteq S\).}
The equality \(b(S)=0\) implies
\(\bar G^{(S\cup S^\star)}={g^\star}\) in pooled \(L_2\).  Therefore,
\[
 r(S)=\|{g^\star}-\bar G^{(S)}\|_{2,\bar P}^2.
\]
The function \(\bar G^{(S)}\) is an admissible
\(X_S\)-measurable element of \(L_2(X_S)\).  Assumption~\ref{c5} hence
implies
\[
 r(S)
 \ge\inf_{\varphi\in L_2(X_S)}
      \|\varphi(X_S)-{g^\star}(X_{S^\star})\|_{2,\bar P}^2
 \ge s_{\min,n}.
\]
Using \(b(S)=0\), \(d(S)\ge0\), and
\eqref{eq:population-decomposition}, we obtain
\[
 \mathcal R_\gamma(S)-\mathcal R_\gamma(S^\star)
 \ge\frac12s_{\min,n}.
\]

\smallskip
\noindent\emph{Case 3: \(b(S)=0\), \(S^\star\subseteq S\), and
\(S\) is not clean.}
Here \(T=S\), so
\[
 b(S)=\|\bar G^{(S)}-{g^\star}\|_{2,\bar P}^2=0,
 \qquad r(S)=0.
\]
Thus \(\bar G^{(S)}={g^\star}\) in pooled \(L_2\).  If \(d(S)=0\),
then, because every \(\pi_e>0\) and every summand in \(d(S)\) is
nonnegative,
\[
 \|G^{(e,S)}-\bar G^{(S)}\|_{2,e}^2=0
 \qquad\text{for every }e\in\mathcal E.
\]
Moreover, pooled \(L_2\) equality
\(\bar G^{(S)}={g^\star}\), together with \(\pi_e>0\), implies
this equality under every environment-specific law.  It would therefore follow
that \(G^{(e,S)}=\bar G^{(S)}={g^\star}\) almost surely in every
environment, which, together with \(S^\star\subseteq S\), would make
\(S\) clean.  This
contradicts the present case.  Hence \(d(S)>0\), and the definition of
\(d_{0,n}\) gives \(d(S)\ge d_{0,n}\).  Therefore,
\[
 \mathcal R_\gamma(S)-\mathcal R_\gamma(S^\star)
 =\frac\gamma2d(S)
 \ge\frac\gamma2d_{0,n}.
\]

Combining the three cases with \eqref{eq:identification-margin} proves \eqref{eq:population-separation}.  Finally, for every nonclean support
\(S\in\mathscr S_n(m_n)\),
\begin{align*}
 &\mathcal R_\gamma(S)-\mathcal R_\gamma(S^\star)
   +\lambda_n\{|S|-s^\star\}\\
 &\qquad\ge \kappa_n^{\rm id}+\lambda_n\{|S|-s^\star\}
 \ge \kappa_n^{\rm id}-\lambda_ns^\star,
\end{align*}
because \(|S|\ge0\).  Taking the infimum over all nonclean supports gives
\eqref{eq:primitive-to-penalized-margin}.

\end{proof}

\subsubsection{Proof of Lemma~\ref{lem:uniform-profile}}
\label{app:proof-uniform-profile}
\begin{proof}[\unskip\nopunct]
Fix an environment \(e\in\mathcal E\) and a support
\(S\in\mathscr S_n(m_n)\).  Let
\[
 \mathcal Q_{e,S,n}
 =\{q_{e,S}(\cdot;g,f^{(e)}):
 g\in\mathcal G_{S,n},\ f^{(e)}\in\mathcal F_{e,S,n}\}.
\]
We first control the empirical process for this fixed pair \((e,S)\), then
make the bound simultaneous over the support family and the fixed collection
of environments, and finally transfer it through the profiling operation.

\paragraph{Step 1: pseudo-dimension and covering numbers.}
For \(k=|S|\), the total number of parameters in one predictor and
one adversary is bounded by \(W_n(k)\). The empirical process is
formed separately for each fixed environment \(e\), so the relevant
class is \(\mathcal G_{S,n}\cup\mathcal F_{e,S,n}\); the common bound
\(W_n(k)\) is applied to the predictor and to one adversary at a time.
The piecewise-linear pseudo-dimension theorem of
\citet{BartlettEtAl2019} gives
\[
 \operatorname{Pdim}(\mathcal G_{S,n})
 +\operatorname{Pdim}(\mathcal F_{e,S,n})
 \le C W_n(k)(L_n+2)\log\{eW_n(k)\}
 \le V_n(m_n),
\]
where the last inequality follows from \(k\le m_n\) and the definition of
\(V_n(m_n)\).  Therefore, by the real-valued covering theorem of
\citet{AnthonyBartlett1999}, on every deterministic sample of size \(r\) and
for every \(0<\epsilon<1\),
\begin{equation}
 \log N_\infty\!\left(\epsilon,
 \mathcal G_{S,n}\cup\mathcal F_{e,S,n},r\right)
 \le C V_n(m_n)\log(Cr/\epsilon).
 \label{eq:network-cover-proof}
\end{equation}
The constants in this display are uniform in \(e\) and
\(S\in\mathscr S_n(m_n)\), because all candidate supports use the common
architecture in \eqref{eq:inflated-architecture}.

We next show explicitly how the network covering bound transfers to the FAIR
criterion.  For \(z=(x,y)\), decompose
\[
 q_{e,S}(z;g,f^{(e)})
 =\frac12y^2+\widetilde q_{e,S}(z;g,f^{(e)}),
\]
where
\[
 \widetilde q_{e,S}(z;g,f^{(e)})
 =-yg(x_S)+\frac12g(x_S)^2
 +\gamma\left[yf^{(e)}(x_S)-g(x_S)f^{(e)}(x_S)
 -\frac12f^{(e)}(x_S)^2\right].
\]
The first term is common to all \((g,f^{(e)})\) and will be controlled
separately.  Let \((g,f^{(e)})\) and
\((\widetilde g,\widetilde f^{(e)})\) be two admissible pairs.
Definition~\ref{def:relu-sieves} gives
\(|g|\vee|\widetilde g|\le B_g\) and
\(|f^{(e)}|\vee|\widetilde f^{(e)}|\le B_f=2B_g\).
Hence
\[
 |yg-y\widetilde g|
 \le|y||g-\widetilde g|,
 \qquad
 \frac12|g^2-\widetilde g^2|
 \le B_g|g-\widetilde g|,
\]
while
\begin{align*}
 |gf^{(e)}-\widetilde g\widetilde f^{(e)}|
 &\le |g|\,|f^{(e)}-\widetilde f^{(e)}|
      +|\widetilde f^{(e)}|\,|g-\widetilde g|\\
 &\le B_g|f^{(e)}-\widetilde f^{(e)}|
      +2B_g|g-\widetilde g|,
\end{align*}
and
\[
 \frac12|\{f^{(e)}\}^2-\widetilde \{f^{(e)}\}^2|
 \le2B_g|f^{(e)}-\widetilde f^{(e)}|.
\]
Combining these inequalities yields
\begin{align*}
 &|\widetilde q_{e,S}(z;g,f^{(e)})
   -\widetilde q_{e,S}(z;\widetilde g,\widetilde f^{(e)})|\\
 &\quad\le C(1+\gamma)(1+|y|)
 \left\{|g(x_S)-\widetilde g(x_S)|
       +|f^{(e)}(x_S)-\widetilde f^{(e)}(x_S)|\right\}.
\end{align*}
Thus a uniform cover of the two network classes induces one for
the network-dependent part of the criterion, with Lipschitz modulus
\(C(1+\gamma)(1+|y|)\).

\paragraph{Step 2: a support-common truncation event and envelopes.}
Choose a sufficiently large fixed constant \(C_K\), and set
\[
 K_n=C_K\sqrt{\log(en)},
 \qquad
 \mathcal T_n=
 \left\{\max_{e\in\mathcal E}\max_{1\le i\le n_e}
 |Y_i^{(e)}|\le K_n\right\}.
\]
By Assumption~\ref{c3} and a union bound over the total of \(n\) responses,
there are constants \(C,c>0\) such that, after increasing \(C_K\) if
necessary,
\[
 P(\mathcal T_n^c)\le Cn^{-c-2}.
\]
The event \(\mathcal T_n\) depends only on the responses and is common to all
candidate supports.  Its probability will therefore be paid once, rather
than once for every element of \(\mathscr S_n(m_n)\).

Let
\(Y^{[n]}=\max\{-K_n,\min(Y,K_n)\}\), and let
\(\widetilde q_{e,S}^{[n]}\) be obtained from
\(\widetilde q_{e,S}\) by replacing \(Y\) with \(Y^{[n]}\).  Uniformly over
\(e,S,g,f^{(e)}\),
\[
 |\widetilde q_{e,S}^{[n]}(Z;g,f^{(e)})|
 \le C(1+\gamma)(1+K_n)
 \le C(1+\gamma)\sqrt{\log(en)}.
\]
Before truncation,
\[
 |\widetilde q_{e,S}(Z;g,f^{(e)})|
 \le C(1+\gamma)(1+|Y|).
\]
Since a sub-Gaussian variable has moments of every fixed order, Assumption
\ref{c3} consequently gives the uniform variance bound
\[
 \sup_{e,S,g,f^{(e)}}
 P_e\left[
 \{\widetilde q_{e,S}^{[n]}
   -P_e\widetilde q_{e,S}^{[n]}\}^2
 \right]
 \le C(1+\gamma)^2.
\]
It also gives a uniform deterministic truncation bias:
\begin{align*}
 &\sup_{e,S,g,f^{(e)}}
 \left|P_e\widetilde q_{e,S}
       -P_e\widetilde q_{e,S}^{[n]}\right|\\
 &\quad\le C(1+\gamma)
 E_e\left[(1+|Y|)\mathds 1\{|Y|>K_n\}\right]
 \le C(1+\gamma)n^{-c-3}.
\end{align*}
On \(\mathcal T_n\), the empirical averages of
\(\widetilde q_{e,S}\) and \(\widetilde q_{e,S}^{[n]}\) coincide
simultaneously for every \(e,S,g,f^{(e)}\).
The network parameter spaces are finite-dimensional
and separable. By continuity in the network parameters
and dominated convergence under the envelope bounds above,
the suprema below can be taken over countable dense
parameter subsets and are therefore measurable.

For later use, the common term \(Y^2/2\) can be controlled without network
entropy.  Since \(Y^2\) is uniformly sub-exponential, Bernstein's inequality
implies that, for every \(u\ge1\),
\[
 P\left[
 \frac12| (P_{e,n_e}-P_e)Y^2 |
 >C\left\{\sqrt{\frac{u}{n_e}}+\frac{u}{n_e}\right\}
 \right]
 \le2e^{-u}.
\]

\paragraph{Step 3: fixed-environment and fixed-support concentration.}
On the truncated class, the Lipschitz inequality from Step~1 and
\eqref{eq:network-cover-proof} imply that, on every sample of size \(r\),
\[
 \log N_\infty\!\left(
 \epsilon,
 \{\widetilde q_{e,S}^{[n]}(\cdot;g,f^{(e)}):g,f^{(e)}\},r\right)
 \le C V_n(m_n)
 \log\!\left\{
 \frac{Cr(1+\gamma)(1+K_n)}{\epsilon}
 \right\}.
\]
Because \(B_g\) and the FAIR coefficient \(\gamma\) are fixed, and
\(K_n\le C\sqrt{\log(en)}\), the logarithm on the right is bounded by
\(C\log(Cen/\epsilon)\) after enlarging the numerical constant.

Let \(\xi_1^{\rm rad},\ldots,\xi_{n_e}^{\rm rad}\) be independent Rademacher
variables, independent of the observations.  Symmetrization gives
\begin{align*}
 &E\sup_{g,f^{(e)}}
 \left| (P_{e,n_e}-P_e)
 \widetilde q_{e,S}^{[n]}(\cdot;g,f^{(e)})\right|\\
 &\quad\le
 2E\sup_{g,f^{(e)}}
 \left|\frac1{n_e}\sum_{i=1}^{n_e}
 \xi_i^{\rm rad}\widetilde q_{e,S}^{[n]}
 (Z_i^{(e)};g,f^{(e)})\right|.
\end{align*}
The truncated class contains zero by Definition~\ref{def:relu-sieves}.
Dudley's entropy integral therefore yields, for every lower cutoff
\(\alpha>0\),
\begin{align*}
 &E_{\xi^{\rm rad}}\sup_{g,f^{(e)}}
 \left|\frac1{n_e}\sum_{i=1}^{n_e}
 \xi_i^{\rm rad}\widetilde q_{e,S}^{[n]}
 (Z_i^{(e)};g,f^{(e)})\right|\\
 &\quad\le C\alpha
 +\frac{C}{\sqrt{n_e}}
 \int_{\alpha}^{C(1+\gamma)\sqrt{\log(en)}}
 \left[
 V_n(m_n)\log\!\left\{
 \frac{Cen(1+\gamma)\sqrt{\log(en)}}{\epsilon}
 \right\}
 \right]^{1/2}d\epsilon.
\end{align*}
Take
\[
 \alpha=\frac{C(1+\gamma)\sqrt{\log(en)}}{n_e}.
\]
The integration interval has length at most
\(C(1+\gamma)\sqrt{\log(en)}\), and its logarithmic factor is bounded by
\(C\log(en)\).  Hence
\begin{align*}
 &E\sup_{g,f^{(e)}}
 \left| (P_{e,n_e}-P_e)
 \widetilde q_{e,S}^{[n]}(\cdot;g,f^{(e)})\right|\\
 &\quad\le C(1+\gamma)
 \left\{
 \sqrt{\frac{V_n(m_n)\log^2(en)}{n_e}}
 +\frac{\sqrt{\log(en)}}{n_e}
 \right\}\\
 &\quad\le C(1+\gamma)
 \left\{
 \sqrt{\frac{V_n(m_n)\log^2(en)}{n_e}}
 +\frac{V_n(m_n)\log^2(en)\log(en)}{n_e}
 \right\}.
\end{align*}
The second line displays the direct entropy-integral calculation.  The last
line only enlarges the smaller cutoff term, using the fact that the
pseudo-dimension scale can be taken at least one, so that the expectation and
tail bounds below have a common form.

Let \(Z\) denote the supremum inside the expectation
on the left of the preceding display.
Apply \citet[Theorem~4]{Adamczak2008} to the
centered truncated class, taking \(\alpha=1\),
\(\eta=1/2\), and \(\delta=1\) in that theorem.
For the unnormalized sum, the variance parameter
is at most \(Cn_e(1+\gamma)^2\).
The deterministic envelope bounds the
\(\psi_1\)-norm of its maximum over the sample by
\(C(1+\gamma)\sqrt{\log(en)}\).
After division by \(n_e\), for \(u\ge1\),
with probability at least \(1-Ce^{-u}\),
\[
 Z\le \frac32 EZ+C(1+\gamma)
 \left\{
 \sqrt{\frac{u}{n_e}}
 +\frac{u\sqrt{\log(en)}}{n_e}
 \right\}.
\]
Combining this deviation inequality with the expected-supremum bound, the
Bernstein bound for \(Y^2/2\), the uniform truncation bias, and the single
event \(\mathcal T_n\), gives constants \(C,c>0\) such that, for every
\(u\ge1\),
\begin{align}
 P\Bigg[\sup_{q\in\mathcal Q_{e,S,n}}
 |(P_{e,n_e}-P_e)q|
 &>C(1+\gamma)\left\{
 \sqrt{\frac{V_n(m_n)\log^2(en)+u}{n_e}}
 \right.\nonumber\\[-1mm]
 &\hspace{31mm}\left.
 +\frac{\{V_n(m_n)\log^2(en)+u\}\log(en)}{n_e}
 \right\}\Bigg] \notag\\
 &\le Ce^{-u}+Cn^{-c-2}.
 \label{eq:fixed-support-derived-ep}
\end{align}
The displayed right-hand side is deliberately written in a slightly coarser
common form: \(\sqrt a+\sqrt b\le\sqrt{2(a+b)}\), and both
\(u\sqrt{\log(en)}/n_e\) and the entropy-cutoff remainder are bounded by the
second term in braces.  The polynomial probability term is the probability of
the one support-common event \(\mathcal T_n^c\), not a separate remainder for
each support.

\paragraph{Step 4: uniformization over supports and environments.}
There are
\[
 |\mathscr S_n(m_n)|
 =\sum_{k=0}^{m_n}\binom{p_n}{k}
 =\exp\{\mathcal H_{n,p_n}(m_n)\}
\]
candidate supports.  In the exponential part of
\eqref{eq:fixed-support-derived-ep}, take
\(u=t+\mathcal H_{n,p_n}(m_n)\).  A union bound over all supports and the fixed
number of environments then gives
\[
 C E|\mathscr S_n(m_n)|e^{-u}\le Ce^{-t}.
\]
The event \(\mathcal T_n^c\) is added only once and is therefore not
multiplied by \(|\mathscr S_n(m_n)|\).  Since \(n_e\ge n_{\min}\) and
\[
 V_n(m_n)\log^2(en)+u
 \le D_{n,p_n}+t,
\]
we obtain
\begin{multline*}
 P\Bigg[
 \max_{e\in\mathcal E}
 \sup_{S\in\mathscr S_n(m_n)}
 \sup_{g\in\mathcal G_{S,n},\,f^{(e)}\in\mathcal F_{e,S,n}}
 |(P_{e,n_e}-P_e)q_{e,S}(\cdot;g,f^{(e)})|\\
 {}>C(1+\gamma)\left\{
 \sqrt{\frac{D_{n,p_n}+t}{n_{\min}}}
 +\frac{(D_{n,p_n}+t)\log(en)}{n_{\min}}
 \right\}\Bigg]
 \le Ce^{-t}+Cn^{-c}.
\end{multline*}

For fixed \(S,g,\boldsymbol f\), abbreviate
\(q_e=q_{e,S}(\cdot;g,f^{(e)})\). Then
\begin{align*}
 \widehat Q_{n,S}(g,\boldsymbol f)-Q_S(g,\boldsymbol f)
 &=\sum_e\pi_{e,n}(P_{e,n_e}-P_e)q_e
   +\sum_e(\pi_{e,n}-\pi_e)P_eq_e .
\end{align*}
The absolute value of the first sum is at most
\(\max_e |(P_{e,n_e}-P_e)q_e|\).
By the bounded sieve outputs and Assumption~\ref{c3},
\(\sup_{e,S,g,\boldsymbol f}|P_eq_e|\le C(1+\gamma)\).
Thus Assumption~\ref{c1} bounds the second sum uniformly by
\(o((1+\gamma)n^{-1/2})\), which the first term of the following
bound absorbs after increasing \(C\). Consequently,
with the same probability,
\begin{multline*}
 \sup_{S\in\mathscr S_n(m_n)}
 \sup_{g\in\mathcal G_{S,n}}
 \sup_{\boldsymbol f\in\prod_e\mathcal F_{e,S,n}}
 |\widehat Q_{n,S}(g,\boldsymbol f)-Q_S(g,\boldsymbol f)|
 \le C(1+\gamma)\left\{
 \sqrt{\frac{D_{n,p_n}+t}{n_{\min}}}
 +\frac{(D_{n,p_n}+t)\log(en)}{n_{\min}}
 \right\}.
\end{multline*}

\paragraph{Step 5: contraction under profiling and addition of the sieve
error.}
For a fixed support \(S\), write
\[
 \Delta_{n,S}
 =\sup_{g\in\mathcal G_{S,n}}
  \sup_{\boldsymbol f\in\prod_e\mathcal F_{e,S,n}}
  |\widehat Q_{n,S}(g,\boldsymbol f)-Q_S(g,\boldsymbol f)|.
\]
For every admissible predictor \(g\),
\[
 \sup_{\boldsymbol f}\widehat Q_{n,S}(g,\boldsymbol f)
 \le
 \sup_{\boldsymbol f}Q_S(g,\boldsymbol f)+\Delta_{n,S}.
\]
Taking the infimum over \(g\) gives
\[
 \widehat{\mathcal R}_{\gamma,n}^{\rm sv}(S)
 \le\mathcal R_{\gamma,n}^{\rm sv}(S)+\Delta_{n,S}.
\]
Interchanging \(\widehat Q_{n,S}\) and \(Q_S\) gives
\[
 \mathcal R_{\gamma,n}^{\rm sv}(S)
 \le\widehat{\mathcal R}_{\gamma,n}^{\rm sv}(S)+\Delta_{n,S}.
\]
Therefore
\[
 |\widehat{\mathcal R}_{\gamma,n}^{\rm sv}(S)
  -\mathcal R_{\gamma,n}^{\rm sv}(S)|
 \le\Delta_{n,S}.
\]
Taking the supremum over \(S\) transfers the unprofiled bound in Step~4 to
the two ReLU-sieve profiles.

Finally, for every \(S\in\mathscr S_n(m_n)\),
\begin{align*}
 |\widehat{\mathcal R}_{\gamma,n}^{\rm sv}(S)
  -\mathcal R_\gamma(S)|
 &\le
 |\widehat{\mathcal R}_{\gamma,n}^{\rm sv}(S)
  -\mathcal R_{\gamma,n}^{\rm sv}(S)|\\
 &\quad+
 |\mathcal R_{\gamma,n}^{\rm sv}(S)
  -\mathcal R_\gamma(S)|.
\end{align*}
Lemma~\ref{lem:sieve-profile-approximation} bounds the second term uniformly
by \(C_{\rm app}(1+\gamma)a_{{\rm NN},n}^2\).  Combining that deterministic
bound with the profiled empirical bound proves
\eqref{eq:uniform-profile-probability}.

To obtain the high-probability comparison at the deterministic scale
\(\delta_{n,p_n}\), take \(t=\log n\) in the preceding tail inequality.
Since \(D_{n,p_n}\ge\log n\),
\[
 \sqrt{\frac{D_{n,p_n}+\log n}{n_{\min}}}
 \le\sqrt{2}\sqrt{\frac{D_{n,p_n}}{n_{\min}}},
 \qquad
 \frac{(D_{n,p_n}+\log n)\log(en)}{n_{\min}}
 \le\frac{2D_{n,p_n}\log(en)}{n_{\min}}.
\]
The choice \(C_{\rm ep}\ge2C\) therefore gives
\[
 P\left\{
 \sup_{S\in\mathscr S_n(m_n)}
 \left|\widehat{\mathcal R}_{\gamma,n}^{\rm sv}(S)
       -\mathcal R_\gamma(S)\right|
 >\delta_{n,p_n}
 \right\}
 \le\frac{C}{n}+Cn^{-c}\longrightarrow0.
\]
In particular,
\[
 \sup_{S\in\mathscr S_n(m_n)}
 \left|\widehat{\mathcal R}_{\gamma,n}^{\rm sv}(S)
       -\mathcal R_\gamma(S)\right|
 =O_p(\delta_{n,p_n}).
\]
The high-probability bound also justifies the event
\(\mathcal B_n\) used in the proofs of
Theorem~\ref{thm:stable-screening} and
Corollary~\ref{thm:local-screen}.

\end{proof}

\subsubsection{Proof of Theorem~\ref{thm:stable-screening}}
\label{app:proof-exact-recovery}
\begin{proof}[\unskip\nopunct]
Use the events \(\mathcal A_n\) and \(\mathcal B_n\) from
Appendix~\ref{app:profile-notation} and \eqref{eq:uniform-comparison-event}.
By Lemmas~\ref{lem:penalty-localization}
and~\ref{lem:uniform-profile},
\[
 P(\mathcal A_n\cap\mathcal B_n)\longrightarrow 1.
\]
We work throughout on the event
\(\mathcal A_n\cap\mathcal B_n\).
By Lemma~\ref{lem:penalty-localization},
\[
 \widehat S^{\rm H}\in\mathscr S_n(m_n).
\]
Moreover, since \(s^\star=|S^\star|<\infty\) whereas
\(m_n\to\infty\), we also have
\[
 S^\star\in\mathscr S_n(m_n)
\]
for all sufficiently large \(n\).  Consequently, the uniform
comparison defining \(\mathcal B_n\) applies simultaneously to
\(\widehat S^{\rm H}\) and \(S^\star\).

Recall that \(\widehat S^{\rm H}\) is an exact global minimizer of
the cardinality-regularized empirical sieve criterion.  Since
\(S^\star\) is an admissible competitor, its empirical optimality
implies
\begin{equation}
 \widehat{\mathcal R}_{\gamma,n}^{\rm sv}
 (\widehat S^{\rm H})
 +
 \lambda_n|\widehat S^{\rm H}|
 \le
 \widehat{\mathcal R}_{\gamma,n}^{\rm sv}(S^\star)
 +
 \lambda_n s^\star.
 \label{eq:empirical-optimality-exact-support}
\end{equation}
On the event \(\mathcal B_n\), we further have
\begin{align}
 \mathcal R_\gamma(\widehat S^{\rm H})
 -
 \widehat{\mathcal R}_{\gamma,n}^{\rm sv}
 (\widehat S^{\rm H})
 &\le
 \delta_{n,p_n},
 \label{eq:uniform-at-Shat}
 \\
 \widehat{\mathcal R}_{\gamma,n}^{\rm sv}(S^\star)
 -
 \mathcal R_\gamma(S^\star)
 &\le
 \delta_{n,p_n}.
 \label{eq:uniform-at-Sstar}
\end{align}
Now add and subtract the two empirical profile values.  We obtain
\begin{align*}
 &\mathcal R_\gamma(\widehat S^{\rm H})
 -
 \mathcal R_\gamma(S^\star)
 +
 \lambda_n\bigl\{|\widehat S^{\rm H}|-s^\star\bigr\}
 \\
 &=
 \underbrace{
 \mathcal R_\gamma(\widehat S^{\rm H})
 -
 \widehat{\mathcal R}_{\gamma,n}^{\rm sv}
 (\widehat S^{\rm H})
 }_{\text{at most }\delta_{n,p_n}
 \text{ by }\eqref{eq:uniform-at-Shat}}
 \\
 &\quad+
 \underbrace{
 \left[
 \widehat{\mathcal R}_{\gamma,n}^{\rm sv}
 (\widehat S^{\rm H})
 +
 \lambda_n|\widehat S^{\rm H}|
 -
 \widehat{\mathcal R}_{\gamma,n}^{\rm sv}(S^\star)
 -
 \lambda_n s^\star
 \right]
 }_{\text{at most }0
 \text{ by }\eqref{eq:empirical-optimality-exact-support}}
 \\
 &\quad+
 \underbrace{
 \widehat{\mathcal R}_{\gamma,n}^{\rm sv}(S^\star)
 -
 \mathcal R_\gamma(S^\star)
 }_{\text{at most }\delta_{n,p_n}
 \text{ by }\eqref{eq:uniform-at-Sstar}}.
\end{align*}
It follows that
\begin{align}
 &\mathcal R_\gamma(\widehat S^{\rm H})
 -
 \mathcal R_\gamma(S^\star)
 +
 \lambda_n\bigl\{|\widehat S^{\rm H}|-s^\star\bigr\}
 \le
 2\delta_{n,p_n}
 =
 \rho_{n,p_n}.
 \label{eq:proof-basic-comparison}
\end{align}
Thus, the right-hand side consists of one approximation error at
the selected support and one approximation error at the true
support; the cardinality penalty itself introduces no additional
empirical-process error.  We now exclude the three possible forms
of support error separately.

\paragraph{Step 1: no true variable can be omitted.}
Suppose, to the contrary, that
\(S^\star\nsubseteq\widehat S^{\rm H}\).  There are two cases.
If \(b(\widehat S^{\rm H})>0\), the population identity
\eqref{eq:population-decomposition} and the definition of
\(\Delta_{\gamma,n}\) imply
\[
 \mathcal R_\gamma(\widehat S^{\rm H})
 -\mathcal R_\gamma(S^\star)
 \ge\frac12\Delta_{\gamma,n}
 \ge\kappa_n^{\rm miss}.
\]
If \(b(\widehat S^{\rm H})=0\), then
\(\bar G^{(\widehat S^{\rm H}\cup S^\star)}={g^\star}\) in pooled
\(L_2\).  Assumption~\ref{c5} therefore gives
\[
 r(\widehat S^{\rm H})
 =\|{g^\star}-\bar G^{(\widehat S^{\rm H})}\|_{2,\bar P}^2
 \ge s_{\min,n},
\]
and the population identity \eqref{eq:population-decomposition} gives
\[
 \mathcal R_\gamma(\widehat S^{\rm H})
 -\mathcal R_\gamma(S^\star)
 \ge\frac12s_{\min,n}
 \ge\kappa_n^{\rm miss}.
\]
Thus the unpenalized population loss is at least
\(\kappa_n^{\rm miss}\) in either case.  Since
\(|\widehat S^{\rm H}|-s^\star\ge-s^\star\), the left side of
\eqref{eq:proof-basic-comparison} is at least
\[
 \kappa_n^{\rm miss}-\lambda_ns^\star
 >\rho_{n,p_n},
\]
where the strict inequality is the upper-signal condition in the theorem.
This contradicts \eqref{eq:proof-basic-comparison}.  Hence
\[
 S^\star\subseteq\widehat S^{\rm H}.
\]

\paragraph{Step 2: no non-invariant or endogenous augmentation can remain.}
Given Step~1, suppose that \(\widehat S^{\rm H}\) does not preserve the
target conditional mean, so that
\[
 G^{(e,\widehat S^{\rm H})}(X_{\widehat S^{\rm H}})
 \ne {g^\star}(X_{S^\star})
 \quad\text{with positive probability for some }e.
\]
If \(b(\widehat S^{\rm H})>0\), then, as above,
\[
 \mathcal R_\gamma(\widehat S^{\rm H})
 -\mathcal R_\gamma(S^\star)
 \ge\frac12\Delta_{\gamma,n}
 \ge\kappa_n^{\rm unst}.
\]
If \(b(\widehat S^{\rm H})=0\), Step~1 gives
\(\widehat S^{\rm H}\cup S^\star=\widehat S^{\rm H}\), and hence
\(\bar G^{(\widehat S^{\rm H})}={g^\star}\).  The displayed failure of
invariance then forces \(d(\widehat S^{\rm H})>0\); otherwise every
environment-specific conditional mean would equal its pooled mean and hence
would equal \({g^\star}\).  By the definition of \(d_{0,n}\),
\(d(\widehat S^{\rm H})\ge d_{0,n}\), while
\(r(\widehat S^{\rm H})=b(\widehat S^{\rm H})=0\).  Therefore
\[
 \mathcal R_\gamma(\widehat S^{\rm H})
 -\mathcal R_\gamma(S^\star)
 =\frac\gamma2d(\widehat S^{\rm H})
 \ge\frac\gamma2d_{0,n}
 \ge\kappa_n^{\rm unst}.
\]
In both cases the cardinality difference is nonnegative, because
\(S^\star\subseteq\widehat S^{\rm H}\).  Hence the left side of
\eqref{eq:proof-basic-comparison} is at least
\(\kappa_n^{\rm unst}>\rho_{n,p_n}\), another contradiction.  It follows
that
\[
 G^{(e,\widehat S^{\rm H})}(X_{\widehat S^{\rm H}})
 ={g^\star}(X_{S^\star})
 \quad\text{a.s. for every }e.
\]
Together with Step~1, this implies
\(\bar G^{(\widehat S^{\rm H})}={g^\star}\) and
\(r(\widehat S^{\rm H})=b(\widehat S^{\rm H})
=d(\widehat S^{\rm H})=0\).  Proposition~\ref{prop:population-decomposition}
therefore yields
\[
 \mathcal R_\gamma(\widehat S^{\rm H})
 =\mathcal R_\gamma(S^\star).
\]

\paragraph{Step 3: the cardinality penalty removes every clean
redundant variable.}
Let
\(k_n=|\widehat S^{\rm H}|-s^\star\).  By Step~1, \(k_n\) is a
nonnegative integer.  Using the population-profile equality from Step~2 in
\eqref{eq:proof-basic-comparison} gives
\[
 \lambda_n k_n\le\rho_{n,p_n}.
\]
If \(k_n\ge1\), then
\(\lambda_n k_n\ge\lambda_n>\rho_{n,p_n}\), contradicting the preceding
inequality.  Thus \(k_n=0\).  Since
\(S^\star\subseteq\widehat S^{\rm H}\) and the two supports have the same
cardinality, \(\widehat S^{\rm H}=S^\star\) on
\(\mathcal A_n\cap\mathcal B_n\) for all sufficiently large \(n\).
Taking probabilities proves both conclusions in
\eqref{eq:exact-support-recovery}.

\end{proof}

\subsection{Transfer and fixed-support inference}\label{app:proofs-fixed}
\subsubsection{Proof of Proposition~\ref{prop:oracle-transfer}}
\label{app:proof-oracle-transfer}
\begin{proof}[\unskip\nopunct]
Use the support-recovery event \(\Omega_n^{\rm H}\) from Appendix~\ref{app:fixed-support-results}.
On this event, the same observations and support are passed to the same
fitting, preprocessing, tuning, and exceptional-sample rules. Hence
\[
 \mathsf Z_n(\widehat S^{\rm H})=\mathsf Z_n(S^\star)
 \qquad\text{on }\Omega_n^{\rm H}.
\]
For any Borel set \(B\subseteq\mathbb R\), the two membership
indicators are therefore identical on \(\Omega_n^{\rm H}\); their
absolute difference is at most one on its complement. Pointwise,
\[
 \left|\mathds 1\{\mathsf Z_n(\widehat S^{\rm H})\in B\}
       -\mathds 1\{\mathsf Z_n(S^\star)\in B\}\right|
 \le\mathds 1\{(\Omega_n^{\rm H})^c\}.
\]
Taking expectations and using \(|EX|\le E|X|\) gives
\begin{align*}
 &\left|P\{\mathsf Z_n(\widehat S^{\rm H})\in B\}
        -P\{\mathsf Z_n(S^\star)\in B\}\right|\\
 &\quad\le E\left|\mathds 1\{\mathsf Z_n(\widehat S^{\rm H})\in B\}
                    -\mathds 1\{\mathsf Z_n(S^\star)\in B\}\right|\\
 &\quad\le P\{(\Omega_n^{\rm H})^c\}
 =P(\widehat S^{\rm H}\ne S^\star)\longrightarrow0.
\end{align*}
This proves \eqref{eq:oracle-transfer-bound}.

For deterministic \(a_n,b_n\), define
\[
 Z_n^{\rm H}=a_n\{\mathsf Z_n(\widehat S^{\rm H})-b_n\},\qquad
 Z_n^\star=a_n\{\mathsf Z_n(S^\star)-b_n\}.
\]
The transformed statistics still coincide on \(\Omega_n^{\rm H}\).
Thus, for every \(\epsilon>0\),
\[
 P\{|Z_n^{\rm H}-Z_n^\star|>\epsilon\}
 \le P\{(\Omega_n^{\rm H})^c\}\to0.
\]
Slutsky's theorem transfers a distributional limit of \(Z_n^\star\);
the triangle inequality transfers a probability limit. Even if
\(|a_n|\to\infty\), no factor \(a_n\) multiplies the error
probability, because the transformed difference is exactly zero when
the support is correct.

The same argument also transfers stochastic remainder orders, which are
used in Appendices~\ref{app:fixed-support-results} and~\ref{app:local-notation}.
If two nonnegative error quantities \(R_n^{\rm H},R_n^\star\) agree
on \(\Omega_n^{\rm H}\), then for any deterministic \(r_n>0\)
and any \(K>0\),
\[
 P\{R_n^{\rm H}>Kr_n\}
 \le P\{(\Omega_n^{\rm H})^c\}+P\{R_n^\star>Kr_n\}.
\]
This transfers both \(O_p(r_n)\) and \(o_p(r_n)\) bounds. For
vectors or matrices, apply the comparison to the norm of the completed
remainder as specified in Appendix~\ref{app:fixed-support-results}.
All probability comparisons are unconditional; neither sample splitting
nor independence between support selection and subsequent fitting is used.
\end{proof}

\subsubsection{Proof of Corollary~\ref{thm:exact-statistic-transfer}}
\label{app:proof-exact-statistic-transfer}

\begin{proof}[\unskip\nopunct]
Use the support-recovery event \(\Omega_n^{\rm H}\) from Appendix~\ref{app:fixed-support-results}.
Theorem~\ref{thm:stable-screening} gives
\(P\{(\Omega_n^{\rm H})^c\}\to0\).

Apply the recovery-event argument in the proof of
Proposition~\ref{prop:oracle-transfer} with \(\mathsf Z_n(S)=T_n(S)\).
Under the common fitting, preprocessing, tuning,
branch-selection, and exceptional-sample conventions used in
Proposition~\ref{prop:oracle-transfer}, the two statistics coincide on
\(\Omega_n^{\rm H}\). Hence
\[
 P\!\left\{
 T_n(\widehat S^{\rm H})\ne T_n(S^\star)
 \right\}
 \le
 P\{(\Omega_n^{\rm H})^c\}
 \longrightarrow0,
\]
which proves \eqref{eq:exact-statistic-transfer}.
\end{proof}

\subsubsection{Proof of Lemma~\ref{lem:theta-expansion}}
\label{app:proof-ls-fit}
\begin{proof}[\unskip\nopunct]
We first work at the deterministic support \(S^\star\).  The
population fit \(\theta_{S^\star}\) is evaluated under
\(\bar P\), as in Section~\ref{sec:complete-residual-test}.
We use the maintained model \eqref{eq:stable_model}
(Assumption~\ref{c2}) for the null calculation. We first establish
consistency under both the null and a fixed alternative.
The following is the support-indexed least-squares argument used in
\citet{lizhu}.

Compactness of \(\Theta_{S^\star}\), bounded regression derivatives,
and the maintained moment bounds give a uniform law of large numbers for
\[
 \theta\longmapsto\frac1n\sum_j
 \{Y_j-m_{S^\star}(X_{j,S^\star},\theta)\}^2.
\]
The within-environment uniform laws and \(\pi_{e,n}\to\pi_e\)
give uniform convergence to the pooled population risk.
The unique-minimizer condition therefore implies
\[
 \widehat\theta_{S^\star}-\theta_{S^\star}=o_p(1).
\]

This consistency argument requires neither an interior minimizer
nor a nonsingular Hessian. For the expansion, the interiority
assumed in the lemma and consistency imply that the sample minimizer
is interior with probability tending to one.

Under \(H_0\), \eqref{eq:null-conditional-moment} implies
that the excess population risk at \(\theta\) relative to \(\theta_0\) is
\[
 E\!\left[\{m_{S^\star}(X_{S^\star},\theta)
           -m_{S^\star}(X_{S^\star},\theta_0)\}^2\right].
\]
By uniqueness in Assumption~\ref{c8}, \(\theta_{S^\star}=\theta_0\).
Thus \(R_{S^\star}=\varepsilon\) and
\(E_e(R_{S^\star}\mid X_{S^\star})=0\) in every environment.
Write
\[
 \widehat J_{n,S^\star}(\theta)
 =\frac1n\sum_j\left[
 \dot m_{S^\star}(X_{j,S^\star},\theta)
 \dot m_{S^\star}(X_{j,S^\star},\theta)^\top
 -\{Y_j-m_{S^\star}(X_{j,S^\star},\theta)\}
  \ddot m_{S^\star}(X_{j,S^\star},\theta)
 \right],
\]
where \(\widehat J_{n,S^\star}\) is half the sample risk Hessian.
On the event that the sample minimizer is interior and the integrated
matrix below is nonsingular, the score equation and Taylor's formula give
\[
\begin{split}
 \widehat\theta_{S^\star}-\theta_{S^\star}
 ={}&\left[
 \int_0^1\widehat J_{n,S^\star}\!\bigl(
 \theta_{S^\star}+t(\widehat\theta_{S^\star}
                            -\theta_{S^\star})\bigr)\,dt
 \right]^{-1}\\
 &\hspace{5mm}\cdot\frac1n\sum_j
 \dot m_{S^\star}(X_{j,S^\star},\theta_{S^\star})
 R_{j,S^\star}.
\end{split}
\]
Consistency and the uniform law of large numbers for the
Hessian, whose entries have an integrable envelope \(C(1+|Y|)\),
give \(\Gamma_{S^\star}+o_p(1)\) for the matrix in brackets.
The expected residual--Hessian term vanishes by conditional mean zero.
By Assumption~\ref{c9}, the integrated matrix is therefore
nonsingular with probability tending to one. Under \(H_0\) conditional mean zero centers the score in
each environment, so its empirical average has mean zero for
every allocation. Moreover,
\[
 E\left\|\frac1n\sum_j
 \dot m_{S^\star}(X_{j,S^\star},\theta_{S^\star})
 R_{j,S^\star}\right\|^2\le C/n.
\]
Consequently,
\[
 \widehat\theta_{S^\star}-\theta_{S^\star}
 =\Gamma_{S^\star}^{-1}\frac1n\sum_j
 \dot m_{S^\star}(X_{j,S^\star},\theta_{S^\star})
 R_{j,S^\star}+o_p(n^{-1/2}),
\]
which is \eqref{eq:fixed-support-parameter-expansion}.

Under a fixed alternative, interiority of
the population minimizer implies
\[
 E\{\dot m_{S^\star}(X_{S^\star},\theta_{S^\star})
 R_{S^\star}\}=0.
\]
Let \(U_n^{\rm LS}\) denote the empirical score average on the right
of \eqref{eq:fixed-support-parameter-expansion} before multiplication
by the inverse matrix. By Assumption~\ref{c1},
\[
 E(U_n^{\rm LS})=\sum_e(\pi_{e,n}-\pi_e)
 E_e\{\dot m_{S^\star}(X_{S^\star},\theta_{S^\star})
 R_{S^\star}\}=o(n^{-1/2}).
\]
Independence and the moment bounds give
\(U_n^{\rm LS}-E(U_n^{\rm LS})=O_p(n^{-1/2})\), hence \(U_n^{\rm LS}=O_p(n^{-1/2})\).
The residual--Hessian term need not vanish under
the alternative. The same uniform convergence
argument therefore gives
\[
 J_{S^\star}
 =E\{\dot m\dot m^\top\}
 -E\{\ddot m\,R_{S^\star}\}
\]
as the population counterpart of the integrated
sample Hessian divided by two.
Provided \(J_{S^\star}\) is nonsingular,
the integrated matrix is again invertible with probability
tending to one, and the same Taylor expansion yields
\[
 \widehat\theta_{S^\star}-\theta_{S^\star}
 =J_{S^\star}^{-1}\frac1n\sum_{j=1}^n
 \dot m_{S^\star}(X_{j,S^\star},\theta_{S^\star})
 R_{j,S^\star}+o_p(n^{-1/2}),
\]
and consequently
\(\widehat\theta_{S^\star}-\theta_{S^\star}
=O_p(n^{-1/2})\).

On \(\{\widehat S^{\rm H}=S^\star\}\), the selected- and
known-support fits use the same observations, parameterization, and
measurable minimizer convention.
Under the recovery conditions for the law in question,
\(P((\Omega_n^{\rm H})^c)\to0\). With the zero extension of
Appendix~C.1, the probability that the norm of the scaled remainder
on the selected support exceeds any \(\epsilon>0\) is bounded by the
corresponding probability at \(S^\star\) plus \(P((\Omega_n^{\rm H})^c)\).
This proves the selected-support expansion.
\end{proof}

\subsubsection{Proof of Lemma~\ref{lem:residual-replacement}}
\label{app:proof-residual-replacement}
\begin{proof}[\unskip\nopunct]
We first establish the comparisons at \(S^\star\).  These are the
fitting-adjustment steps used in the known-support hybrid statistic of
\citet{lizhu}.
Under \(H_0\), by Lemma~\ref{lem:theta-expansion}, the fixed-support expansion
holds under the hypotheses of part~(i).

The parameter expansion and bounded regression Hessian give, uniformly
in \(j\),
\[
 \widehat R_{j,S^\star}
 =R_{j,S^\star}
 -\dot m_{S^\star}(X_{j,S^\star},\theta_{S^\star})^\top
  (\widehat\theta_{S^\star}-\theta_{S^\star})
 +O_p(n^{-1}).
\]
Since the gradient and \(w\) are bounded, independence gives
a centered fluctuation of order \(O_p(n^{-1/2})\) for the following
average. Its allocation bias is \(o(n^{-1/2})\) by
Assumption~\ref{c1}. Hence
\[
 \frac1n\sum_j
 \dot m_{S^\star}(X_{j,S^\star},\theta_{S^\star})w(X_{j,S^\star})
 =b_{S^\star}+O_p(n^{-1/2}).
\]
Multiplying the error by the parameter estimation error
gives \(O_p(n^{-1})\). Substitution into the weighted residual average yields
\[
\begin{aligned}
 \widehat V_0(S^\star)
 &=\frac1n\sum_j R_{j,S^\star} w(X_{j,S^\star})
   -b_{S^\star}^\top
    (\widehat\theta_{S^\star}-\theta_{S^\star})
   +O_p(n^{-1})\\
 &=\frac1n\sum_j R_{j,S^\star}
   \psi_{S^\star}(X_{j,S^\star})+o_p(n^{-1/2}).
\end{aligned}
\]
Thus the parameter-fitting correction is retained explicitly.

For studentization under either law, we use only the
consistency step in the proof of Lemma~\ref{lem:theta-expansion}.
It follows from Assumptions~\ref{c1}, \ref{c3}, \ref{c4}, and~\ref{c8},
even if the fixed-alternative minimizer is on the boundary.
The within-environment uniform laws,
\(\pi_{e,n}\to\pi_e\), and consistency of the fit give
\[
 \widehat\Gamma_{S^\star}-\Gamma_{S^\star}=o_p(1),
 \qquad
 \widehat b_{S^\star}-b_{S^\star}=o_p(1).
\]
By Assumption~\ref{c9}, \(\widehat\Gamma_{S^\star}\) is
nonsingular with probability tending to one. We set any otherwise
undefined auxiliary statistic or ratio to zero on exceptional samples.
Uniform continuity on the compact domain and continuity of inversion
at \(\Gamma_{S^\star}\) yield
\[
 \max_j|\widehat R_{j,S^\star}-R_{j,S^\star}|
 +\max_j|\widehat\psi_{j,S^\star}
         -\psi_{S^\star}(X_{j,S^\star})|=o_p(1).
\]
Since \(\psi_{S^\star}\) is bounded and
\(n^{-1}\sum_j R_{j,S^\star}^2=O_p(1)\), Cauchy--Schwarz gives
\[
 \widehat\sigma_0^2(S^\star)
 -\frac1n\sum_j(R_{j,S^\star})^2
                  \psi_{S^\star}(X_{j,S^\star})^2=o_p(1).
\]
The average on the right differs from its expectation by \(o_p(1)\)
by independence and the moment bounds. Its expectation is
\[
 \sum_e\pi_{e,n} E_e\bigl[(R_{S^\star})^2
 \psi_{S^\star}(X_{S^\star})^2\bigr]
 =\sigma_0^2(S^\star)+o(n^{-1/2})
\]
by Assumption~\ref{c1}. Therefore
\[
 \widehat\sigma_0^2(S^\star)-\sigma_0^2(S^\star)=o_p(1).
\]

For the kernel comparison under a fixed alternative, let
\(K_{n,S^\star}(x)=h_{n,s^\star}^{-s^\star}
K_{s^\star}(x/h_{n,s^\star})\).  Since
\(\max_j|\widehat R_{j,S^\star}-R_{j,S^\star}|=o_p(1)\),
the product difference in the kernel statistic is bounded by this
maximum times
\(|R_{j,S^\star}|+|R_{k,S^\star}|\), plus its square.
For \(j\ne k\), let \(f\) denote the environment of
observation \(k\). By independence, the density bound in
Appendix~\ref{app:oracle-conditions}, and Assumption~\ref{c10},
\[
 E\!\left[
 |K_{n,S^\star}(X_{j,S^\star}-X_{k,S^\star})|
 \,\middle|\, X_{j,S^\star},Y_j\right]
 \le \|p_f\|_\infty\|K_{s^\star}\|_1\le C.
\]
Multiplying by \(1+|R_{j,S^\star}|\), taking expectations,
and interchanging \(j\) and \(k\) for the other residual gives,
uniformly over environment pairs,
\[
 E\left[
 |K_{n,S^\star}(X_{j,S^\star}-X_{k,S^\star})|
 (1+|R_{j,S^\star}|+|R_{k,S^\star}|)
 \right]\le C.
\]
Here \(\sup_j E|R_{j,S^\star}|<\infty\) by
Assumptions~\ref{c3}, \ref{c4}, and~\ref{c8}.
By Markov's inequality, the corresponding nonnegative pair average
is \(O_p(1)\). The product bound above now gives
\[
 \widehat V_1(S^\star)-\widetilde V_1(S^\star)=o_p(1).
\]

This proves part~(i). All fitted quantities coincide with their known-support versions on
\(\{\widehat S^{\rm H}=S^\star\}\).
For each comparison, the probability that the absolute
scaled error exceeds \(\epsilon>0\) is at most the corresponding
fixed-support probability plus \(P((\Omega_n^{\rm H})^c)=o(1)\),
proving part~(ii).
\end{proof}

\subsubsection{Proof of Lemma~\ref{lem:null-clt}}
\label{app:proof-null-clt}
\begin{proof}[\unskip\nopunct]
Under \(H_0\), the maintained model in Assumption~\ref{c2}
and the identification argument based on \eqref{eq:null-conditional-moment}
in the proof of Lemma~\ref{lem:theta-expansion} give
\(\theta_{S^\star}=\theta_0\) and \(R_{j,S^\star}=\varepsilon_j\).
Lemma~\ref{lem:residual-replacement}(i) gives
\[
\widehat V_0(S^\star)
=\frac1n\sum_{j=1}^n
\varepsilon_j\psi_{S^\star}(X_{j,S^\star})
+o_p(n^{-1/2}).
\]
Let \(\xi_j=\varepsilon_j\psi_{S^\star}(X_{j,S^\star})\).
In each environment \(E_e(\xi_j\mid X_{j,S^\star})=0\).
The variables are independent across environments and i.i.d.\ within
each environment. Under \(H_0\), \(g^\star(X_{S^\star})\) is bounded
almost surely by Assumptions~\ref{c4} and~\ref{c8}.
These assumptions, Assumption~\ref{c9}, and boundedness of \(w\)
also give bounded \(\psi_{S^\star}\). By Assumption~\ref{c3},
\(Y\) is sub-Gaussian.
Hence, for observation \(i\) in environment \(e\),
\(\xi_{e,i}\) is sub-Gaussian with variance
\[
\sigma_e^2=E_e\{\varepsilon^2\psi_{S^\star}(X_{S^\star})^2\}.
\]
By Assumption~\ref{c1},
\[
 \sigma_{0,n}^2(S^\star)=\sum_e\pi_{e,n}\sigma_e^2
 \longrightarrow\sum_e\pi_e\sigma_e^2
 =\sigma_0^2(S^\star)\in(0,\infty),
\]
where positivity follows from Assumption~\ref{c9}.
This proves \eqref{eq:null-variance-two-sided}.
Writing
\[
\frac1{\sqrt n}\sum_{j=1}^n\xi_j
=\sum_{e\in\mathcal E}\sqrt{\pi_{e,n}}\,
\frac1{\sqrt{n_e}}\sum_{i=1}^{n_e}\xi_{e,i},
\]
we apply the i.i.d.\ central limit theorem in each
environment with \(\sigma_e^2>0\), since \(n_e\to\infty\).
If \(\sigma_e^2=0\), its centered summands vanish almost surely.
Independence gives joint convergence. Combining this with
\(\pi_{e,n}\to\pi_e\) gives
\[
\frac1{\sqrt n}\sum_{j=1}^n\xi_j
\Rightarrow N\!\left(0,\sum_e\pi_e\sigma_e^2\right)
=N\{0,\sigma_0^2(S^\star)\},
\]
which, together with the expansion above, proves
\eqref{eq:null-clt-true-support}.
By \eqref{eq:null-variance-two-sided} and Slutsky's theorem,
\(\sqrt n\,\widehat V_0(S^\star)/\sigma_{0,n}(S^\star)\Rightarrow N(0,1)\).
The continuity of \(\Phi\) makes convergence of the distribution
functions uniform in \(t\).

For \eqref{eq:null-chi-true-support},
Lemma~\ref{lem:residual-replacement}(i) gives
\(\widehat\sigma_0^2(S^\star)\to_p\sigma_0^2(S^\star)\).
Since
\(\sigma_{0,n}^2(S^\star)\to\sigma_0^2(S^\star)>0\) as well,
the
studentization ratio satisfies
\(\widehat\sigma_0^2(S^\star)/\sigma_{0,n}^2(S^\star)\to_p1\). The continuous mapping theorem and Slutsky's theorem yield
\[
\frac{n\widehat V_0(S^\star)^2}{\widehat\sigma_0^2(S^\star)}
=\left(\frac{\sqrt n\,\widehat V_0(S^\star)}{\widehat\sigma_0(S^\star)}\right)^2
\Rightarrow\chi_1^2.
\]
The denominator is positive with probability tending to
one, so the convention on exceptional samples leaves this limit unchanged.
\end{proof}

\subsubsection{Proof of Theorem~\ref{thm:M-rate}}
\label{app:proof-target-matrix}
\begin{proof}[\unskip\nopunct]
We first work at \(S^\star\). We use the two residual
moments in \eqref{eq:M-population-support} and \eqref{eq:Mhat},
following the fixed-support argument of \citet[Theorem~1]{lizhu}.

Under \(H_0\), Lemma~\ref{lem:theta-expansion} gives the
\(O_p(n^{-1/2})\) parameter rate. Under a fixed alternative,
we use only the consistency established at the start of its proof.
By Assumptions~\ref{c4} and~\ref{c8}, the parameter gradient is
uniformly bounded. Hence
\[
 \max_{1\le j\le n}
 |\widehat R_{j,S^\star}-R_{j,S^\star}|
 \le C\|\widehat\theta_{S^\star}-\theta_{S^\star}\|
 =
 \begin{cases}
 O_p(n^{-1/2}) & \text{under }H_0,\\
 o_p(1) & \text{under a fixed alternative}.
 \end{cases}
\]

Since \(E(X_{S^\star})=0\) under the pooled law,
Assumption~\ref{c1} gives
\[
 E(\overline X_{S^\star})
 =\sum_e(\pi_{e,n}-\pi_e)E_e(X_{S^\star}^{(e)})=o(n^{-1/2}).
\]
Independence and boundedness then give
\(\overline X_{S^\star}=O_p(n^{-1/2})\) under either law.
For \(A(x)=x\) or \(A(x)=xx^\top\), bounded covariates imply
\[
 \max_j\|A(\widetilde X_{j,S^\star})-A(X_{j,S^\star})\|
 \le C\|\overline X_{S^\star}\|.
\]
Since \(n^{-1}\sum_j|\widehat R_{j,S^\star}|=O_p(1)\)
by the moment bounds and boundedness of the regression function,
sample centering changes each fitted moment by \(O_p(n^{-1/2})\).

Under \(H_0\), \eqref{eq:null-conditional-moment} and the proof
of Lemma~\ref{lem:theta-expansion} give
\(E_e(R_{S^\star}\mid X_{S^\star})=0\) in each environment.
Independence and the second-moment bounds imply
\[
 \frac1n\sum_j R_{j,S^\star} X_{j,S^\star}=O_p(n^{-1/2}),
 \qquad
 \frac1n\sum_j R_{j,S^\star}
                  X_{j,S^\star}X_{j,S^\star}^\top=O_p(n^{-1/2}).
\]
The bounds for residual replacement and centering preserve
both rates. Hence
\[
 \widehat L_{S^\star},\widehat H_{S^\star}=O_p(n^{-1/2}),
 \qquad
 \|\widehat M_{S^\star}\|
 \le \|\widehat L_{S^\star}\|^2
    +\|\widehat H_{S^\star}\|^2
 =O_p(n^{-1}).
\]

Under a fixed alternative, the within-environment laws of
large numbers and \(\pi_{e,n}\to\pi_e\) give convergence of the two
uncentered sample moments based on \(R_{j,S^\star}\) to \(L_{S^\star}\)
and \(H_{S^\star}\), respectively. Residual replacement and
sample centering each change these moments by \(o_p(1)\). Hence
\[
 \widehat L_{S^\star}-L_{S^\star}=o_p(1),
 \qquad
 \widehat H_{S^\star}-H_{S^\star}=o_p(1),
\]
so continuity of the quadratic matrix map in the Frobenius norm yields
\[
 \|\widehat M_{S^\star}-M_{S^\star}\|=o_p(1).
\]
On \(\Omega_n^{\rm H}\) the selected- and known-support
matrices are identical. Under \(H_0\), for every \(t>0\),
\[
 P\{n\|\widehat M_{\widehat S^{\rm H}}\|>t\}
 \le P\{(\Omega_n^{\rm H})^c\}
    +P\{n\|\widehat M_{S^\star}\|>t\}.
\]
The first term tends to zero by
Theorem~\ref{thm:stable-screening}, so the \(O_p(n^{-1})\) rate
transfers to the selected support.
Under a fixed alternative, the zero extension gives
\[
 \bigl\|\bigl(\widehat M_{\widehat S^{\rm H}}-M_{S^\star}\bigr)
              \mathds 1_{\Omega_n^{\rm H}}\bigr\|
 {}\le\|\widehat M_{S^\star}-M_{S^\star}\|=o_p(1).
\]
\end{proof}

\subsubsection{Proof of Theorem~\ref{thm:null-clt}}
\label{app:proof-null-theorem}
\begin{proof}[\unskip\nopunct]
By Theorem~\ref{thm:stable-screening}, \(P(\widehat S^{\rm H}=S^\star)\to1\). On this event, \(T_n(\widehat S^{\rm H})=T_n(S^\star)\) by Corollary~\ref{thm:exact-statistic-transfer}. Under \(H_0\), Theorem~\ref{thm:q-consistency}(i) gives \(P(\widehat q_{S^\star}=0)\to1\), so
\[
T_n(S^\star)
=\frac{n\widehat V_0(S^\star)^2}{\widehat\sigma_0^2(S^\star)}
\]
with probability tending to one. Lemma~\ref{lem:null-clt} gives \(n\widehat V_0(S^\star)^2/\widehat\sigma_0^2(S^\star)\Rightarrow\chi_1^2\). For every fixed \(t\),
\[
\begin{aligned}
&\left|P\{T_n(\widehat S^{\rm H})\le t\}-P(\chi_1^2\le t)\right|\\
&\quad\le P(\widehat S^{\rm H}\ne S^\star)
+P(\widehat q_{S^\star}\ne0)
+\left|P\left\{\frac{n\widehat V_0(S^\star)^2}{\widehat\sigma_0^2(S^\star)}\le t\right\}-P(\chi_1^2\le t)\right|,
\end{aligned}
\]
and the right-hand side tends to zero. This is the calibration-error decomposition of Remark~\ref{rem:calibration-error}.
\end{proof}

\subsubsection{Proof of Theorem~\ref{thm:q-consistency}}
\label{app:proof-branch-consistency}
\begin{proof}[\unskip\nopunct]
We first establish both assertions at the deterministic
support \(S^\star\). The null calculation follows the
support-indexed argument of \citet[Theorem~2]{lizhu}.
For the fixed-alternative assertion, the deterministic
bound below allows us to use the matrix consistency in
Theorem~\ref{thm:M-rate} without requiring exact rank recovery.

\textit{(i) Under \(H_0\).}
Theorem~\ref{thm:M-rate} and the nonnegative ordered
eigenvalues give
\[
 0\le\widehat s_{j,S^\star}\le\widehat\zeta_{j,S^\star}
 \le \|\widehat M_{S^\star}\|=O_p(n^{-1}),\qquad 1\le j\le s^\star.
\]
The endpoint convention in Section~\ref{sec:complete-residual-test}
gives \(\widetilde s_{s^\star+1,S^\star}=0\). Thus, uniformly for
\(1\le j\le s^\star+1\),
\[
 0\le\widetilde s_{j,S^\star}
 \le\frac{\widehat s_{j,S^\star}^{\,2}}{c_{1n}}
 =O_p\{(n^2c_{1n})^{-1}\}.
\]
By the definition of the second-stage ratios,
\[
 \widehat r_{j,S^\star}-1
 =
 \frac{\widetilde s_{j+1,S^\star}
       -\widetilde s_{j,S^\star}}
      {\widetilde s_{j,S^\star}+c_{2n}}.
\]
Since \(\widetilde s_{j,S^\star}\ge0\),
\[
 \max_{1\le j\le s^\star}
 |\widehat r_{j,S^\star}-1|
 {}\le
 \frac{\max_{1\le k\le s^\star+1}\widetilde s_{k,S^\star}}{c_{2n}}
 =
 O_p\{(n^2c_{1n}c_{2n})^{-1}\}
 =o_p(1).
\]
Thus, because \(\tau_{\rm q}<1\), all second-stage ratios exceed
\(\tau_{\rm q}\) with probability tending to one, and
\[
 P(\widehat q_{S^\star}=0)\longrightarrow1.
\]

\textit{(ii) Under a fixed alternative satisfying
Assumption~\ref{TM}.}
If \(\widehat q_{S^\star}=0\), every second-stage ratio
exceeds \(\tau_{\rm q}\).
For \(1\le j\le s^\star\), multiplying these ratios
from \(j\) to \(s^\star\) and using
\(\widetilde s_{s^\star+1,S^\star}=0\) gives
\[
 \tau_{\rm q}^{\,s^\star-j+1}
 <\prod_{k=j}^{s^\star}\widehat r_{k,S^\star}
 =\frac{c_{2n}}{\widetilde s_{j,S^\star}+c_{2n}}.
\]
Thus \(\widetilde s_{j,S^\star}\le Bc_{2n}\), with
\(B=\tau_{\rm q}^{-s^\star}-1\). Since \(\widehat s_{s^\star+1,S^\star}=0\),
the first-stage product simplifies to
\[
 1+\frac{\widehat s_{1,S^\star}^{\,2}}{c_{1n}}
 =
 \prod_{j=1}^{s^\star}(1+\widetilde s_{j,S^\star})
 {}\le (1+Bc_{2n})^{s^\star}.
\]
For \(c_{2n}\le1\), the binomial expansion gives
\((1+Bc_{2n})^{s^\star}-1\le Cc_{2n}\)
with \(C=(1+B)^{s^\star}-1\). Hence
\begin{equation}\label{eq:zero-branch-bound}
 \widehat q_{S^\star}=0
 \quad\Longrightarrow\quad
 \widehat s_{1,S^\star}^{\,2}
 \le Cc_{1n}c_{2n}.
\end{equation}

By Assumption~\ref{TM}, the fixed positive
semidefinite matrix \(M_{S^\star}\) is nonzero. Its largest
eigenvalue therefore satisfies \(a:=\lambda_1(M_{S^\star})>0\).
By Theorem~\ref{thm:M-rate} and Weyl's inequality,
\[
 \bigl|\widehat\zeta_{1,S^\star}-a\bigr|
 \le\|\widehat M_{S^\star}-M_{S^\star}\|=o_p(1),
 \qquad
 \widehat s_{1,S^\star}^{\,2}\stackrel p\longrightarrow
 \left(\frac{a}{1+a}\right)^2>0.
\]
Since \(c_{1n}c_{2n}\to0\),
\eqref{eq:zero-branch-bound} yields
\[
 P(\widehat q_{S^\star}=0)
 \le
 P\!\left\{
 \widehat s_{1,S^\star}^{\,2}
 \le Cc_{1n}c_{2n}
 \right\}
 \longrightarrow0.
\]
Therefore,
\(P(\widehat q_{S^\star}>0)\to1\).
This establishes the required positive-branch indication,
without asserting exact rank recovery.

\textit{Transfer to the selected support.}
On \(\Omega_n^{\rm H}\), the fitted residuals,
target matrices, ridge ratios, and branch decisions coincide
under the common fitting and tuning conventions.
Therefore,
\[
 \left|
 P(\widehat q_{\widehat S^{\rm H}}=0)
 -
 P(\widehat q_{S^\star}=0)
 \right|
 \le
 P(\widehat S^{\rm H}\ne S^\star)
 \longrightarrow0.
\]
The same bound holds for the complementary positive-branch
events. The two fixed-support limits therefore give both assertions.
\end{proof}

\subsubsection{Proof of Theorem~\ref{thm:fixed-alt}}
\label{app:proof-fixed-alternatives}
\begin{proof}[\unskip\nopunct]
We work at \(S^\star\) until the final transfer step.  The argument is
the support-indexed version of \citet[Theorem~4]{lizhu}. We retain the
ordered-environment-pair calculation that replaces their i.i.d. kernel
average.

For this proof, write
\[
 K_{n,S^\star}(v)=h_{n,s^\star}^{-s^\star}
 K_{s^\star}(v/h_{n,s^\star}),
 \qquad
 \xi(x)=\Delta_{S^\star}(x)\bar p(x).
\]
Extend \(\xi\) by zero outside the compact covariate domain.
The statistic \(\widehat V_1(S^\star)\) uses fitted residuals,
whereas the calculation below is for the population-residual
\(U\)-statistic \(\widetilde V_1(S^\star)\) obtained by replacing
\(\widehat R_{j,S^\star}\) with \(R_{j,S^\star}\). By
Lemma~\ref{lem:residual-replacement}(i),
\(\widehat V_1(S^\star)-\widetilde V_1(S^\star)=o_p(1)\) under a fixed alternative
and Assumption~\ref{c10}. It remains to show that
\(\widetilde V_1(S^\star)\to_p c_\Delta\).
By the fixed population definition,
\begin{equation}
 c_\Delta=\|\xi\|_2^2
 =\int\Delta_{S^\star}(x)^2\bar p(x)^2\,dx>0.
 \label{eq:fixed-alt-kernel-signal}
\end{equation}
Indeed, if \(c_\Delta=0\), then
\(\Delta_{S^\star}(X_{S^\star})=0\) almost surely under \(\bar P\).
Since \(E(R_{S^\star}\mid X_{S^\star})=\Delta_{S^\star}(X_{S^\star})\),
\eqref{eq:M-population-support} would give \(M_{S^\star}=0\),
contradicting Assumption~\ref{TM}.

For distinct observations \(j\) and \(k\) from environments \(e\) and \(f\), independence and
the invariant conditional mean give
\[
\begin{aligned}
 &E\!\left[
 R_{j,S^\star} R_{k,S^\star}
 K_{n,S^\star}(X_{j,S^\star}-X_{k,S^\star})\right]\\
 &\quad=\iint\Delta_{S^\star}(x)\Delta_{S^\star}(u)
 K_{n,S^\star}(x-u)p_e(x)p_f(u)\,dx\,du.
\end{aligned}
\]
There are \(n_en_f\) ordered pairs for \(e\ne f\) and
\(n_e(n_e-1)\) for \(e=f\).  Hence
\[
 E\{\widetilde V_1(S^\star)\}
 =\langle\xi,K_{n,S^\star}*\xi\rangle+o(n^{-1/2}).
\]
Indeed, uniformly over the finitely many environment pairs,
\[
 \frac{n_e(n_f-\mathds 1\{e=f\})}{n(n-1)}
 =\pi_{e,n}\pi_{f,n}+O(n^{-1})
 =\pi_e\pi_f+o(n^{-1/2}).
\]
The first error accounts for excluding self-pairs and the second equality
uses Assumption~\ref{c1}. The pair integrals are uniformly bounded
by boundedness of the densities and \(\Delta_{S^\star}\) and
the unit kernel mass.
Since \(\xi\in L_2\), the approximate-identity property gives
\(\|K_{n,S^\star}*\xi-\xi\|_2\to0\). By Cauchy--Schwarz,
\(\langle\xi,K_{n,S^\star}*\xi\rangle\to\|\xi\|_2^2\), so
\(E\{\widetilde V_1(S^\star)\}\to c_\Delta\).

Disjoint pairs are independent. By the bounded densities, the uniform
conditional second-moment bound for the residuals and
Assumption~\ref{c10}, pairs sharing one index have covariance
\(O(1)\), while identical or reversed pairs have covariance
\(O(h_{n,s^\star}^{-s^\star})\). There are \(O(n^3)\) and \(O(n^2)\)
such terms, respectively. Hence
\[
 \operatorname{Var}\{\widetilde V_1(S^\star)\}
 \le C\left\{n^{-1}+n^{-2}h_{n,s^\star}^{-s^\star}\right\}
 \longrightarrow0.
\]
Thus
\[
 \widetilde V_1(S^\star)\stackrel p\longrightarrow c_\Delta,
\]
and Lemma~\ref{lem:residual-replacement}(i) gives
\(\widehat V_1(S^\star)\stackrel p\longrightarrow c_\Delta\).
Moreover,
\[
 \widehat\sigma_0^2(S^\star)\stackrel p\longrightarrow\Sigma_{01}>0,
 \qquad
 P(\widehat q_{S^\star}>0)\longrightarrow1.
\]
The first limit follows from Lemma~\ref{lem:residual-replacement}(i)
and Assumption~\ref{c9}, and the second from Theorem~\ref{thm:q-consistency}(ii).
On the positive branch, which is selected with probability tending to one,
\[
 \frac{T_n(S^\star)}n
 =\frac{|\widehat V_1(S^\star)|}
        {\widehat\sigma_0^2(S^\star)}
 \stackrel p\longrightarrow\frac{c_\Delta}{\Sigma_{01}}>0.
\]
Support recovery under the fixed alternative and
Corollary~\ref{thm:exact-statistic-transfer} give the same limit at
\(\widehat S^{\rm H}\).  The positive limit implies
\[
 P\{\phi_{n,\alpha}^{\rm H}=1\}\longrightarrow1.
\]
\end{proof}

\subsection{Local support recovery and local power}\label{app:proofs-local}
\subsubsection{Proof of Corollary~\ref{thm:local-screen}}
\label{app:proof-weak-block}
\begin{proof}[\unskip\nopunct]
Use the events \(\mathcal A_n\) and \(\mathcal B_n\) from
Appendix~\ref{app:profile-notation} and \eqref{eq:uniform-comparison-event}.
By Lemmas~\ref{lem:penalty-localization} and
\ref{lem:uniform-profile},
\(P(\mathcal A_n\cap\mathcal B_n)\to1\).  Work on this event.  Then
\(\widehat S^{\rm H},S^\star\in\mathscr S_n(m_n)\) for all sufficiently
large \(n\).  Exact empirical optimality and the two uniform profile
comparisons give
\begin{align}
 &\mathcal R_\gamma(\widehat S^{\rm H})
  -\mathcal R_\gamma(S^\star)
  +\lambda_n\{|\widehat S^{\rm H}|-s^\star\}
 \le2\delta_{n,p_n}=\rho_{n,p_n}.
 \label{eq:local-proof-basic-comparison}
\end{align}
Indeed, the left-hand side equals the sum of
\begin{align*}
 &\mathcal R_\gamma(\widehat S^{\rm H})
  -\widehat{\mathcal R}_{\gamma,n}^{\rm sv}(\widehat S^{\rm H}),\\
 &\widehat{\mathcal R}_{\gamma,n}^{\rm sv}(\widehat S^{\rm H})
  +\lambda_n|\widehat S^{\rm H}|
  -\widehat{\mathcal R}_{\gamma,n}^{\rm sv}(S^\star)
  -\lambda_ns^\star,\\
 &\widehat{\mathcal R}_{\gamma,n}^{\rm sv}(S^\star)
  -\mathcal R_\gamma(S^\star),
\end{align*}
which are bounded above by
\(\delta_{n,p_n}\), \(0\), and \(\delta_{n,p_n}\), respectively.
We now exclude the possible support errors in the order in which the tuning
window controls them.

\paragraph{Step 1: no true coordinate can be omitted.}
First suppose that \(S_0\subseteq\widehat S^{\rm H}\) but
\(S_{\mathrm w}\nsubseteq\widehat S^{\rm H}\).  Then
\(\widehat S^{\rm H}\in\mathscr W_n\), so
\eqref{eq:local-gap-lower} gives
\[
 \mathcal R_\gamma(\widehat S^{\rm H})
 -\mathcal R_\gamma(S^\star)
 \ge\kappa_{\mathrm w,n}^{\rm miss}.
\]
Since every support in \(\mathscr W_n\) contains \(S_0\), it can save at
most \(|S_{\mathrm w}|\) cardinality charges relative to \(S^\star=S_0\cup S_{\mathrm w}\):
\[
 |\widehat S^{\rm H}|-s^\star\ge-|S_{\mathrm w}|.
\]
Consequently, the left-hand side of
\eqref{eq:local-proof-basic-comparison} is at least
\[
 \kappa_{\mathrm w,n}^{\rm miss}-|S_{\mathrm w}|\lambda_n
 >\rho_{n,p_n},
\]
where the strict inequality is precisely
\(\lambda_n<\Lambda_{\mathrm w,n}^{\max}\).  This contradicts
\eqref{eq:local-proof-basic-comparison}.

Next suppose that \(S_0\nsubseteq\widehat S^{\rm H}\).  If
\(b(\widehat S^{\rm H})>0\), the population decomposition yields
\[
 \mathcal R_\gamma(\widehat S^{\rm H})
 -\mathcal R_\gamma(S^\star)
 \ge\frac12\Delta_{\gamma,n}^{\rm rem}.
\]
If \(b(\widehat S^{\rm H})=0\), then
\(\bar G^{(\widehat S^{\rm H}\cup S^\star)}=g_n^\star\), and the restricted
omission margin gives
\[
 r(\widehat S^{\rm H})
 =\|g_n^\star-\bar G^{(\widehat S^{\rm H})}\|_{2,\bar P}^2
 \ge s_{{\rm core},n}.
\]
Thus, in either case,
\[
 \mathcal R_\gamma(\widehat S^{\rm H})
 -\mathcal R_\gamma(S^\star)
 \ge\kappa_{0,n}^{\rm miss}.
\]
The most favorable possible cardinality change is
\(|\widehat S^{\rm H}|-s^\star\ge-s^\star\), and therefore the penalized
excess is at least
\[
 \kappa_{0,n}^{\rm miss}-s^\star\lambda_n
 >\rho_{n,p_n},
\]
by \(\lambda_n<\Lambda_{0,n}^{\max}\), again a contradiction.  We have
proved
\[
 S^\star\subseteq\widehat S^{\rm H}.
\]

\paragraph{Step 2: no non-invariant or endogenous augmentation can remain.}
Suppose now that \(S^\star\subseteq\widehat S^{\rm H}\), but
\(\widehat S^{\rm H}\) is not clean.  If
\(b(\widehat S^{\rm H})>0\), then
\[
 \mathcal R_\gamma(\widehat S^{\rm H})
 -\mathcal R_\gamma(S^\star)
 \ge\frac12\Delta_{\gamma,n}^{\rm rem}.
\]
If \(b(\widehat S^{\rm H})=0\), then
\(\widehat S^{\rm H}\cup S^\star=\widehat S^{\rm H}\) and
\(\bar G^{(\widehat S^{\rm H})}=g_n^\star\).  Were
\(d(\widehat S^{\rm H})=0\), every environment-specific conditional mean
would equal this pooled mean, making the support clean, contrary to the
supposition.  Hence \(d(\widehat S^{\rm H})>0\), and
\[
 \mathcal R_\gamma(\widehat S^{\rm H})
 -\mathcal R_\gamma(S^\star)
 \ge\frac\gamma2d_{0,n}^{\rm rem}.
\]
Both cases imply a population excess of at least
\(\kappa_n^{\rm unst,w}>\rho_{n,p_n}\).  Since
\(|\widehat S^{\rm H}|-s^\star\ge0\), the cardinality term cannot reduce
this excess, contradicting \eqref{eq:local-proof-basic-comparison}.  It
follows that
\[
 G^{(e,\widehat S^{\rm H})}(X_{\widehat S^{\rm H}})
 =g_n^\star(X_{S^\star})
 \quad\text{for every }e,
\]
and hence
\[
 \mathcal R_\gamma(\widehat S^{\rm H})
 =\mathcal R_\gamma(S^\star).
\]

\paragraph{Step 3: the cardinality penalty removes clean redundancy.}
Substituting the last equality into
\eqref{eq:local-proof-basic-comparison} gives
\[
 0\le |\widehat S^{\rm H}|-s^\star
 \le\frac{\rho_{n,p_n}}{\lambda_n}<1.
\]
The middle quantity is a nonnegative integer, so it must be zero.  Together
with \(S^\star\subseteq\widehat S^{\rm H}\), this yields
\(\widehat S^{\rm H}=S^\star\) on
\(\mathcal A_n\cap\mathcal B_n\) for all sufficiently large \(n\).  Taking
probabilities completes the proof.

\end{proof}

\subsubsection{Proof of Theorem~\ref{thm:local-M-q}}
\label{app:proof-local-fit-branch}
\begin{proof}[\unskip\nopunct]
Throughout the known-support calculations, the support is fixed at
\(S^\star\).
We adapt the local least-squares and target-matrix arguments of
\citet[Lemma~5 and Theorem~5]{lizhu} to the pooled
multi-environment setting.
We express the local risk in terms of the baseline law of
\((X_{S^\star},\varepsilon)\) and the deterministic shift
\(\eta_n\ell(X_{S_\ell})\).

\paragraph{Step 1. Population and empirical local fits.}
Under the local law, the population fit minimizes
\[
 Q_{\eta_n}(\theta)
 =E(\varepsilon^2)
 +E\!\left[
  \left\{
  m_{S^\star}(X_{S^\star},\theta_0^{\rm ext})
  +\eta_n\ell(X_{S_\ell})
  -m_{S^\star}(X_{S^\star},\theta)
  \right\}^2
 \right].
\]
Boundedness of \(m_{S^\star}\) and \(\ell\) implies
\(\sup_\theta|Q_{\eta_n}(\theta)-Q_0(\theta)|=O(\eta_n)\).
The empirical risk differs uniformly from the empirical baseline
risk by \(O_p(\eta_n)\), since \(n^{-1}\sum_j|\varepsilon_j|=O_p(1)\).
The within-environment uniform laws used in the proof of
Lemma~\ref{lem:theta-expansion} and
\(\pi_{e,n}\to\pi_e\)
therefore give uniform convergence in probability to \(Q_0\).
By uniqueness and interiority under Assumption~\ref{c11},
\[
 \theta_{S^\star}\longrightarrow\theta_0^{\rm ext},
 \qquad
 \widehat\theta_{S^\star}\stackrel p\longrightarrow\theta_0^{\rm ext}.
\]
Both fits are therefore interior for all sufficiently large \(n\),
with probability tending to one for the empirical fit.

\paragraph{Step 2. Deterministic local displacement.}
Put \(u_n=\theta_{S^\star}-\theta_0^{\rm ext}\).
Uniformly in \(z\in[-C_X,C_X]^{s^\star}\),
\[
\begin{aligned}
 m_{S^\star}(z,\theta_{S^\star})
 -m_{S^\star}(z,\theta_0^{\rm ext})
 &=\dot m_{S^\star}(z,\theta_0^{\rm ext})^\top u_n
   +O(\|u_n\|^2),\\
 \dot m_{S^\star}(z,\theta_{S^\star})
 &=\dot m_{S^\star}(z,\theta_0^{\rm ext})+O(\|u_n\|).
\end{aligned}
\]
The population score equation gives
\[
 0=\eta_nE\!\left[
 \dot m_{S^\star}(X_{S^\star},\theta_0^{\rm ext})
 \ell(X_{S_\ell})\right]
 -\Gamma_0^\star u_n
 +O(\eta_n\|u_n\|+\|u_n\|^2).
\]
Since \(u_n\to0\) and \(\Gamma_0^\star\) is nonsingular,
the remainder can be absorbed to give \(u_n=O(\eta_n)\).
Substitution yields
\begin{equation}
 \theta_{S^\star}-\theta_0^{\rm ext}
 =\eta_na^\star+O(\eta_n^2).
 \label{eq:local-population-projection}
\end{equation}
By Assumption~\ref{c11}, we may use
\(m_{S^\star}(z,\theta_0^{\rm ext})+\eta_n\ell(z_{S_\ell})\)
as a version of \(g_n^\star(z)\). With this version,
\(R_{j,S^\star}=\varepsilon_j+\Delta_n(X_{j,S^\star})\),
where \(\Delta_n(z)=g_n^\star(z)-m_{S^\star}(z,\theta_{S^\star})\)
satisfies
\[
 \Delta_n(z)
 =\eta_n\ell_\perp^\star(z)+O(\eta_n^2)
 \quad\text{uniformly on }[-C_X,C_X]^{s^\star}.
\]

\paragraph{Step 3. Stochastic parameter expansion.}
Let \(Z_{j,n}\) be the difference between the local and
baseline score contributions,
\[
 Z_{j,n}=
 \dot m_{S^\star}(X_{j,S^\star},\theta_{S^\star})
 R_{j,S^\star}
 -\dot m_{S^\star}(X_{j,S^\star},\theta_0^{\rm ext})
 \varepsilon_j .
\]
Step~2 gives \(\|Z_{j,n}\|\le C\eta_n(1+|\varepsilon_j|)\).
Thus, for \(\bar Z_n=n^{-1}\sum_j Z_{j,n}\), independence yields
\(E\|\bar Z_n-E\bar Z_n\|^2=O(\eta_n^2/n)\).
The pooled population score vanishes at \(\theta_{S^\star}\).
Since \(E_e(\varepsilon\mid X_{S^\star})=0\), Assumption~\ref{c1} gives
\[
 E\bar Z_n=\sum_e(\pi_{e,n}-\pi_e)
 E_e\{\dot m_{S^\star}(X_{S^\star},\theta_{S^\star})
       \Delta_n(X_{S^\star})\}=\eta_n\,o(n^{-1/2}).
\]
Hence \(\bar Z_n=\eta_n O_p(n^{-1/2})=o_p(n^{-1/2})\). The baseline score
average is \(O_p(n^{-1/2})\) by independence and conditional mean zero.

As in the proof of Lemma~\ref{lem:theta-expansion}, the
uniform Hessian law and Step~1 give an integrated negative score
Jacobian of \(\Gamma_0^\star+o_p(1)\). Indeed, the local shift changes
the sample Jacobian uniformly by \(O(\eta_n)\), and the baseline
residual--Hessian term has mean zero at \(\theta_0^{\rm ext}\).
The limiting matrix is nonsingular by Assumption~\ref{c11}.
The integral Taylor expansion therefore yields
\[
 \widehat\theta_{S^\star}-\theta_{S^\star}
 =(\Gamma_0^\star)^{-1}\frac1n\sum_{j=1}^n
 \dot m_{S^\star}(X_{j,S^\star},\theta_0^{\rm ext})
 \varepsilon_j
 +o_p(n^{-1/2}).
\]
Combining this with \eqref{eq:local-population-projection}
proves \eqref{eq:local-parameter-expansion} at \(S^\star\).

\paragraph{Step 4. Residual target matrix.}
Use the pooled-centering convention in the definition of
\(M_{S^\star}\).
Let \(F(x)=x\) or \(F(x)=xx^\top\).
Step~3 and bounded gradients give
\(\max_j|\widehat R_{j,S^\star}-R_{j,S^\star}|=O_p(n^{-1/2})\).
The average of \(\varepsilon_j F(X_{j,S^\star})\) is
\(O_p(n^{-1/2})\) by conditional mean zero. For the bounded
function \(\ell_\perp^\star F\), the empirical average differs
from its pooled expectation by \(O_p(n^{-1/2})\) by independence
and Assumption~\ref{c1}. Thus Step~2 gives
\[
 \frac1n\sum_{j=1}^n
 \widehat R_{j,S^\star}F(X_{j,S^\star})
 =
 \eta_nE\!\left[
 \ell_\perp^\star(X_{S^\star})F(X_{S^\star})
 \right]
 +O_p(n^{-1/2}+\eta_n^2).
\]
As in the proof of Theorem~\ref{thm:M-rate},
\(\overline X_{S^\star}=O_p(n^{-1/2})\) and
\(n^{-1}\sum_j|\widehat R_{j,S^\star}|=O_p(1)\), so sample
centering changes each moment by \(O_p(n^{-1/2})\).
Write
\[
 \widetilde L^\star
 =E\!\left[
 \ell_\perp^\star(X_{S^\star})X_{S^\star}
 \right],
 \qquad
 \widetilde H^\star
 =E\!\left[
 \ell_\perp^\star(X_{S^\star})
 X_{S^\star}X_{S^\star}^\top
 \right],
\]
so that
\(\widetilde M^\star
=\widetilde L^\star\widetilde L^{\star\top}
 +\widetilde H^\star\widetilde H^{\star\top}\).
With \(e_n=n^{-1/2}+\eta_n^2\),
\[
 \widehat L_{S^\star}
 =\eta_n\widetilde L^\star+O_p(e_n),
 \qquad
 \widehat H_{S^\star}
 =\eta_n\widetilde H^\star+O_p(e_n).
\]
Expanding the two quadratic products yields
\[
\begin{aligned}
 \|\widehat M_{S^\star}-\eta_n^2\widetilde M^\star\|
 &=O_p(\eta_ne_n+e_n^2)\\
 &=O_p\!\left(
 n^{-1}+\frac{\eta_n}{\sqrt n}+\eta_n^3
 \right).
\end{aligned}
\]

\paragraph{Step 5. Branch selection.}
In part~(i), Step~4 gives \(\|\widehat M_{S^\star}\|=O_p(n^{-1})\).
Applying the ratio bound from the proof of
Theorem~\ref{thm:q-consistency}(i) to this rate gives
\[
 \max_{1\le j\le s^\star}|\widehat r_{j,S^\star}-1|
 =O_p\!\left((n^2c_{1n}c_{2n})^{-1}\right)=o_p(1).
\]
Thus \(P(\widehat q_{S^\star}=0)\to1\) by \eqref{eq:tdrr}.

In part~(ii), let \(r_M\ge1\) and write
\(\widetilde\lambda_{r_M}>0\) for the smallest positive eigenvalue
of \(\widetilde M^\star\). Dividing the rate in Step~4 by \(\eta_n^2\)
gives \(O_p((n\eta_n^2)^{-1}+(\sqrt n\,\eta_n)^{-1}+\eta_n)=o_p(1)\).
Weyl's inequality and the eigenvalue normalization therefore yield
\[
 \frac{\widehat\zeta_{r_M,S^\star}}{\eta_n^2}
 \stackrel p\longrightarrow\widetilde\lambda_{r_M},
 \qquad
 \frac{\widehat s_{r_M,S^\star}^{\,2}}{\eta_n^4}
 \stackrel p\longrightarrow\widetilde\lambda_{r_M}^{\,2}>0.
\]

We apply the argument for \eqref{eq:zero-branch-bound}
starting at index \(r_M\). On \(\{\widehat q_{S^\star}<r_M\}\),
every \(\widehat r_{k,S^\star}\) with \(r_M\le k\le s^\star\)
exceeds \(\tau_{\rm q}\). For \(r_M\le j\le s^\star\),
\[
 \tau_{\rm q}^{\,s^\star-j+1}
 <\prod_{k=j}^{s^\star}\widehat r_{k,S^\star}
 =\frac{c_{2n}}{\widetilde s_{j,S^\star}+c_{2n}},
\]
since \(\widetilde s_{s^\star+1,S^\star}=0\).
Thus \(\widetilde s_{j,S^\star}\le Bc_{2n}\) with
\(B=\tau_{\rm q}^{-s^\star}-1\). Using
\(\widehat s_{s^\star+1,S^\star}=0\) gives, on the same event,
\[
 1+\frac{\widehat s_{r_M,S^\star}^{\,2}}{c_{1n}}
 =\prod_{j=r_M}^{s^\star}(1+\widetilde s_{j,S^\star})
 \le (1+Bc_{2n})^{s^\star-r_M+1}\le 1+Cc_{2n}
\]
for all sufficiently large \(n\), since \(s^\star\)
is fixed and \(c_{2n}\to0\). Consequently,
\[
 P(\widehat q_{S^\star}<r_M)
 \le P\!\left\{
 \frac{\widehat s_{r_M,S^\star}^{\,2}}{\eta_n^4}
 \le C\frac{c_{1n}c_{2n}}{\eta_n^4}
 \right\}\longrightarrow0,
\]
because \(\widehat s_{r_M,S^\star}^{\,2}/\eta_n^4\to_p
\widetilde\lambda_{r_M}^{\,2}>0\) and
\(c_{1n}c_{2n}/\eta_n^4\to0\).
When \(r_M=s^\star\), the bound \(\widehat q_{S^\star}\le s^\star\)
gives equality with probability tending to one.
For every \(1\le r_M\le s^\star\), we thus have
\[
 P(\widehat q_{S^\star}>0)
 \ge P(\widehat q_{S^\star}\ge r_M)\longrightarrow1.
\]

\paragraph{Step 6. Transfer to the selected support.}
Corollary~\ref{thm:local-screen} gives \(P(\Omega_n^{\rm H})\to1\).
On this event the fits, target matrices, and branch estimates coincide.
Under the convention of Appendix~C.1, each selected-support
remainder agrees with its fixed-support counterpart on this event.
The probability of any discrepancy is bounded by
\(P((\Omega_n^{\rm H})^c)=o(1)\), which transfers the expansions and
branch probabilities to \(\widehat S^{\rm H}\).
\end{proof}
\subsubsection{Proof of Theorem~\ref{thm:local-power}}
\label{app:proof-local-power}

\begin{proof}[\unskip\nopunct]
We first work at the deterministic support \(S^\star\).
Write \(d=s^\star\), \(h=h_n^\star\), and
\(t_n=\sqrt n\,h^{d/4}\eta_n\).
We adapt the residual expansion in the proof of
\citet[Theorem~6]{lizhu} to the independent samples from the
different environments.
We use \(\psi^\star\) from Section~\ref{sec:local-alternatives}
and \(\ell_\perp^\star\) from Appendix~\ref{app:local-fit-notation}.

\paragraph{Step 1. Local fitting and studentization.}
Write \(X_j^\star=X_{j,S^\star}\), \(w_j=w(X_j^\star)\),
\(R_j=R_{j,S^\star}\), \(\widehat R_j=\widehat R_{j,S^\star}\),
and \(\delta_n=\widehat\theta_{S^\star}-\theta_{S^\star}\). Let
\[
 D_j=\dot m_{S^\star}(X_j^\star,\theta_{S^\star}),
 \qquad
 D_{0j}=\dot m_{S^\star}(X_j^\star,\theta_0^{\rm ext}).
\]
Steps~1--3 of the proof of Theorem~\ref{thm:local-M-q}
give \(\theta_{S^\star}\to\theta_0^{\rm ext}\) and
\[
 \delta_n
 =(\Gamma_0^\star)^{-1}
   \frac1n\sum_{j=1}^n D_{0j}\varepsilon_j
   +o_p(n^{-1/2})=O_p(n^{-1/2}).
\]
Moreover, \(R_j=\varepsilon_j+\Delta_j\), where
\(\Delta_j=\Delta_n(X_j^\star)
=\eta_n\ell_\perp^\star(X_j^\star)+O(\eta_n^2)\) uniformly in \(j\).
Taylor's formula and the bounded regression Hessian give
\[
 \widehat R_j=R_j-D_j^\top\delta_n+u_j,
 \qquad \max_j|u_j|=O_p(n^{-1}).
\]
The within-environment laws of large numbers,
\(\pi_{e,n}\to\pi_e\), and consistency of
\(\widehat\theta_{S^\star}\) for \(\theta_0^{\rm ext}\)
yield \(\widehat\Gamma_{S^\star}\to_p\Gamma_0^\star\)
and \(\widehat b_{S^\star}\to_p b_0^\star\).
By Assumption~\ref{c11}, \(\widehat\Gamma_{S^\star}\) is nonsingular
with probability tending to one. On this event, uniform continuity
of the gradient and the residual expansion give
\[
 \max_j|\widehat\psi_{j,S^\star}-\psi^\star(X_j^\star)|
 +\max_j|\widehat R_j-\varepsilon_j|=o_p(1).
\]
Since \(\psi^\star\) is bounded and
\(n^{-1}\sum_j\varepsilon_j^2=O_p(1)\), the same laws of large
numbers and the baseline condition in Assumption~\ref{c11} give
\[
 \widehat\sigma_0^2(S^\star)
 =\frac1n\sum_{j=1}^n
 \varepsilon_j^2\{\psi^\star(X_j^\star)\}^2+o_p(1)
 \stackrel p\longrightarrow(\sigma_0^\star)^2>0.
\]

\paragraph{Step 2. Weighted component.}
In part~(i), \(S^\star=S_0\) and
\(\sqrt n\,\eta_n\to\kappa\in[0,\infty)\).
Under the stated ridge conditions, the proof of
Theorem~\ref{thm:local-M-q}(i) applies with
\(|\eta_n|=O(n^{-1/2})\) and gives
\(P(\widehat q_{S^\star}=0)\to1\).
For a signed sequence with \(\kappa=0\), the same proof
uses \(|\eta_n|\) in the remainder bounds and retains \(\eta_n\)
in the linear terms.
By independence, boundedness and Assumption~\ref{c1},
the sample average of \(\ell_\perp^\star(X_j^\star)w_j\) has
variance \(O(n^{-1})\) and differs in expectation from
\(E\{\ell_\perp^\star(X_{S^\star})w(X_{S^\star})\}=\mu_0^\star\)
by \(o(n^{-1/2})\). Thus
\[
 \frac1n\sum_j\Delta_j w_j
 =\eta_n\{\mu_0^\star+O_p(n^{-1/2})\}+O(\eta_n^2)
 =\eta_n\mu_0^\star+o_p(n^{-1/2}).
\]
With \(\bar b_n=n^{-1}\sum_j D_jw_j=b_0^\star+o_p(1)\),
Step~1 and the definition of \(\psi^\star\) yield
\[
\begin{aligned}
 \sqrt n\,\widehat V_0(S^\star)
 &=\frac1{\sqrt n}\sum_j(\varepsilon_j+\Delta_j)w_j
   -\sqrt n\,\bar b_n^\top\delta_n+o_p(1)\\
 &=\frac1{\sqrt n}\sum_{j=1}^n
   \varepsilon_j\psi^\star(X_{j,S^\star})
   +\sqrt n\,\eta_n\mu_0^\star+o_p(1).
\end{aligned}
\]
The summands are independent and have mean zero in every environment.
The variance of the normalized sum is
\(\sum_e\pi_{e,n}E_e[\varepsilon^2\{\psi^\star(X_{S^\star})\}^2]
\to(\sigma_0^\star)^2\).
Assumption~\ref{c3} and boundedness of \(\psi^\star\) imply
the Lindeberg condition.
The central limit theorem, Step~1 and \eqref{eq:Tn-selected} give
\[
 T_n(S^\star)\Rightarrow
 \chi_1^2\!\left(
 \frac{\kappa^2(\mu_0^\star)^2}{(\sigma_0^\star)^2}
 \right).
\]

\paragraph{Step 3. Kernel decomposition and limiting distribution.}
In parts~(ii) and~(iii), \(\sqrt n\,\eta_n\to\infty\).
In part~(iii) this follows from
\(\sqrt n\,\eta_n=t_n h^{-d/4}\) and \(t_n\to\infty\).
Since \(\widetilde M^\star\ne0\), its rank
\(r_M\) satisfies \(1\le r_M\le d\). Under the common condition
\(c_{1n}c_{2n}=o(\eta_n^4)\),
Theorem~\ref{thm:local-M-q}(ii) gives
\(P(\widehat q_{S^\star}>0)\to1\) in both parts.

For \(K_h(v)=h^{-d}K_d(v/h)\), write
\[
 B_n(a,b)=\frac1{n(n-1)}\sum_{j\ne k}
 a_j b_k K_h(X_j^\star-X_k^\star).
\]
For \(a_j,b_j\) depending only on observation \(j\)
with uniformly bounded second moments conditional on \(X_j^\star\),
the following bounds hold componentwise.
\[
 E|B_n(a,b)|\le C,\qquad
 \operatorname{Var}\{B_n(a,b)\}
 \le C\{n^{-1}+(n^2h^d)^{-1}\}=O(n^{-1}).
\]
Indeed, the density bound in Appendix~\ref{app:oracle-conditions}
and Assumption~\ref{c10} bound the first and second moments of
\(K_h(X_j^\star-X_k^\star)\), conditional on either covariate,
by \(C\) and \(Ch^{-d}\), respectively. Disjoint pairs are independent.
Conditioning on the shared observation bounds each of the \(O(n^3)\)
covariances for pairs sharing one index by \(O(1)\).
The \(O(n^2)\) identical or reversed pairs contribute \(O(h^{-d})\)
each, and \(nh^d\to\infty\).

Write \(U_n=B_n(\varepsilon,\varepsilon)\) as in
Lemma~\ref{lem:degenerate-U}. The bounds apply to \(D_j\) and
\(\Delta_j/\eta_n\) by boundedness, and to \(\varepsilon_j\) and
\(R_j=\varepsilon_j+\Delta_j\) by Assumption~\ref{c3}.
By symmetry and Step~1,
\[
\begin{aligned}
 \widehat V_1(S^\star)
 &=U_n+B_n(\Delta,\Delta)+2B_n(\varepsilon,\Delta)\\
 &\quad-2\delta_n^\top B_n(D,R)+O_p(n^{-1}).
\end{aligned}
\]
In fact, with \(A_j=\widehat R_j-R_j\), nonnegativity of
\(K_h\) bounds the omitted terms in absolute value by
\[
 2\max_j|u_j|\,B_n(1,|R|)
 +\max_j|A_j|^2 B_n(1,1)=O_p(n^{-1}),
\]
since both kernel averages are \(O_p(1)\) by the
first-moment bound.

Extend \(f_\ell=\ell_\perp^\star\bar p\) by zero to
\(\mathbb R^d\).
The proportion of ordered pairs from environments \(e,f\)
is \(n_e(n_f-\mathds 1\{e=f\})/[n(n-1)]\to\pi_e\pi_f\).
Summing over these pairs and using the uniform expansion of
\(\Delta_j\), bounded densities and \(\int K_h=1\), we obtain
\[
\begin{aligned}
 E B_n(\Delta,\Delta)
 &=\eta_n^2\langle f_\ell,K_h*f_\ell\rangle
    +O(\eta_n^3)+o(\eta_n^2)\\
 &=\eta_n^2c_\ell^\star+o(\eta_n^2),
\end{aligned}
\]
since \(K_h*f_\ell\to f_\ell\) in \(L_2\) and
\(\|f_\ell\|_2^2=c_\ell^\star\) by \eqref{eq:local-kernel-constants}.
Conditional mean zero in each environment gives
\(E B_n(\varepsilon,\Delta)=0\) and
\(E B_n(D,R)=E B_n(D,\Delta)=O(\eta_n)\).
The variance bound and \(\delta_n=O_p(n^{-1/2})\) therefore give
\[
\begin{aligned}
 B_n(\Delta,\Delta)-E B_n(\Delta,\Delta)
 &=O_p(\eta_n^2/\sqrt n),\\
 B_n(\varepsilon,\Delta)&=O_p(\eta_n/\sqrt n),\\
 \delta_n^\top B_n(D,R)&=O_p(\eta_n/\sqrt n+n^{-1}).
\end{aligned}
\]
Since \(\eta_n/\sqrt n+n^{-1}=o(\eta_n^2)\),
the remainder after subtracting \(U_n+\eta_n^2c_\ell^\star\)
is \(o_p(\eta_n^2)\). In particular,
\begin{equation}\label{eq:local-kernel-decomposition}
 \widehat V_1(S^\star)
 =U_n+\eta_n^2c_\ell^\star
 +o_p\!\left((nh^{d/2})^{-1}+\eta_n^2\right),
 \qquad
 c_\ell^\star
 =E\{(\ell_\perp^\star)^2\bar p(X_{S^\star})\}
 =(\sigma_0^\star)^2\mu_1^\star.
\end{equation}

In both parts, \(c_\ell^\star>0\). Indeed, \(c_\ell^\star=0\) would imply
\(\ell_\perp^\star(X_{S^\star})=0\) almost surely under \(\bar P\)
by \eqref{eq:local-kernel-constants}, and hence
\(\widetilde M^\star=0\), contrary to the hypothesis.
Thus \(\mu_1^\star>0\) by \eqref{eq:local-kernel-decomposition}.

The conditional fourth-moment bound in Assumption~\ref{c3}
also bounds the pooled conditional fourth moment and \(v(x)\).
Thus Lemma~\ref{lem:degenerate-U} yields
\[
 nh^{d/2}U_n\Rightarrow N(0,\Sigma_1^\star).
\]
If \(t_n\to t\in[0,\infty)\), then
\(nh^{d/2}\eta_n^2=t_n^2\to t^2\).
Multiplying \eqref{eq:local-kernel-decomposition} by \(nh^{d/2}\)
and applying Step~1 and \eqref{eq:Tn-selected} gives
\[
 h^{d/2}T_n(S^\star)
 \Rightarrow |N(t^2\mu_1^\star,\operatorname{var}^\star)|,
\]
where \(\operatorname{var}^\star=\Sigma_1^\star/(\sigma_0^\star)^4\).
This proves the known-support limit in part~(ii).
If \(t_n\to\infty\), then
\(U_n/\eta_n^2=O_p(t_n^{-2})=o_p(1)\)
and \((nh^{d/2})^{-1}=o(\eta_n^2)\).
Dividing \eqref{eq:local-kernel-decomposition} by \(\eta_n^2\)
and using Step~1 and the positive-branch result gives
\[
 \frac{T_n(S^\star)}{n\eta_n^2}
 \stackrel p\longrightarrow\mu_1^\star>0.
\]

\paragraph{Step 4. Transfer to the selected support.}
Corollary~\ref{thm:local-screen} gives
\(P(\Omega_n^{\rm H})\to1\) along the same local sequence.
On \(\Omega_n^{\rm H}\), the common fitting and tuning rules imply
\[
 \widehat q_{\widehat S^{\rm H}}=\widehat q_{S^\star},
 \qquad T_n(\widehat S^{\rm H})=T_n(S^\star).
\]
By Proposition~\ref{prop:oracle-transfer}, all three limits
therefore hold at \(\widehat S^{\rm H}\) with the same deterministic
normalizations.
As shown in Remark~\ref{rem:selection-detection-boundary}, when
\(S_{\mathrm w}\ne\varnothing\), the stated recovery conditions
force \(t_n\to\infty\), restricting the guarantee to
part~(iii).
\end{proof}
\subsubsection{Proof of Lemma~\ref{lem:degenerate-U}}
\begin{proof}[\unskip\nopunct]
We use a martingale argument for the independent observations
from the different environments.
Write \(X_i^\star=X_{i,S^\star}\),
\(Z_i=(X_i^\star,\varepsilon_i)\), and
\(\mathcal F_i=\sigma(Z_1,\ldots,Z_i)\).
For \(j<i\), set
\[
 H_{ij}=h^{-d/2}\varepsilon_i\varepsilon_j
 K_d\!\left(\frac{X_i^\star-X_j^\star}{h}\right),
 \qquad
 L_{ni}=\frac{2}{n-1}\sum_{j<i}H_{ij}.
\]
By symmetry, \(nh^{d/2}U_n=\sum_{i=2}^n L_{ni}\).
Assumption~\ref{c2} gives
\(E(H_{ij}\mid Z_i)=E(H_{ij}\mid Z_j)=0\).
Thus the \(L_{ni}\) are martingale differences and distinct
unordered pairs are uncorrelated.

Let \(v_e(x)=E_e(\varepsilon^2\mid X_{S^\star}=x)\)
and extend \(f_e=v_ep_e\) by zero to \(\mathbb R^d\).
By Assumption~\ref{c3} and the density bound, \(f_e\) is bounded
and belongs to \(L_2\). For observations from environments \(e,f\),
respectively,
\[
 E H_{ij}^2
 =\int K_d(u)^2\langle f_e,f_f(\,\cdot-hu)\rangle\,du
 \longrightarrow\|K_d\|_2^2\langle f_e,f_f\rangle
\]
by continuity of translations in \(L_2\) and dominated convergence.
Since the ordered-pair proportions
\(n_e(n_f-\mathds 1\{e=f\})/[n(n-1)]\) tend to \(\pi_e\pi_f\)
and \(\sum_e\pi_e f_e=v\bar p\),
\[
 \operatorname{Var}(nh^{d/2}U_n)
 =\frac{4}{(n-1)^2}\sum_{j<i}E H_{ij}^2
 \longrightarrow
 2\|K_d\|_2^2\|v\bar p\|_2^2=\Sigma_1^\star.
\]
This proves the conclusion in \(L_2\) if \(\Sigma_1^\star=0\).
Suppose henceforth that \(\Sigma_1^\star>0\).

Given \(Z_i\), the \(H_{ij}\), \(j<i\), are independent
and centered. The conditional fourth-moment bound in
Assumption~\ref{c3}, bounded densities and Assumption~\ref{c10} give
\[
 E(H_{ij}^2\mid Z_i)\le C\varepsilon_i^2,\qquad
 E(H_{ij}^4\mid Z_i)\le Ch^{-d}\varepsilon_i^4.
\]
Expanding the conditional fourth power and taking
expectations yields
\[
 \sum_{i=2}^n E L_{ni}^4
 \le \frac{C}{(n-1)^4}\sum_{i=2}^n(ih^{-d}+i^2)
 =O\!\left(\frac1{n^2h^d}+\frac1n\right)=o(1).
\]
This implies the conditional Lindeberg condition by Markov's inequality.

It remains to control
\(Q_n=\sum_{i=2}^n E(L_{ni}^2\mid\mathcal F_{i-1})\).
For \(j<k<i\), put
\(G_{ijk}=E(H_{ij}H_{ik}\mid Z_j,Z_k)\). Then
\[
 Q_n=
 \frac{4}{(n-1)^2}\sum_{j=1}^{n-1}\sum_{i>j}E(H_{ij}^2\mid Z_j)
 +\frac{8}{(n-1)^2}\sum_{j<k}\sum_{i>k}G_{ijk}.
\]
The first term has variance \(O(n^{-1})\) by independence
across \(j\), since \(E(H_{ij}^2\mid Z_j)\le C\varepsilon_j^2\).
For the second term, \(G_{ijk}\) is centered conditional on either
\(Z_j\) or \(Z_k\). Compact kernel support and boundedness of the
\(f_e\) give
\[
 |G_{ijk}|\le C|\varepsilon_j\varepsilon_k|\,
 \mathds 1\{\|X_j^\star-X_k^\star\|\le Ch\},
 \qquad E G_{ijk}^2=O(h^d).
\]
Indeed, both kernel factors can be nonzero only on the
displayed event, whose probability is \(O(h^d)\), and the conditional
second moments of the errors are bounded. The sums
\(\sum_{i>k}G_{ijk}\) are uncorrelated for distinct unordered pairs
\(\{j,k\}\), and each has second moment \(O(n^2h^d)\) by
Cauchy--Schwarz. Thus the second term has variance \(O(h^d)\).
It follows that \(Q_n-E Q_n\to_p0\), while
\(E Q_n=\operatorname{Var}(nh^{d/2}U_n)\to\Sigma_1^\star\).
The martingale central limit theorem now gives the asserted limit.
\end{proof}

\subsection{Geometric interpretation of the residual target}
\label{app:proofs-geometry}
\begin{lemma}[Geometric scope of the residual target]
\label{l2.1}\label{lem:residual-inverse-moment-containment}
Under Assumption~\ref{c12}, the matrix \(M_S\) in
\eqref{eq:M-population-support} satisfies
\(
 \operatorname{Span}(M_S)
 \subseteq\Sigma_S\mathcal S_{E(R_S\mid X_S)},
\operatorname{rank}(M_S)\le q_S.
\)
The inclusion is an equality if \(\operatorname{rank}(M_S)=q_S\).
In particular, \(M_S=0\) when \(q_S=0\).
\end{lemma}
Under Lemma~\ref{lem:residual-inverse-moment-containment},
\(q_{M,S}\le q_S\); equality \(q_{M,S}=q_S\) is exhaustiveness, which is not required for branch indication.

\subsubsection{Proof of Lemma~\ref{l2.1}}
\label{app:proof-geometry}
\begin{proof}[\unskip\nopunct]
Assumption~\ref{c12} gives \(E(R_S)=0\).
When \(q_S=0\), the conditional residual mean is constant, hence zero;
therefore \(L_S=H_S=0\). For \(q_S>0\), put
\(V_S=B_S^\top X_S\), \(\mu_S(V_S)=E(R_S\mid V_S)\), and
\(C_S=\Sigma_SB_S(B_S^\top\Sigma_SB_S)^{-1}\).
The central-mean-subspace property and linearity give
\[
 L_S=C_SE\{\mu_S(V_S)V_S\}.
\]
If the constant conditional covariance is \(\Omega_S\), then
\[
 H_S=E\{\mu_S(V_S)\}\Omega_S
     +C_SE\{\mu_S(V_S)V_SV_S^\top\}C_S^\top
     =C_SE\{\mu_S(V_S)V_SV_S^\top\}C_S^\top.
\]
The first term vanishes because \(E(R_S)=0\).
Thus the columns of \(L_S\) and \(H_S\) lie in
\(\operatorname{Span}(\Sigma_SB_S)\). Since
\(M_S=[L_S\ H_S][L_S\ H_S]^\top\), its column space is the span of
these columns. The rank bound and the equality assertion follow.
This is the geometric calculation of \citet[Lemma~2]{lizhu}; it is
separate from the fixed-support testing argument.

\end{proof}

\section{Covariate constructions for the numerical experiments}
\label{app:simulation-data}

The tables below summarize the covariate panels used in the numerical experiments. They describe the common 100-coordinate generator
and the additional coordinates used for the nonlinear dimension study.
For each configuration, only the first \(p_n\) coordinates are retained.

\begin{table}[H]
\centering
\caption{Exogenous covariate panels in the 100-coordinate base generator.
Only coordinates with indices at most the chosen candidate dimension
\(p_n\) are retained. These panels are shared by the two regression designs.}
\label{tab:extra-covariate-panels}
\small
\setlength{\tabcolsep}{4pt}
\renewcommand{\arraystretch}{1.10}
\begin{tabular}{@{}>{\raggedright\arraybackslash}p{0.07\textwidth}
                   >{\raggedright\arraybackslash}p{0.17\textwidth}
                   >{\raggedright\arraybackslash}p{0.70\textwidth}@{}}
\toprule
Panel & Coordinates & Construction \\
\midrule
A & \(X_8\)--\(X_{25}\) &
Six noisy sensors for each of \(X_1,X_2,X_3\), with target coefficients
\((0.92,0.84,0.76,0.66,0.56,0.46)\), auxiliary and background loadings
0.10 and 0.05, and noise scales
\((0.30,0.38,0.46,0.56,0.66,0.78)\).\\
B & \(X_{26}\)--\(X_{33}\) &
Eight linear mixtures of \((X_1,X_2,X_3,X_4)\), using the fixed
\(8\times4\) loading matrix in the generator and noise scales
0.45--0.70.\\
C & \(X_{34}\)--\(X_{41}\) &
Eight smooth readings obtained from hyperbolic-tangent, sine, and cosine
transformations of \(X_1,X_2,X_3,X_4\), with noise scales 0.55--0.75.\\
D & \(X_{42}\)--\(X_{47}\) &
Three quadratic readings involving \(X_j^2-1\) and three pairwise
interaction readings of \(X_1,X_2,X_3\), with auxiliary linear terms
and noise scales 0.75 or 0.85.\\
E & \(X_{48}\)--\(X_{50}\) &
Two weak measurements of \(u_8,u_9\) with independent noise, and
one independent noise coordinate.\\
F & \(X_{51}\)--\(X_{65}\) &
Fifteen weak linear mixtures of \(X_1,X_2,X_3,X_4\), with
deterministic angle-dependent loadings and noise scale 0.90.\\
G & \(X_{66}\)--\(X_{80}\) &
Fifteen angle-dependent linear combinations of \(X_1,X_2,X_3,X_4\),
transformed cyclically by \(\tanh\), \(\sin\), and \(\cos\),
with noise scale 0.85.\\
H & \(X_{81}\)--\(X_{90}\) &
Ten weak quadratic and interaction readings involving
\(X_1,X_2,X_3,X_4\), each with noise scale 0.95.\\
I & \(X_{91}\)--\(X_{100}\) &
Ten background readings, including weak functions of \(u_8,u_9,X_4\)
and four independent noise coordinates.\\
\bottomrule
\end{tabular}
\end{table}

\begin{table}[H]
\centering
\caption{Additional covariate panels for \(X_{101},\ldots,X_{200}\)
in the nonlinear design. For \(b=0,\ldots,9\), block \(b\) comprises
\(X_{101+10b},\ldots,X_{110+10b}\). Each block contains seven
structured redundant covariates followed by three independent noise
variables. The counts below refer to all ten blocks.}
\label{tab:extra-covariate-panels-101-200}
\small
\setlength{\tabcolsep}{4pt}
\renewcommand{\arraystretch}{1.10}
\begin{tabular}{@{}>{\raggedright\arraybackslash}p{0.07\textwidth}
                   >{\raggedright\arraybackslash}p{0.27\textwidth}
                   >{\raggedright\arraybackslash}p{0.60\textwidth}@{}}
\toprule
Panel & Coordinates in block \(b\) & Construction \\
\midrule
J & \(X_{101+10b}\)--\(X_{103+10b}\) &
Thirty noisy linear proxy and mixture readings of \(X_1,X_2,X_3,X_4\),
with cyclic assignments of \(X_1,X_2,X_3\), fixed block-dependent
loadings, and noise scales ranging from 0.45--0.70, 0.55--0.75,
and 0.65--0.80 for the three positions, respectively.\\
K & \(X_{104+10b}\), \(X_{105+10b}\) &
Twenty smooth readings of block-dependent linear combinations of
\(X_1,X_2,X_3,X_4\), transformed cyclically by \(\tanh\), \(\sin\),
and \(\cos\), with noise scales 0.60--0.75 and 0.70--0.80 for the
two positions, respectively.\\
L & \(X_{106+10b}\), \(X_{107+10b}\) &
Ten shifted quadratic readings and ten pairwise interaction readings
of cyclically assigned \(X_1,X_2,X_3\), with quadratic or interaction
coefficients between 0.20 and 0.25, auxiliary linear terms, and noise
scales 0.85 and 0.95, respectively. The interaction readings also
include a linear contribution from \(X_4\).\\
M & \(X_{108+10b}\)--\(X_{110+10b}\) &
Thirty independent standard normal noise coordinates, independent of
the original variables, the response, and all other new innovations.\\
\bottomrule
\end{tabular}
\end{table}

\bibliographystyle{agsm}
\bibliography{ref}

@article{Z1996,
  author  = {Zheng, John Xu},
  title   = {A Consistent Test of Functional Form via Nonparametric Estimation Techniques},
  journal = {Journal of Econometrics},
  year    = {1996},
  volume  = {75},
  number  = {2},
  pages   = {263--289},
}

@article{GWZ2015,
  author  = {Guo, Xu and Wang, Tao and Zhu, Lixing},
  title   = {Model Checking for Parametric Single-Index Models: A Dimension Reduction Model-Adaptive Approach},
  journal = {Journal of the Royal Statistical Society Series B: Statistical Methodology},
  year    = {2016},
  volume  = {78},
  number  = {5},
  pages   = {1013--1035},
}

@article{lizhu,
  author  = {Li, Lingzhu and Zhu, Xuehu and Zhu, Lixing},
  title   = {Adaptive-to-Model Hybrid of Tests for Regressions},
  journal = {Journal of the American Statistical Association},
  year    = {2023},
  volume  = {118},
  number  = {541},
  pages   = {514--523},
}

@article{ZHU2020,
  author  = {Zhu, Xuehu and Guo, Xu and Wang, Tao and Zhu, Lixing},
  title   = {Dimensionality Determination: A Thresholding Double Ridge Ratio Approach},
  journal = {Computational Statistics and Data Analysis},
  year    = {2020},
  volume  = {146},
  pages   = {106910},
}

@article{fan2024,
  author  = {Fan, Jianqing and Fang, Cong and Gu, Yihong and Zhang, Tong},
  title   = {Environment Invariant Linear Least Squares},
  journal = {The Annals of Statistics},
  year    = {2024},
  volume  = {52},
  number  = {5},
  pages   = {2268--2292},
}

@article{gu2025,
  author  = {Gu, Yihong and Fang, Cong and B{\"u}hlmann, Peter and Fan, Jianqing},
  title   = {Causality Pursuit from Heterogeneous Environments via Neural Adversarial Invariance Learning},
  journal = {The Annals of Statistics},
  year    = {2025},
  volume  = {53},
  number  = {5},
  pages   = {2230--2257},
}

@article{fan2014,
  author  = {Fan, Jianqing and Liao, Yuan},
  title   = {Endogeneity in High Dimensions},
  journal = {The Annals of Statistics},
  year    = {2014},
  volume  = {42},
  number  = {3},
  pages   = {872--917},
}

@article{peter2016,
  author  = {Peters, Jonas and B{\"u}hlmann, Peter and Meinshausen, Nicolai},
  title   = {Causal Inference by Using Invariant Prediction: Identification and Confidence Intervals},
  journal = {Journal of the Royal Statistical Society Series B: Statistical Methodology},
  year    = {2016},
  volume  = {78},
  number  = {5},
  pages   = {947--1012},
}

@article{Rothenhausler2021,
  author  = {Rothenh{\"a}usler, Dominik and Meinshausen, Nicolai and B{\"u}hlmann, Peter and Peters, Jonas},
  title   = {Anchor Regression: Heterogeneous Data Meet Causality},
  journal = {Journal of the Royal Statistical Society Series B: Statistical Methodology},
  year    = {2021},
  volume  = {83},
  number  = {2},
  pages   = {215--246},
}

@article{CookLi2002,
  author  = {Cook, R. Dennis and Li, Bing},
  title   = {Dimension Reduction for Conditional Mean in Regression},
  journal = {The Annals of Statistics},
  year    = {2002},
  volume  = {30},
  number  = {2},
  pages   = {455--474},
}

@article{TanZhu2022,
  author  = {Tan, Falong and Zhu, Lixing},
  title   = {Integrated Conditional Moment Test and Beyond: When the Number of Covariates Is Divergent},
  journal = {Biometrika},
  year    = {2022},
  volume  = {109},
  number  = {1},
  pages   = {103--122},
}

@article{ShahBuhlmann2018,
  author  = {Shah, Rajen D. and B{\"u}hlmann, Peter},
  title   = {Goodness-of-Fit Tests for High Dimensional Linear Models},
  journal = {Journal of the Royal Statistical Society Series B: Statistical Methodology},
  year    = {2018},
  volume  = {80},
  number  = {1},
  pages   = {113--135},
}

@article{JankovaEtAl2020,
  author  = {Jankov{\'a}, Jana and Shah, Rajen D. and B{\"u}hlmann, Peter and Samworth, Richard J.},
  title   = {Goodness-of-Fit Testing in High Dimensional Generalized Linear Models},
  journal = {Journal of the Royal Statistical Society Series B: Statistical Methodology},
  year    = {2020},
  volume  = {82},
  number  = {3},
  pages   = {773--795},
}

@article{Bierens1990,
  author  = {Bierens, Herman J.},
  title   = {A Consistent Conditional Moment Test of Functional Form},
  journal = {Econometrica},
  year    = {1990},
  volume  = {58},
  number  = {6},
  pages   = {1443--1458},
}

@article{RojasCarulla2018,
  author  = {Rojas-Carulla, Mateo and Sch{\"o}lkopf, Bernhard and Turner, Richard and Peters, Jonas},
  title   = {Invariant Models for Causal Transfer Learning},
  journal = {Journal of Machine Learning Research},
  year    = {2018},
  volume  = {19},
  number  = {36},
  pages   = {1--34},
}

@article{Adamczak2008,
  author  = {Adamczak, Rados{\l}aw},
  title   = {A Tail Inequality for Suprema of Unbounded Empirical Processes with Applications to {Markov} Chains},
  journal = {Electronic Journal of Probability},
  year    = {2008},
  volume  = {13},
  pages   = {1000--1034},
}

@book{AnthonyBartlett1999,
  author    = {Anthony, Martin and Bartlett, Peter L.},
  title     = {Neural Network Learning: Theoretical Foundations},
  publisher = {Cambridge University Press},
  year      = {1999},
}

@article{BartlettEtAl2019,
  author  = {Bartlett, Peter L. and Harvey, Nick and Liaw, Christopher and Mehrabian, Abbas},
  title   = {Nearly-Tight {VC}-Dimension and Pseudodimension Bounds for Piecewise Linear Neural Networks},
  journal = {Journal of Machine Learning Research},
  year    = {2019},
  volume  = {20},
  number  = {63},
  pages   = {1--17},
}

@article{LuEtAl2021,
  author  = {Lu, Jianfeng and Shen, Zuowei and Yang, Haizhao and Zhang, Shijun},
  title   = {Deep Network Approximation for Smooth Functions},
  journal = {SIAM Journal on Mathematical Analysis},
  year    = {2021},
  volume  = {53},
  number  = {5},
  pages   = {5465--5506},
}

@article{Stute1997,
  author  = {Stute, Winfried},
  title   = {Nonparametric Model Checks for Regression},
  journal = {The Annals of Statistics},
  year    = {1997},
  volume  = {25},
  number  = {2},
  pages   = {613--641},
}

@article{BerkEtAl2013,
  author  = {Berk, Richard and Brown, Lawrence and Buja, Andreas and Zhang, Kai and Zhao, Linda},
  title   = {Valid Post-Selection Inference},
  journal = {The Annals of Statistics},
  year    = {2013},
  volume  = {41},
  number  = {2},
  pages   = {802--837},
}

@article{LeeEtAl2016,
  author  = {Lee, Jason D. and Sun, Dennis L. and Sun, Yuekai and Taylor, Jonathan E.},
  title   = {Exact Post-Selection Inference, with Application to the Lasso},
  journal = {The Annals of Statistics},
  year    = {2016},
  volume  = {44},
  number  = {3},
  pages   = {907--927},
}

@article{Li1992,
  author  = {Li, Ker-Chau},
  title   = {On Principal {Hessian} Directions for Data Visualization and Dimension Reduction: Another Application of {Stein}'s Lemma},
  journal = {Journal of the American Statistical Association},
  year    = {1992},
  volume  = {87},
  number  = {420},
  pages   = {1025--1039},
}

@inproceedings{KingmaBa2015,
  author    = {Kingma, Diederik P. and Ba, Jimmy},
  title     = {{Adam}: A Method for Stochastic Optimization},
  booktitle = {Proceedings of the 3rd International Conference on Learning Representations},
  year      = {2015},
}

@article{FanLi2000,
  author  = {Fan, Yanqin and Li, Qi},
  title   = {Consistent Model Specification Tests: Kernel-Based Tests Versus {Bierens}' {ICM} Tests},
  journal = {Econometric Theory},
  year    = {2000},
  volume  = {16},
  number  = {6},
  pages   = {1016--1041},
}

@article{Escanciano2024,
  author  = {Escanciano, Juan Carlos},
  title   = {A {Gaussian} Process Approach to Model Checks},
  journal = {The Annals of Statistics},
  year    = {2024},
  volume  = {52},
  number  = {5},
  pages   = {2456--2481},
}

@article{HeinzeDemlEtAl2018,
  author  = {Heinze-Deml, Christina and Peters, Jonas and Meinshausen, Nicolai},
  title   = {Invariant Causal Prediction for Nonlinear Models},
  journal = {Journal of Causal Inference},
  year    = {2018},
  volume  = {6},
  number  = {2},
  pages   = {20170016},
}

@inproceedings{DikkalaEtAl2020,
  author    = {Dikkala, Nishanth and Lewis, Greg and Mackey, Lester W. and Syrgkanis, Vasilis},
  title     = {Minimax Estimation of Conditional Moment Models},
  booktitle = {Advances in Neural Information Processing Systems},
  publisher = {Curran Associates, Inc.},
  year      = {2020},
  volume    = {33},
  pages     = {12248--12262},
}

@article{DuanLi1991,
  author  = {Duan, Naihua and Li, Ker-Chau},
  title   = {Slicing Regression: A Link-Free Regression Method},
  journal = {The Annals of Statistics},
  year    = {1991},
  volume  = {19},
  number  = {2},
  pages   = {505--530},
}

@article{FanLi1996,
  author  = {Fan, Yanqin and Li, Qi},
  title   = {Consistent Model Specification Tests: Omitted Variables and Semiparametric Functional Forms},
  journal = {Econometrica},
  year    = {1996},
  volume  = {64},
  number  = {4},
  pages   = {865--890},
}

@article{LavergnePatilea2012,
  author  = {Lavergne, Pascal and Patilea, Valentin},
  title   = {One for All and All for One: Regression Checks With Many Regressors},
  journal = {Journal of Business and Economic Statistics},
  year    = {2012},
  volume  = {30},
  number  = {1},
  pages   = {41--52},
}

@article{TanGuoZhu2025,
  author  = {Tan, Falong and Guo, Xu and Zhu, Lixing},
  title   = {Weighted Residual Empirical Processes, Martingale Transformations, and Model Specification Tests for Regressions with Diverging Number of Parameters},
  journal = {Journal of Econometrics},
  year    = {2025},
  volume  = {252},
  number  = {Part A},
  pages   = {106113},
}

@article{PfisterEtAl2021,
  author  = {Pfister, Niklas and Williams, Evan G. and Peters, Jonas and Aebersold, Ruedi and B{\"u}hlmann, Peter},
  title   = {Stabilizing Variable Selection and Regression},
  journal = {The Annals of Applied Statistics},
  year    = {2021},
  volume  = {15},
  number  = {3},
  pages   = {1220--1246},
}

@inproceedings{JangEtAl2017,
  author    = {Jang, Eric and Gu, Shixiang and Poole, Ben},
  title     = {Categorical Reparameterization with {Gumbel-Softmax}},
  booktitle = {Proceedings of the 5th International Conference on Learning Representations},
  year      = {2017},
}

@inproceedings{MaddisonEtAl2017,
  author    = {Maddison, Chris J. and Mnih, Andriy and Teh, Yee Whye},
  title     = {The {Concrete} Distribution: A Continuous Relaxation of Discrete Random Variables},
  booktitle = {Proceedings of the 5th International Conference on Learning Representations},
  year      = {2017},
}

@article{GamellaEtAl2025,
  author  = {Gamella, Juan L. and Peters, Jonas and B{\"u}hlmann, Peter},
  title   = {Causal Chambers as a Real-World Physical Testbed for {AI} Methodology},
  journal = {Nature Machine Intelligence},
  year    = {2025},
  volume  = {7},
  number  = {1},
  pages   = {107--118},
}

@misc{GuEtAl2025Computational,
  author       = {Gu, Yihong and Fang, Cong and Xu, Yang and Guo, Zijian and Fan, Jianqing},
  title        = {Fundamental Computational Limits in Pursuing Invariant Causal Prediction and Invariance-Guided Regularization},
  howpublished = {arXiv preprint arXiv:2501.17354},
  year         = {2025},
}

@article{KnightEtAl2026,
  author  = {Knight, Parker and Jobe, Ndey Isatou and Duan, Rui},
  title   = {Fast and Robust Invariant Generalized Linear Models},
  journal = {Journal of Computational and Graphical Statistics},
  year    = {2026},
  volume  = {35},
  number  = {3},
  pages   = {1064--1075},
}

@article{DharmakeerthiEtAl2026,
  author  = {Dharmakeerthi, Kulunu and Hur, YoonHaeng and Liang, Tengyuan},
  title   = {Learning When the Concept Shifts: Confounding, Invariance, and Dimension Reduction},
  journal = {Journal of the American Statistical Association},
  year    = {2026},
  volume  = {121},
  number  = {554},
  pages   = {1000--1012},
}

@article{ZhuGuoZhu2017,
  author  = {Zhu, Xuehu and Guo, Xu and Zhu, Lixing},
  title   = {An Adaptive-to-Model Test for Partially Parametric Single-Index Models},
  journal = {Statistics and Computing},
  year    = {2017},
  volume  = {27},
  number  = {5},
  pages   = {1193--1204},
}
\end{document}